\documentclass[11pt]{article}
\usepackage[T1]{fontenc}
\usepackage{lmodern,microtype,amsmath,amssymb,amsthm,mathtools}
\usepackage[a4paper,margin=0.9in]{geometry}
\usepackage[colorlinks=true,allcolors=blue]{hyperref}
\usepackage{enumitem}
\setlist{itemsep=3pt,topsep=5pt}
\newcommand{\E}{\mathbb{E}}
\newcommand{\Prb}{\mathbb{P}}
\newcommand{\one}{\mathbf1}
\newcommand{\Ic}{\mathcal{I}}
\newcommand{\pl}{{\textup{\texttt{+}}}}
\newcommand{\pos}[2][\big]{#1(#2#1)_{\text{\raisebox{-0.1ex}{\pl}}}}
\newcommand{\emm}{\mathrm e}
\newcommand{\bbar}{\mathord{\mkern-1.2mu\overline{\mkern1.2mu b\mkern1.2mu}\mkern-1.2mu}}
\newcommand{\Dpair}[4]{\Delta^{#1,#2}_{#3,#4}}
\newcommand{\rpair}[4]{r^{#1,#2}_{#3,#4}}

\newcommand{\mtilde}{\mathchoice
  {\widetilde{m}}{\widetilde{m}}{\tilde{m}}{\tilde{m}}}

\newcommand{\auxw}{w^{\circ}}
\newcommand{\auxZ}{Z^{\circ}}
\newcommand{\refmu}{\pi}
\newcommand{\cavmarg}{\phi}
\newcommand{\spinmarg}{\alpha}
\newcommand{\matM}{\mathcal M}
\newcommand{\matP}{\mathcal P}
\newcommand{\matK}{\mathcal K}
\newcommand{\conditionlabel}[1]{\textnormal{\small\bfseries #1}}
\newcommand{\conditionref}[2]{{\hypersetup{linkcolor=blue!25!black}\hyperref[#1]{\conditionlabel{#2}}}}
\newcommand{\REC}{\conditionref{cond:rec}{REC}}
\newcommand{\DEC}{\conditionref{cond:dec}{DEC}}
\newcommand{\MAX}{\conditionref{cond:max}{MAX}}
\newcommand{\unit}[1]{\boldsymbol e_{#1}}

\newtheorem*{thgeneral}{Theorem~\ref{th:general}}
\newcommand{\Znorm}{\widehat{Z}}
\newcommand{\TV}{\mathrm{TV}}
\newcommand{\Var}{\operatorname{Var}}

\newcommand{\rv}[1]{\boldsymbol{#1}}
\newcommand{\rG}{\rv{G}}
\newcommand{\rH}{\rv{H}}

\newcommand{\rsigma}{\rv{\sigma}}
\newcommand{\rtau}{\rv{\tau}}
\newcommand{\re}{\rv{e}}
\newcommand{\reprime}{\rv{e}'}
\newcommand{\rs}{\rv{s}}
\newcommand{\rS}{\rv{S}}
\newcommand{\ro}{\rv{o}}
\newcommand{\rTime}{\rv{\mathcal T}}
\newcommand{\rTree}{\rv{T}}
\newcommand{\rxi}{\rv{\xi}}

\newcommand{\exc}{\mathtt{exc}}

\newtheorem{theorem}{Theorem}[section]
\newtheorem{lemma}[theorem]{Lemma}
\newtheorem{corollary}[theorem]{Corollary}
\theoremstyle{definition}
\newtheorem{definition}[theorem]{Definition}
\newtheorem{algorithm}[theorem]{Algorithm}

\theoremstyle{plain}

\usepackage{xcolor}

\newtheorem*{lemrandomgrapherror}{Lemma~\ref{lem:randomgrapherror}}

\title{Sampling independent sets on random regular graphs\\throughout non-reconstruction}
\author{Andreas Galanis\thanks{Department of Computer Science, University of Oxford.
  Email: \texttt{andreas.galanis@cs.ox.ac.uk}.}
  \and Xusheng Zhang\thanks{Department of Computer Science, Durham University.
  Email: \texttt{xusheng.zhang@durham.ac.uk}.}}
\date{15 December 2026}
\begin{document}
\maketitle

\begin{abstract}
\begin{NoHyper}
\let\thefootnote\relax\footnotetext{For the purpose of Open Access, the authors have applied a CC BY copyright licence to any Author Accepted Manuscript version arising from this submission. All data is provided in full in the results section of this paper.}
\end{NoHyper}

We develop a sampling algorithm for independent sets on random regular graphs that reaches the density attained by the best known search algorithms. Our starting point is our recent sampling algorithm for colourings on $G(n,d/n)$, which builds the graph one edge at a time and updates the configuration locally. While the approach extends naturally to other random
constraint satisfaction problems with uniform marginals, for general models such as independent sets the marginals can change substantially as edges are added, making the local updates much harder to control.  

Here we generalise the approach to sampling on random regular graphs for models with non-uniform marginals. Our main application  is the hard-core model, for which we obtain a sampling algorithm that applies throughout the non-reconstruction
regime. Our framework also applies to general spin systems on random regular graphs under
some additional decay and first-moment conditions.

The key idea behind the refined approach is to homogenise the edge insertions through a completion measure. At each insertion step, the completion measure accounts for the unexposed edges by averaging
the hard-core weights over the possible regular completions of the current partial graph. This keeps local marginals approximately stable throughout
the insertion process, allowing us to adapt the local resampling used for colourings. The main new difficulty is that the completion measure introduces dependencies between the resampling neighbourhoods, requiring
significantly more delicate estimates in the underlying planted arguments.

We hence obtain a sampling algorithm for the hard-core distribution of a random $d$-regular graph with total-variation error $n^{-\omega(1)}$ in expected time $n^{3/2+o_d(1)} $. The algorithm  applies
at every activity $\lambda>0$ for which the hard-core measure on the $d$-regular tree is non-reconstructible; this covers in particular  all $\lambda<\frac{(\log d)^2}{2\log_2\log d}$, modulo lower order terms, using previous non-reconstruction bounds of Bhatnagar, Sly and Tetali on the $d$-regular tree. This substantially extends the previous sampling range $\lambda=O(\frac{1}{\sqrt{d}})$ and reaches average independent-set density $\frac{\log d}{d}$, matching the density attained by the best known algorithms for finding large independent sets (up to lower order terms). As a further application of our general theorem, we also obtain a sampling algorithm for  $q$-colourings on random $d$-regular graphs for sufficiently large $d$ when $q\geq d/\log d$.
\end{abstract}

\section{Introduction}
Finding large independent sets is a classical optimisation problem with
strong worst-case inapproximability results~\cite{Zuc}. The problem has
also been studied extensively in the average-case setting, where a similar gap appears  between the existence of large independent sets and our ability
to find them efficiently. A classical example is on the uniform random $d$-regular graph with $n$
vertices, where the largest independent set has density\footnote{Here and below, the stated density asymptotics apply for $d$ large enough. Once $d$ is large enough, we use whp to denote a property that holds with probability $1-o(1)$ over the choice of the random $d$-regular graph with $n$ vertices,  in the limit $n\rightarrow \infty$. Finally, the density of an independent set is its size divided by $n$.}
$\alpha_{\max}\sim2\log d/d$ with high probability (whp), see~\cite{DSS} for detailed results. Yet, the best known
polynomial-time algorithms achieve only  density
$\alpha_{\mathrm{alg}}\sim\log d/d$, already attained by the simple greedy
algorithms~\cite{LW,RV}.  We consider the analogue of this question in the
sampling setting: can we sample uniformly a large
independent set? The best known algorithm currently achieves density $\alpha_{\mathrm{sam}}\sim\tfrac12\log d/d$~\cite{CCCYZ} but ideally we would like to reach the
same density $\alpha_{\mathrm{alg}}$, just as the best search algorithms.

The canonical way to study the space of independent sets is through the
\emph{hard-core distribution}. For a graph $G=(V,E)$, write $\Ic(G)$ for
its independent sets and identify a set with its indicator configuration
$\sigma\in\{0,1\}^V$, with $|\sigma|$ denoting its cardinality. At activity $\lambda>0$, the hard-core  distribution $\mu_G$ is given by
\[
 \mu_G(\sigma)=\lambda^{|\sigma|}/Z_G
 \mbox{ for }\sigma\in\Ic(G),
\]
where the normalising factor $Z_G=\sum_{\sigma\in\Ic(G)}\lambda^{|\sigma|}$ is known as the
partition function. Increasing $\lambda$ favours larger independent
sets, while sets of the same size have equal probability. Our goal is
therefore to sample from $\mu_G$ at activities $\lambda\sim \lambda_{\mathrm{alg}}$, where $\lambda_{\mathrm{alg}}$ is the activity for which a typical
independent set on $G$ has density $\alpha_{\mathrm{alg}}\sim \log d/d$. In the regime of interest, the average density of an
independent set sampled from $\mu_G$ is $\alpha+o(1)$
whp over the random $d$-regular graph $G$, where
$\alpha$ is determined by 
\begin{equation}\label{eq:lambda-alpha}
 \lambda=\frac{\alpha(1-\alpha)^{d-1}}{(1-2\alpha)^d}.
\end{equation}
While finding an independent set of density $\alpha_{\mathrm{alg}}\sim\tfrac{\log d}{d}$ can be done via a simple greedy algorithm, the situation for sampling is significantly more complicated. A first difficulty for sampling
appears at a much earlier  density $\alpha_c\sim\frac{1}{d}$, which corresponds to the critical activity $\lambda_c(d):=
 \frac{(d-1)^{d-1}}{(d-2)^d}$, where correlations can persist over arbitrarily large
distances, a phenomenon associated with non-uniqueness on the
$d$-regular tree. 

Uniqueness has been key to understanding sampling for (worst-case) graphs of max degree $d$:
for $\lambda\leq \lambda_c(d)$, the problem admits efficient counting and sampling algorithms, see~\cite{Wei,PatR,PetR} for deterministic approaches and  ~\cite{LV,DG,ALO,CLV,CFYZ} for spectral independence
and related methods, with ~\cite{CCYZ,CJ} covering the critical case $\lambda=\lambda_c(d)$. In the other direction, for $\lambda>\lambda_c(d)$
a sequence of hardness results~\cite{Sly,GGSVY,GSV,SS} shows that
approximate counting and sampling on graphs of maximum degree $d$
are NP-hard. The uniqueness phase transition has a concrete interpretation on the
infinite $d$-regular tree $T$, rooted at $\varrho$. For $h\ge1$, let $T_h$ be the radius-$h$ ball
from $\varrho$, with leaf set $\partial T_h$. Uniqueness for $\lambda\leq \lambda_c(d)$ roughly means that the
occupation probability at the root becomes asymptotically independent
of an arbitrary configuration fixed on the leaves (as $h\to\infty$). By contrast, for $\lambda>\lambda_c(d)$, the spin at the root is correlated with the parity of $h$ (corresponding to 
the two extreme boundaries, all-occupied and all-unoccupied), and this correlation is non-vanishing as $h\rightarrow \infty$. The same type of correlation also appears on random regular
bipartite graphs, where local neighbourhoods resemble those of the $d$-regular tree and inherit the alternating behaviour between the two sides. This creates bottlenecks for local Markov chains
and provides the gadgets underlying the hardness
results~\cite{MWW,Sly,SS,GSV}.

On a random regular graph however, a 
neighbourhood of a typical vertex still resembles a regular tree,
but its boundary configuration is supplied by a random configuration on the rest of the
graph which no longer has a bipartite behaviour.  In fact, Bhatnagar, Sly and Tetali~\cite[Theorem~1]{BST} proved that the distribution
around a typical vertex of a random regular graph converges to a translation-invariant distribution $\refmu$ on the $d$-regular tree where every vertex is occupied with probability $\alpha$.\footnote{The distribution $\refmu$ can be specified via a broadcasting process. Occupy the root $\varrho$ with probability $\alpha$, and then propagate downwards recursively: an occupied vertex forces its children
to be unoccupied, while each child of an unoccupied vertex is occupied
independently with probability $\alpha/(1-\alpha)$. Further details can be found in Section~\ref{sec:tree-moments}.}  They further showed that, despite the  worst-case boundary configurations for $\lambda>\lambda_c$,  both the $d$-regular tree and the random graph $G$ satisfy  a correlation decay property for typical boundary configurations known as non-reconstruction. More precisely, on the $d$-regular tree $T$ rooted at $\varrho$, it is known from~\cite{Mos01} that there is a threshold $\lambda_{\mathrm{rec}}(d)$ such that for all $\lambda<\lambda_{\mathrm{rec}}$ it holds that
\begin{equation}\label{eq:non-reconstruction}
 \lim_{h\to\infty}\E_{\refmu}\Big[
   \big|\refmu(\sigma_{\varrho}=1\mid\sigma_{\partial T_h})-\alpha\big|
                         \Big]=0.
\end{equation}
 Thus observing a typical boundary sampled from $\refmu$ gives asymptotically
no information about whether the root is occupied. Whenever \eqref{eq:non-reconstruction} holds, we say that the tree has non-reconstruction, with an analogous definition for the random graph using the local neighbourhood of a random vertex (using $\mu_G$). It was shown in \cite{BST} that the tree and graph non-reconstruction thresholds coincide, and that  
$\lambda_{\mathrm{rec}}\geq (1+o_d(1))\frac{(\log d)^2}{2\log_2\log d}$. This is at a
much larger scale than $\lambda_c(d)\sim\emm/d$; indeed, the permitted
activities grow with $d$.

The reconstruction threshold $\lambda_{\mathrm{rec}}$ has  occupation density $\alpha_{\mathrm{rec}}\sim\log d/d$, which agrees with the algorithmic density $\alpha_{\mathrm{alg}}$ for finding large independent
sets~\cite{BST,RV}. Together with rigorous barriers
for local search algorithms~\cite{GS,RV}, this suggests that reconstruction
captures an important obstruction to improving the search density.
It also raises a natural question: does sampling encounter an additional
obstacle before this point? The broader expectation that sampling should
be possible throughout non-reconstruction motivates a line of work on
random constraint satisfaction problems~\cite{MRT,Eft22,GZ}. However,
for the hard-core model the strongest previous result, due to Chen,
Chen, Chen, Yin and Zhang~\cite{CCCYZ}, proves rapid mixing of the Glauber
dynamics for
$\lambda<\frac{1}{2\sqrt{d-1}-1}$, corresponding roughly to densities $\alpha<\frac{1}{2}\log d/d$, leaving a factor-two gap
to the reconstruction density. In terms of $\lambda$, this range vanishes as $d\rightarrow \infty$ in contrast to the non-reconstruction regime that grows as $d$ grows large.

Here we continue the programme initiated in our recent work on
colourings~\cite{GZ} and give a sampling algorithm for the hard-core model
throughout non-reconstruction.  To state the result formally, for $dn $ even, let $\mathcal G_{n,d}$ denote the uniform
simple $d$-regular graph on $[n]$.  An
$\varepsilon$-sample from a probability measure is a sample whose distribution
is within $\varepsilon$ in total variation. For each realised input $G$,
all algorithmic probabilities, expectations and output distributions
are conditional on $G$ and refer to the algorithm's random choices. Throughout, the asymptotic notations $o(1),\omega(1),O(1),\Omega(1)$ are used to denote functions of $n$ that may only depend on $d$ and $\lambda$; logarithms are natural
unless a base is indicated.

\newcommand{\statethmain}{Let $\rho>0$. For all sufficiently large integers $d$ and any positive  $\lambda<\lambda_{\mathrm{rec}}(d)$, there is a randomised algorithm
$\mathcal A$ such that the following holds whp over
$\rG\sim\mathcal G_{n,d}$. Condition on $\rG=G$.

On input $G$, the algorithm $\mathcal A$ returns an
$n^{-\omega(1)}$-sample from $\mu_G$, and its running time $\rTime_G$ satisfies the bounds $\E[\rTime_G]\le n^{3/2+\rho}$ and $
 \Prb(\rTime_G>n^{3/2+\rho})\le n^{-\Omega(\log n)}$.}
\begin{theorem}\label{th:main}
\statethmain
\end{theorem}
Theorem~\ref{th:main} follows from a result for general spin systems,
 see Section~\ref{sec:general} for Theorem~\ref{th:general} and extensions to  sampling colourings on random $d$-regular graphs. Using the lower bound on $\lambda_{\mathrm{rec}}$ by Bhatnagar, Sly and Tetali~\cite[Theorem~2]{BST} gives the
following explicit range, which improves significantly upon the best previous  sampling range of~\cite{CCCYZ}.
\begin{corollary}\label{cor:explicit-range}For every sufficiently large
integer $d$, the algorithm of Theorem~\ref{th:main} applies at
every activity $\lambda\leq (1+o_d(1))\frac{(\log d)^2}{2\log_2\log d}$.
\end{corollary}
To compare the activity bounds in terms of density, expanding
\eqref{eq:lambda-alpha} at $\lambda=c(\log d)^2$ gives
\begin{equation}\label{eq:alphaasympt}
 \alpha=\tfrac{1}{d}\big(\log d+\log\log d+\log c+o_d(1)\big).
\end{equation}
Therefore Corollary~\ref{cor:explicit-range}
reaches average independent-set density
$\sim\alpha_{\mathrm{alg}}$.
Brightwell and Winkler~\cite{BW} show that  $\lambda_{\mathrm{rec}}\leq (\emm+o_d(1))(\log d)^2$. The gap between the known bounds
is therefore a factor of order $\log\log d$ in activity, but only
$(\log\log\log d+O(1))/d$ in occupation density.

\subsection{Our approach and results for general spin systems}\label{sec:general}
Our starting point is the recent algorithm we developed in \cite{GZ} for sampling colourings on $G(n,d/n)$ in non-reconstruction.
In the colourings algorithm, edges are
inserted one at a time and a local resampling rule updates the
configuration suitably. Extending this edge-insertion approach to
the hard-core model requires addressing its asymmetric marginals:
occupation probabilities on the intermediate graphs can differ
substantially from those on the final regular graph, producing large
fluctuations in the weights used to correct the local updates.

The key idea is to homogenise the insertion process through a
\emph{completion measure}. At each partial graph, we average the
hard-core weights over its possible regular completions. Accounting
for the unexposed edges in this way keeps typical local marginals close
to the same tree occupation density throughout the process, making it
possible to adapt the local resampling and score correction from
colourings. The main additional difficulty is that the completion
couples different resampling trees. We control these dependencies in
the planted analysis and strengthen tree non-reconstruction to the
moment estimates needed over all insertions. The resulting sampler has
superpolynomially small total
variation error and expected running time $n^{3/2+o_d(1)}$.
Section~\ref{sec:overview} explains the construction and its analysis.

\paragraph{General spin-system results.} While our primary focus is the hard-core model,  the sampling argument extends to general spin systems
on random regular graphs under  suitable conditions. It will actually be beneficial to obtain our algorithmic results in the general setting: while the extra generalisation requires some mild overhead in the setup and notation, it turns out that this is not much worse than treating the hard-core model on its own, and it actually helps to follow the conceptual content of later arguments more easily.  The
hard-core model remains the main application. 

A general spin system is determined by the number $q$ of its spins and a 
symmetric matrix $\matM\in[0,\infty)^{q\times q}$ that captures the interaction between neighbouring spins. More precisely, for a graph $G=(V,E)$,  we  consider the Gibbs distribution $\mu_G$ where for $\sigma\in [q]^V$ we have 
\begin{equation}\label{eq:general-gibbs}
\mu_G(\sigma)=\frac{w_G(\sigma)}{Z_G} \quad \mbox{ with } w_G(\sigma)=\prod_{uv\in E}\matM_{\sigma_u,\sigma_v},\qquad
\end{equation}
and $Z_G=\sum_{\sigma\in[q]^V}w_G(\sigma)$ is the partition function. Note that a zero entry of
$\matM$ forbids the corresponding pair of spins; in that case, some configurations $\sigma$ have zero weight. We denote the support of $\mu$  by $\Omega(G)=\{\sigma:w_G(\sigma)>0\}$.  We use $i,j$ to denote
spins. All matrices are denoted by calligraphic letters.

On a random $d$-regular graph, it is known that the first moment of $Z_{\rG}$ can be formulated as an optimisation problem involving the so-called Bethe functional, whose solution relates to Gibbs measures on the tree. Here, we use an alternative formulation of this optimisation problem from \cite{GSVYnorm}. In particular, as $n\rightarrow\infty$ it holds that
\begin{equation}\label{eq:freeenergy}
\tfrac{1}{n}\log \E[Z_{\rG}]\rightarrow \max_{x\in\mathbb R_{\ge0}^q;\,\|x\|_1=1}\Phi(x) \mbox{ where } \Phi(x):=\frac d2\log\frac{x^{\mathsf T}\matM x} {\|x\|_{d/(d-1)}^2}.
\end{equation}
Let $\cavmarg=\{\cavmarg(i)\}_{i\in[q]}$ be a positive
critical point of $\Phi$ on the probability simplex.
Differentiating gives the tree recursion
\begin{equation}\label{eq:cavity-fixed-point}
\cavmarg(i)\propto \bigg(\sum_j\matM_{ij}\cavmarg(j)\bigg)^{d-1}.
\end{equation}
To see the interpretation of this recursion, imagine cutting
an edge of the $d$-regular tree. Each of the two resulting
branches is a $(d-1)$-ary tree, rooted at an endpoint of
the deleted edge. We can think of $\cavmarg$ as the marginal
at the root of such a branch, often called the \emph{cavity
marginal}. Indeed, if we attach $d-1$ such branches to a new
root with spin $i$, each branch contributes a factor
$\sum_j\matM_{ij}\cavmarg(j)$ after summing over the spin
of its root. The resulting tree is again a $(d-1)$-ary tree,
so requiring the new root to have marginal $\cavmarg$
gives precisely~\eqref{eq:cavity-fixed-point}.

Now restore the deleted edge. The spins $i,j$ at its
endpoints have joint probability proportional to
$\cavmarg(i)\matM_{ij}\cavmarg(j)$. Summing over $j$
gives the marginal $\spinmarg=\{\spinmarg(i)\}_{i\in[q]}$
on the $d$-regular tree, while conditioning on $i$ gives
the broadcasting matrix $\matP=\{\matP_{ij}\}_{i,j\in[q]}$ below; using~\eqref{eq:cavity-fixed-point}, we obtain
\begin{equation}\label{eq:general-tree-data}
\spinmarg(i)=\frac{\cavmarg(i)^{d/(d-1)}}{\sum_j\cavmarg(j)^{d/(d-1)}},
\qquad
\matP_{ij}=\frac{\matM_{ij}\cavmarg(j)}{\sum_k\matM_{ik}\cavmarg(k)}.
\end{equation}
Analogously to~\eqref{eq:non-reconstruction}, we let $\refmu$ be the broadcast distribution on the tree obtained by sampling
the spin $\sigma_\varrho$ of the root $\varrho$ from $\spinmarg$ and propagating spins independently along edges using the transition matrix
$\matP$. Indeed, $\matP$ is reversible with respect to
$\spinmarg$, so $\spinmarg$ is stationary for $\matP$. We also note the following more explicit form of the broadcasting distribution $\refmu$, which generalises in fact to general graphs $H$ by setting
\begin{equation}\label{eq:centred-model}
 \refmu_H(\sigma)\ \propto\
       \prod_v\spinmarg(\sigma_v)\prod_{uv\in E(H)}\matK_{\sigma_u,\sigma_v}, \mbox{ where } \matK_{ij}=\frac{\matP_{ij}}{\spinmarg(j)} \mbox{ for } i,j\in [q].
\end{equation}
Using \eqref{eq:cavity-fixed-point} and \eqref{eq:general-tree-data}, the matrix $\matK=\{\matK_{ij}\}_{i,j\in [q]}$ is symmetric and $\matK\spinmarg=\mathbf1$.
On a tree $H$, $\refmu_H$ is the restriction of the broadcasting distribution $\refmu$ to $H$; for simplicity, and with a slight abuse of terminology, we will refer
to $\refmu_H$ as the \emph{broadcast distribution}, also when $H$ has cycles.

We define the total-variation contraction factor of $\mathcal{P}$ as 
\[
 \eta(\matP)
 =\sup_{x\neq y}
       \frac{\|x\matP-y\matP\|_1}{\|x-y\|_1}
 =\max_{i,j\in[q]}\tfrac12\sum_{k\in[q]}|\matP_{ik}-\matP_{jk}|,
\]
where the supremum is over distinct probability row vectors $x,y$ on $[q]$.

We consider the following three conditions for $(\matM,\phi)$.
\begin{description}[leftmargin=4em,labelwidth=3.5em]
\item[\conditionlabel{REC:}]\phantomsection\label{cond:rec}
The broadcast distribution $\refmu$ is non-reconstructible, i.e., if $T_h$ is the radius-$h$
ball of the $d$-regular tree $T$ with root $\varrho$, then
$\E_{\refmu}\Big[
\big\|\refmu(\sigma_{\varrho}\in\cdot\mid\sigma_{\partial T_h})-\spinmarg\big\|_{\TV}
\Big]\rightarrow 0$ as $h\rightarrow \infty$.
\item[\conditionlabel{DEC:}]\phantomsection\label{cond:dec}
The contraction factor of the  matrix $\matP$ satisfies
$\eta(\matP)\leq \frac{1}{(d-1)^{1-\varepsilon}}$
for some $\varepsilon\in(0,\tfrac{1}{40}]$.
\item[\conditionlabel{MAX:}]\phantomsection\label{cond:max}
The vector $\phi$ uniquely attains the maximum in \eqref{eq:freeenergy}, and the Hessian of $\Phi$ in the tangent space is    negative-definite when evaluated at $\phi$.
\end{description}
Condition \REC\ supplies the relevant correlation decay on the tree, while \DEC\ makes
that decay sufficiently fast for neighbourhoods containing a polynomial
number of vertices (the upper bound on $\varepsilon$ is a sufficient condition
for the present estimates that will allow us to obtain the hard-core results); see Lemma~\ref{lem:tree-moments}. In particular, \DEC\ implies the so-called Kesten-Stigum condition $(d-1)\theta^2<1$, where $\theta$ is the
largest absolute eigenvalue of $\matP$ (other than 1).
Condition \MAX, together with the other two conditions, yields that $Z_{\rG}\approx \E[Z_{\rG}]$ using by now a fairly standard methodology. The relevant partition function and planted-count estimates are stated in Lemmas~\ref{lem:graph-bounds} and~\ref{lem:countlower} and proved in Appendix~\ref{app:countlower}.

We use these conditions to obtain the following general result, whose proof is given in Section~\ref{sec:mainproof}. 
\newcommand{\statethgeneral}{Let $d\ge3$ and $\rho>0$. For $(\matM,\cavmarg)$ satisfying \REC, \DEC\ and
\MAX, there is a randomised algorithm $\mathcal A$ such that the
following holds whp over $\rG\sim\mathcal G_{n,d}$.
Condition on $\rG=G$.

On input $G$, the algorithm $\mathcal A$ returns an
$n^{-\omega(1)}$-sample from $\mu_G$; it first performs preprocessing
in time $n^{O(1)}$ and then performs $n^{o(1)}$ independent trials
in expectation, each in time $n^{O(1)}$.

If, for some $t(n)$, the preprocessing and each trial take time at most $t(n)$, then
the total running time $\rTime_G$ satisfies $\E[\rTime_G]\le t(n)n^{o(1)}$ and $\Prb(\rTime_G>t(n)n^\rho)\le n^{-\Omega(\log n)}$.}
\begin{theorem}\label{th:general}
\statethgeneral
\end{theorem}
Theorem~\ref{th:main} follows as a special case of Theorem~\ref{th:general} applied to the matrix $\matM=\big(\begin{smallmatrix}1&\lambda^{1/d}\\\lambda^{1/d}&0\end{smallmatrix}\big)$. The formal verification and running-time
analysis are given in Section~\ref{sec:hardcore-specialisation}, but here is a quick sketch of the relevant conditions. Condition \REC\ is the non-reconstruction assumption
of Theorem~\ref{th:main}. The relevant matrix $\matP$ satisfies $\eta(\matP)=\alpha/(1-\alpha)$; the Brightwell--Winkler bound (cf. \eqref{eq:alphaasympt}) gives that the marginal/occupation density satisfies $\alpha=O(\log d/d)$ throughout
non-reconstruction, so \DEC\ holds for every $\varepsilon>0$ once $d$
is sufficiently large. It is a standard fact that condition \MAX~is satisfied for all $\lambda>0$. The final remaining bit is that the time $t(n)$ needed for the preprocessing and trial is  $n^{3/2+2\varepsilon}(\log n)^{O(1)}$, yielding Theorem~\ref{th:main}. 

Another notable case where  Theorem~\ref{th:general} covers the whole non-reconstruction regime  is for  $q$-colourings, where it gives a sampling algorithm for $q\geq d/\log d$. Note however that for this version we have not optimised the running time for general spin systems and the algorithm requires $n^{O(q)}$ time to implement.  The reason for the overhead for spin systems with larger $q$ is explained in Section~\ref{sec:completion-measure}, see also the proof of Lemma~\ref{lem:exact}. We instead explain how to obtain a faster $n^{2+o_d(1)}$ algorithm using  more directly the approach of \cite{GZ}, exploiting the symmetry present  in colourings, see Appendix~\ref{app:regular-colourings} for the details. We thus show the following. 

\newcommand{\statethcolourings}{Let $\rho>0$ and $d$ be a sufficiently large integer. For integer $q\geq d/\log d$, there is a randomised algorithm
$\mathcal A$ such that the following holds whp over
$\rG\sim\mathcal G_{n,d}$. Condition on $\rG=G$.

On input $G$, the algorithm $\mathcal A$
returns an $n^{-\omega(1)}$-sample from the uniform distribution on
$\Omega(G)$, and its running time $\rTime_G$ satisfies $\E[\rTime_G]\le n^{2+\rho}$ and $ \Prb(\rTime_G>n^{2+\rho})\le n^{-\Omega(\log n)}$.}
\begin{theorem}\label{th:regular-colourings}
\statethcolourings
\end{theorem}

\subsection{Further related work}\label{sec:related}
Before going into the proofs, we discuss further connections with reconstruction, sampling and
counting on sparse random graphs.

\paragraph{Reconstruction, clustering and search.}
The statistical-physics connection between reconstruction and clustering
is developed in~\cite{MM,KMRTSZ}, with predictions for
the hard-core model on random regular graphs in~\cite{BKZZ}. Tree-to-graph reconstruction and local-limit
results appear in~\cite{GM,MRT,COKM,BST}, for our analysis we use the concentration methods
of~\cite{MSW,SZ} on the $d$-regular tree.

Coja-Oghlan and Efthymiou~\cite{COE} prove a shattering transition
around density $\log d/d$ on $G(n,m)$, where $m=dn/2$.
They show that, for arbitrarily small  $\delta>0$ and sufficiently large $d$, the independent
sets of size $k$ shatter whp whenever
$(1+\delta)\frac{n}{d}\log d\le k\le(2-\delta)\frac{n}{d}\log d$:
they split into exponentially many groups, each containing an
exponentially small fraction of the sets, with different groups
separated by Hamming distance $\Omega(n)$.
Following the overlap obstruction of Gamarnik and Sudan~\cite{GS},
Rahman and Vir\'ag~\cite{RV} show that local algorithms on random
regular graphs cannot exceed density $(1+o_d(1))\log d/d$.
Wein~\cite{Wein} establishes the same density barrier for low-degree
polynomial algorithms on $G(n,d/n)$.
We also note some recent approaches that use ``local stationarity'' to find large independent sets
without sampling the hard-core distribution~\cite{LMRRW,DT}.

\paragraph{Glauber dynamics on trees and sparse random graphs.}
Martinelli, Sinclair and Weitz~\cite{MSW} prove $O(n\log n)$ mixing
on finite regular trees with free boundary for every $\lambda>0$,
whereas other boundary conditions can lead to polynomially slower
mixing~\cite{RSVVY}.
On arbitrary trees, Efthymiou, Hayes, \v{S}tefankovi\v{c} and
Vigoda~\cite{EHSV} obtain optimal $O(n)$ relaxation time for
$\lambda\le1.3$, and Chen, Yang, Yin and Zhang~\cite{CYYZ} extend
this range to $\lambda<\emm^2$. 

On $G(n,d/n)$, following earlier sampling algorithms near
uniqueness~\cite{Eft14,BGGS}, Efthymiou and Feng~\cite{EF} prove
$n^{1+O(1/\log\log n)}$ mixing whp for
$\lambda<\lambda_c(d)$.
For random $d$-regular graphs, Chen, Chen, Chen, Yin and
Zhang~\cite{CCCYZ} obtain $O(n^2)$ mixing whp for
$\lambda<\frac{1}{2\sqrt{d-1}-1}$, extending beyond uniqueness to
activities of order $d^{-1/2}$, as discussed above, see also the method in~\cite{GJMPPS}.

The situation on random bipartite $d$-regular graphs is significantly
different: for $\lambda>\lambda_c(d)$ the hard-core distribution is
bimodal, with the two phases favouring opposite sides of the
bipartition~\cite{MWW,GSV}. Sampling therefore requires  working within
these phases in a suitable way and combining the resulting samples, see~\cite{JKP,CGSV,KOGT,NP,GStemp} for some recent developments.

\paragraph{Edge insertions and the cavity method.}
Edge-insertion samplers for random colourings were first considered by Efthymiou~\cite{Eft12,Eft16},
with extensions to other random CSPs in~\cite{BGGSVY,Eft22}.
Our recent colourings paper~\cite{GZ} refined the approach by introducing the helper pair in order to improve the range of the parameters and also the total-variation guarantees. Here we further develop the approach to allow for asymmetric models that might have  changing intermediate marginals along the edge-insertion process.
The analysis uses elements from a by now well-developed theory about quiet planting and the 
cavity-method framework, see~\cite{COKPZ,KZ} for detailed pointers. Most relevant to our analysis is 
the non-reconstruction argument of
Coja-Oghlan et al.~\cite{CLMS} to control Gibbs overlaps under the
planted distribution.

\paragraph{Estimating Partition functions.}
A recent line of work focuses on obtaining approximation algorithms for the partition function on random graph instances using zero-freeness; see \cite{BHLLR,CWZ}. The zero-freeness results of Chen, Wang and Zhang~\cite{CWZ} give
deterministic partition-function approximation on random regular graphs
throughout the interior of the hard-core replica-symmetric regime.
A closely related work of Bencs, Huang, Lee, Liu and Regts~\cite{BHLLR} obtains a counting algorithm
for the antiferromagnetic Ising model in non-reconstruction.
We note that these counting algorithms do not yield samplers: self-reduction~\cite{JVV} techniques require partition function estimates
on pinned or vertex-deleted instances, which give rise to non-regular (and potentially non-random) graphs. 

We conjecture that the non-reconstruction range is optimal for
polynomial-time hard-core sampling on random regular graphs; any improvement in its
leading-order density would also improve the best known algorithms
for finding large independent sets. For the zero-field
antiferromagnetic Ising model, our general theorem does not cover the full non-reconstruction regime because the condition \DEC\ requires stronger decay; see
also~\cite[Section~6]{GZ} for a more detailed discussion. Obtaining a sampling algorithm for the full Ising
non-reconstruction regime is an interesting direction to explore.

\paragraph{Use of AI.} 
We used multiple rounds of interaction with GPT-6/Opus-5.5 to design and review the proofs. The authors take responsibility for the mathematical contents and presentation of the paper.

\section{The algorithm and proof of the main theorem}\label{sec:algorithm}
We first recall the edge-insertion mechanism from the colourings
algorithm~\cite{GZ}. Section~\ref{sec:overview} introduces the completion
measure and explains the main steps needed to extend that mechanism.
The remaining subsections give the exact updates, the resampling
neighbourhoods and the full sampler, and deduce Theorem~\ref{th:general}
from Lemma~\ref{lem:randomgrapherror}. Sections~\ref{sec:error}--\ref{sec:local-estimates}
prove this random-graph estimate.

The colourings algorithm starts with an empty graph and independent
uniform colours, then inserts the input edges in a uniform random
order. If an inserted edge $e=uv$ has equal endpoint colours under the current colouring $\sigma$, the algorithm repairs
the colouring by resampling a local neighbourhood   around the endpoints $u,v$. It also chooses uniformly a
helper pair $e'=u'v'$ whose endpoints have different colours under $\sigma$, and the
repair exchanges the two pairs' monochromatic and bichromatic statuses.
The same neighbourhood is used when the roles of the inserted and
helper pairs are reversed. A suitable score $s_e$ then corrects the bias of
the local repair: weighting the output by the product of the scores
gives the uniform colouring distribution at each stage. Averaging over
the next pair and its helper cancels the signed local discrepancies.
The mean score depends only on the fraction of unused pairs that are
bichromatic, rather than on the particular resampling neighbourhood.

\paragraph{The obstruction for non-uniform marginals.}
A salient property of the colourings  algorithm in \cite{GZ} is hidden by its symmetry: every intermediate graph during the edge-insertion process has
uniform one-vertex marginals and hence in the evolution of the algorithm  typical colour
classes also have nearly equal sizes. Thus,  a random candidate pair is
bichromatic with probability close to $1-1/q$ at each state. Non-reconstruction
then makes the conditional marginals in the resampling trees close to
the same uniform vector throughout the insertion process, making the edge insertions look the same throughout the algorithm.

This stability fails quite significantly for hard-core (and asymmetric models more generally) if we use the Gibbs distribution
of each exposed graph. The empty graph has occupation probability
$1/2$, whereas the final graph has typical occupation density
$\alpha$, of order $(\log d)/d$ near the largest activities covered
here. Even using the vertex weight $\lambda^{|\sigma|}$ on each prefix  gives
initial density $\lambda/(1+\lambda)$, with the same mismatch.
Consequently the probability that an insertion is compatible, and
the local probabilities entering its score, can change substantially
along the process. The cancellation provided by the helper does
not remove this change in the marginals.

\subsection{Main setup (and notation)}\label{sec:main-setup}
Here we run the edge-insertion process on partial pairings. Give each
vertex of $V=[n]$ exactly $d$ labelled half-edges, and set $m=dn/2$ (assume $n$ is sufficiently large
and $dn$ is even).

A partial pairing $H$ matches some of these labels; $G$ denotes a
complete pairing or its resulting $d$-regular multigraph. Loops
contribute two to the degree, and $H\subseteq G$ refers to labelled
pairs. For a half-edge $a$, write $v(a)$ for its incident vertex.
We let $\mathcal L_H$ be the residual set of unmatched half-edges, and
$\mathcal U(H)=\binom{\mathcal L_H}{2}$ be the set of candidate pairs.
Let $\ro$ specify a uniform order of the edges of $G$.
For a graph input, it also records an independent uniform assignment
of incident edge ends to the $d$ half-edge labels at each vertex;
for a pairing, these labels are already specified.
For a realisation $o$ with edge order $e_1,\ldots,e_m$, write
\[
 H_t=\{e_1,\ldots,e_t\},\qquad H_0=\varnothing,\qquad H_m=G.
\]
At a prefix $H$, the update uses the prescribed next pair
$e\in\mathcal U(H)$ and may also use a helper $e'\in\mathcal U(H)$,
which need not be an edge of $G$; only $e$ is
inserted. The resampling set depends on their union, so exchanging the
two candidates leaves it unchanged. The quantities $w_H,Z_H,\mu_H$
are defined by~\eqref{eq:general-gibbs} on the exposed graph.

For a
partial pairing $H$ and configuration $\sigma\in\Omega(H)$, we consider the following ``residual'' counts that capture how we can extend $H$ to a $d$-regular $G$. In particular, set $\boldsymbol R_{H,\sigma}=(R_{H,\sigma}(i))_{i\in[q]}$ where
\begin{equation}\label{eq:defresid}
 r_v(H)=d-\deg_H(v),\qquad R_H=\sum_v r_v(H),\qquad
 R_{H,\sigma}(i)=\sum_v r_v(H)\one\{\sigma_v=i\}.
\end{equation}
Thus $R_H=|\mathcal L_H|$. Write $\mathcal L_{H,i}(\sigma)=\{a\in\mathcal L_H:\sigma_{v(a)}=i\}$,
so $R_{H,\sigma}(i)=|\mathcal L_{H,i}(\sigma)|$.
For $S\subseteq V$, $\boldsymbol R_{H,\sigma}(S)$ restricts the sum
to $S$, and $\unit{i}$ denotes the unit count vector of spin $i$.

From here onwards we use the general spin-system setup of
Section~\ref{sec:general}.  Random objects are bold when their randomness needs
to be explicit, for example $\rG$ denotes the random $d$-regular graph; ordinary letters
denote fixed values. Let $\mathsf P_n$ be the uniform distribution on complete pairings.
For a partial pairing $H$, we consider the conditional distribution
\begin{equation}\label{eq:prH}
 \Prb_H(\rG\in \cdot)=\Prb_{\mathsf P_n}(\rG\in\cdot\mid H\subseteq\rG),
\end{equation}
and use $\E_H$ to denote expectations under $\Prb_H$. Thus, under $\Prb_H$ the remaining half-edges of $\rG$ are matched uniformly, including when $H$
is a prefix of a deterministic graph $G$.  In $\E[Z_{\rG}]$, we take $\rG\sim\mathsf P_n$ according to the
configuration model. Recall that we write
$\rG\sim\mathcal G_{n,d}$ for a uniformly random simple
$d$-regular graph, obtained by conditioning $\rG\sim\mathsf P_n$
on the absence of self-loops and parallel edges. 

More generally, for a measure $\mu$ on $[q]^V$ and a function $f$, we write $\mu[f]$ for the average value of $f$ under $\mu$. For a vertex set $B$ and a configuration $\sigma$, $\mu^{B,\sigma}$
means conditioning the spins outside $B$ to agree with $\sigma$ (provided that the conditioning is well-defined). The marginal at a vertex $v$ is the probability vector $\mu_v^{B,\sigma}=\{\mu_v^{B,\sigma}(i)\}_{i\in[q]}$.

\subsection{Main proof ideas and setup for the algorithm}\label{sec:overview}\label{sec:notation}

\paragraph{The completion measure.}
To account for the unexposed edges, we average the weight of each
configuration over the possible completions of the current partial
pairing, then normalise. For hard-core, this already accounts for the
possibility that two occupied unmatched half-edges will later be paired.
For a partial pairing $H$, our completion measure is the annealed measure
\begin{equation}\label{eq:prefix-measure}
 \auxw_H(\sigma)=\E_H[w_{\rG}(\sigma)],\qquad
 \auxZ_H=\sum_\sigma\auxw_H(\sigma)=\E_H[Z_{\rG}],\qquad
 \nu_H(\sigma)=\frac{\auxw_H(\sigma)}{\auxZ_H}.
\end{equation}
The support of $\nu_H$ is
$\Omega^{\pl}(H)=\{\sigma\in\Omega(H):\auxw_H(\sigma)>0\}$.\footnote{We use
$\nu_H$ and $\mu_G$ only when their normalising constants
are positive. In weighted identities, we sometimes use
$\auxZ_H\nu_H$ and $Z_G\mu_G$ to denote the unnormalised
measures with weights $\auxw_H$ and $w_G$, respectively,
even when these vanish.} The distribution $\nu_H$ thus anticipates the final degree constraints
throughout the interpolation. At $H=\varnothing$ it averages over
all future edges; at $H=G$ there is no completion left to average over
and hence $\auxw_G=w_G$, $\auxZ_G=Z_G$ and
$\nu_G=\mu_G$.

One of the key features of using $\nu_H$ is that it indeed homogenises the marginals around $\alpha$ throughout  the edge-insertion algorithms. For a prefix $H$ and the current configuration $\sigma$, the vector
$\boldsymbol R_{H,\sigma}$ counts unmatched half-edges of each spin. We call $(H,\sigma)$
\emph{$\spinmarg$-balanced} when these counts are close to
$R_H\spinmarg$, and the exposed half-edges with spin $i$ paired with a half-edge
of spin $j$ number approximately
$2|H|\spinmarg(i)\matP_{ij}$, see Definition~\ref{def:balanced} in Section~\ref{sec:profile}.
 Lemma~\ref{lem:profile} shows that these prefixes
are simultaneously balanced except with probability
$\emm^{-\Omega((\log n)^2)}$ (under a  suitable ``planted'' distribution that is used as a proxy for $\nu_H$ in the analysis). Thus the modified process is homogenised: the same marginal
$\spinmarg$ and broadcasting matrix $\matP$ describe its
global statistics throughout the insertions.

\paragraph{Scored edge insertions.}
We now follow the colourings algorithm, using $\nu_H$ as the target distribution at each prefix $H$.
For a proposed uniform random order of the input edges, start with a
sample from $\nu_{\varnothing}$. Each insertion for an edge $e$ uses an unused
helper pair $e'$ and a local resampling of a neighbourhood $B=B(e\cup e')$ around the two pairs that is a union of trees with appropriate boundary conditions (prescribed by $\sigma$), and receives a
nonnegative score that corrects the bias of the update. The analogue of the colouring compatibility indicator is the
\emph{insertion factor}
\begin{equation}\label{eq:insertion-factor}
 b_{H,e}(\sigma)=\frac{\auxw_{H+e}(\sigma)}{\auxw_H(\sigma)},
 \qquad \sigma\in\Omega^{\pl}(H),\quad e\in\mathcal U(H).
\end{equation}
Each update has mean-one score when averaged over a uniform next pair.
To turn the weighted output into a sample, we accept with probability
$\min\{\rS,T\}/T$, where $\rS$ is the product of all update scores
and $T=n^{o(1)}$. The task is therefore to control the weight loss
when $\rS$ exceeds $T$. 

\paragraph{Controlling fluctuations through the broadcast distribution.}
Balancedness/homogenisation do not by themselves control the score fluctuations; this is where the helper becomes relevant. Indeed, one of the key insights from \cite{GZ} is  that the helper reduces significantly the fluctuations of the score (in comparison to just inserting the edge). There, the resampling trees were disjoint,
so we could apply non-reconstruction estimates to each
tree separately.
Here, the completion measure introduces a new dependence: unmatched
half-edges from different trees can be paired in a completion, so the
spins chosen in one tree affect the weights of configurations in the
others. 

To make this more precise, for an inserted edge $e$ and a helper $e'$, write
\[
 D_{e,e'}=\nu_H^{B,\sigma}[b_{H,e}-b_{H,e'}].
\]
The quantity entering the score-variance bound in
Lemma~\ref{lem:exact} is $(D_{e,e'})^2$ suitably normalised. In particular, the  average is taken
before squaring, which is the key cancellation introduced by the helper. As we will discuss a bit later, this quantity can be controlled relatively easily if we work with   $\pi_H^{B,\sigma}$ (instead of $\nu_H^{B,\sigma}$ ) using non-reconstruction and using the independence of the marginals of the endpoints of $e,e'$ in the corresponding trees. 

To transfer these estimates to the completion $\nu_H^{B,\sigma}$, we must account
for the weights of the edges that complete $H$. For an even integer
$R$ and integer counts $\boldsymbol k=(k_1,\ldots,k_q)$ with $\sum_i k_i=R$,
assign spins $\xi_1,\ldots,\xi_R$ to $R$ labelled half-edges so that
exactly $k_i$ carry spin $i$. Let $\mathfrak m$ be a uniformly random
perfect matching of these labels and define
\[
 h_R(\boldsymbol k)
   = \E_{\mathfrak m}\bigg[
       \prod_{\{u,v\}\in\mathfrak m}\matK_{\xi_u,\xi_v}
     \bigg].
\]
Thus each matched pair contributes one interaction factor, and
$h_R(\boldsymbol k)$ averages their product over all matchings.
Relabelling the half-edges permutes the matchings, so the average
depends only on $\boldsymbol k$. The empty matching gives
$h_0(\boldsymbol 0)=1$. 
 Writing $R=R_H=dn-2|H|$ for the number of unmatched/residual
half-edges, we have for the resampling forest $B$ and
$\tau\in[q]^V$ that
\begin{equation}\label{eq:centred-completion-density}
 \nu_H^{B,\sigma}(\tau)
   =\frac{\refmu_H^{B,\sigma}(\tau)h_R(\boldsymbol R_{H,\tau})}
          {\refmu_H^{B,\sigma}\big[h_R(\boldsymbol R_{H,\tau})\big]}.
\end{equation}
Identity~\eqref{eq:centred-completion-density} separates two issues.
Non-reconstruction controls a tree when its boundary is sampled from
the broadcast distribution. Here the boundary comes from the planted
graph, and, even after fixing it, the completion factor still introduces dependencies between
the trees we resample in an edge insertion. We therefore need to make two comparisons: first
between the distributions of the boundary, and then between the
conditional distributions inside it.

\paragraph{Controlling the score variance.}
We now give a more detailed breakdown of how we control the variance of the score, explaining the mechanism behind the transfer argument from $\pi^{B,\sigma}_H$ to $\nu^{B,\sigma}_H$. There are two levels of averaging in the argument, an ``outer'' and ``interior'' average. The current configuration $\sigma$
determines the exterior configuration around the resampling forest $B$.
We first need to control this random exterior through planting and comparison with
broadcast trees; this is the outer average. After fixing the exterior, a second average remains
over the configuration in the interior of $B$; this is the interior average. 

To make the following discussion more concrete, we first specify the quantity that needs to be controlled for the variance of the score. For fixed $H$ and an update involving an edge $e$ and a helper $e'$, let $B=B(e\cup e')$ and
$\eta=\sigma_{B^c}$. Write for convenience  
$\pi_\eta=\refmu_H^{B,\sigma}$ and
$\nu_\eta=\nu_H^{B,\sigma}$.
For a real number $x$, write $\pos{x}=\max\{x,0\}$ for its positive part.
Define further
\[
 D_\eta=\nu_\eta[b_{H,e}-b_{H,e'}],\qquad
 Q_\eta=
 \frac{\pos{D_\eta}^2}
      {\bigl(\nu_\eta[\pos{b_{H,e}-b_{H,e'}}]\bigr)^2}.
\]
Both $\pi_\eta$ and $\nu_\eta$ fix the exterior to $\eta$
and average over the spins in $B$.
Lemma~\ref{lem:exact} reduces the task of controlling the
conditional score variance to bounding the insertion factors
and the average of $Q_\eta$ over uniformly chosen pairs of
candidates $e,e'$.

The first step is to understand the random exterior configuration $\eta$
that determines $\refmu_\eta$ and $\nu_\eta$. The difficulty is that the current state $(\rH_t,\rsigma_t)$
depends on the history of the algorithm.
Lemma~\ref{lem:transfer} identifies its distribution, weighted by the
cumulative score, with a planted prefix distribution
$(\widehat\rH_t,\rsigma)$.
This distribution is obtained by sampling $(G,\sigma)$ with probability
proportional to $\mathsf P_n(G)w_G(\sigma)$ and exposing the
first $t$ edges of a uniformly random ordering of $G$.
Conditional on $\widehat{\rH}_t=H$, the planted
configuration $\rsigma$ has distribution $\nu_H$.

Thus the role of planting is to control the exteriors encountered
in the outer average; the conditional measures $\pi_\eta$ and
$\nu_\eta$  keep each such exterior fixed, and further estimates are needed to control the interior configuration. We describe the two ingredients and then combine them.

\medskip\noindent\textbf{Ingredient I: Control the exterior through planting.}
Lemma~\ref{lem:profile} gives that the planted state $(H,\sigma)$ has balanced counts with probability $1-n^{-\omega(1)}$.
Conditional on the relevant counts, half-edge labels
are uniform within their spin classes.
We can therefore study the exterior imposed on $B$ through a
joint graph-spin exploration  from the 
endpoints of $e$ and $e'$.
Balance controls the discrepancy between fresh exposure
probabilities and their broadcast counterparts with transition
matrix $\matP$. Lemma~\ref{lem:forest-comparison} compares
the resulting augmented forest with independent broadcast trees
by bounding the second moment of a stopped likelihood ratio
and treating exceptional explorations separately.
This transfers the tree estimates of Lemma~\ref{lem:tree-moments}
to the random exterior encountered in the planted graph.

A problematic exterior $\eta$ is one which induces strong
boundary influence inside $B$. We need control of the marginals
both at the roots, to bound the difference $D_\eta$, and in
the interior, to account for excess edges.
For bad boundaries $\eta$ we use the elementary bound $0\le Q_\eta\le1$, and in the final averaging we can control them by the aggregate probability that they appear (using planting), see below for more details.

\medskip\noindent\textbf{Ingredient II: Control the interior average with the exterior fixed.}
Assume that $(H,\sigma)$ is balanced and consider an update involving $e,e'$ with distinct endpoints. Fix a good exterior $\eta$ outside of $B(e\cup e')$. For $e=uv$, the exact insertion factor is
\begin{equation}\label{eq:overview-insertion-factor}
 b_{H,e}(\tau)
 =\matK_{\tau_u,\tau_v}
   \frac{h_{R-2}(\boldsymbol R_{H,\tau}
                    -\unit{\tau_u}-\unit{\tau_v})}
        {h_R(\boldsymbol R_{H,\tau})}.
\end{equation}
To account for the completion factor, combine
\eqref{eq:overview-insertion-factor} with
\eqref{eq:centred-completion-density}. The factor $h_R$ cancels
inside the numerator, giving
\[
 \nu_\eta[b_{H,e}]
 =\frac{\pi_\eta\!\left[
     \matK_{\tau_u,\tau_v}
     h_{R-2}(\boldsymbol R_{H,\tau}
                    -\unit{\tau_u}-\unit{\tau_v})
   \right]}{\pi_\eta[h_R(\boldsymbol R_{H,\tau})]},
\]
with an analogous expression for $\nu_\eta[b_{H,e'}]$. To see the key cancellation happening in $D_\eta= \nu_\eta[b_{H,e}]-\nu_\eta[b_{H,e'}]$, for an endpoint $w$ of $e,e'$ consider the corresponding marginal $p_{w}=\{p_{w}(i)\}_{i\in [q]}$ under $\pi_\eta$ and its bias from $\alpha$;  write them as
\[
 p_w=\pi_{\eta,w}=\spinmarg+x_w,\qquad
 \beta_w=\|p_w-\spinmarg\|_{\TV},
\]
where $x_w=\{p_w(i)-\spinmarg(i)\}_{i\in[q]}\in\mathbb R^q$.
 Recall now that $\matK_{ij}=\matP_{ij}/\spinmarg(j)$; for typical residual counts $\boldsymbol R_{H,\tau}$, an approximation using Stirling's formula for the ratio $h_{R-2}/h_R$ in \eqref{eq:overview-insertion-factor} (see Lemma~\ref{lem:completion-smooth}) shows that the
ratio is  $1+o(1)$, so $\matK$ becomes the leading insertion factor in \eqref{eq:overview-insertion-factor}. The endpoints of $e,e'$ lie in independent tree components under
$\pi_\eta$, so using the symmetry of $\matK$, the identity
$\matK\spinmarg=\mathbf1$, and $\sum_i x_v(i)=0$ we have that
\[
 \pi_\eta[\matK_{\tau_u,\tau_v}]
 =(\spinmarg+x_u)^{\mathsf T}\matK(\spinmarg+x_v)
 =1+x_u^{\mathsf T}\matK x_v.
\]
Therefore subtracting the analogous expression for $e'=u'v'$ cancels
the constant term. The leading discrepancy is therefore
$x_u^{\mathsf T}\matK x_v-x_{u'}^{\mathsf T}\matK x_{v'}$,
whose absolute value is at most $C\sum_v\beta_v^2$ for some $C=O(1)$. The denominator in $Q_\eta$ can be bounded below by a constant, so $Q_\eta\le C D_\eta^2$.
The full argument requires sharper control of the $o(1)$ term that comes from the completion ratio bounds (see Lemma~\ref{lem:completion-local}) and a more careful argument using coupling ultimately gives 
\[
 Q_\eta\le C\sum_v\beta_v^4+\frac{n^{-\Omega(1)}}{R},
\]
where, as before, $R=R_H$ is the number of unmatched half-edges.
Although the second term can be larger than $1/n$ towards
the end of the insertion process, its cumulative contribution
is negligible since $R$ decreases by two at each insertion
and hence the sum of $1/R$ over all insertions is $O(\log n)$.

\medskip\noindent\textbf{Completing the score-variance bound.}
For fixed $H,e,e'$, sample $\rsigma\sim\nu_H$ and let
$\eta=\rsigma_{B^c}$. Write $\E_\eta$ and $\Prb_\eta$ for expectation
and probability over this exterior $\eta$. Splitting according to whether
$\eta$ is good or bad gives
\[
\begin{aligned}
 \E_\eta[Q_\eta]
 &=\E_\eta[\one_{\{\eta\text{ good}\}}Q_\eta]
   +\E_\eta[\one_{\{\eta\text{ bad}\}}Q_\eta]\\
 &\le C\E_\eta\!\left[
       \one_{\{\eta\text{ good}\}}\sum_v\beta_v^4
      \right]
   +\frac{n^{-\Omega(1)}}R
   +\Prb_\eta(\eta\text{ bad}).
\end{aligned}
\]
 The planted comparison and tree non-reconstruction estimates control
the two outer averages, with geometric estimates accounting for
excess edges. These bounds ultimately yield Lemma~\ref{lem:local-states}
and feed into the score-moment argument controlling the final
truncation loss.

\paragraph{Organisation of the rest of the paper.} Having highlighted some of the key ideas of the proof we now give the technical ingredients in more detail. We start in this section by describing the algorithm more precisely and stating some key lemmas; assuming these, we then conclude the proof of the main theorems. Section~\ref{sec:error} establishes the transfer identity with the
planted distribution and controls the error from truncating the
total score. Section~\ref{sec:planted-estimates} develops the
planted-neighbourhood and tree estimates, while
Section~\ref{sec:local-estimates} controls the completion weights
and proves the required score bounds.
Section~\ref{sec:hardcore-specialisation} specialises the framework
to the hard-core model and establishes its running-time bound.

\subsection{Initialisation and computing the completion weights}\label{sec:completion-measure}
Here we describe how to initialise the algorithm and how to
compute the completion weights that are needed during the
execution of the algorithm. For the implementation, we use
the analogue of the completion weight $h_R$ introduced in
Section~\ref{sec:overview}, with $\matK$ replaced by the
original interaction matrix $\matM$.

For an even integer $R$ and a nonnegative integer vector
$\boldsymbol k=(k_1,\ldots,k_q)$ of total $R$, assign spins
$\xi_1,\ldots,\xi_R$ to $R$ labelled half-edges so that
exactly $k_i$ carry spin $i$. Let $\mathfrak m$ be a uniformly
random perfect matching of these labels and define
\[
 p_R(\boldsymbol k)
   =\E_{\mathfrak m}\bigg[
      \prod_{\{a,b\}\in\mathfrak m}\matM_{\xi_a,\xi_b}
     \bigg].
\]
With $p_0(\boldsymbol0)=1$, it satisfies, for any $i$ with $k_i>0$,
\begin{equation}\label{eq:completion-probability}
 p_R(\boldsymbol k)=\frac1{R-1}\sum_j(k_j-\one\{i=j\})\matM_{ij}
            p_{R-2}(\boldsymbol k-\unit{i}-\unit{j}),\qquad
 \auxw_H(\sigma)=w_H(\sigma)p_{R_H}(\boldsymbol R_{H,\sigma}).
\end{equation}
Terms without available labels are omitted. Thus $p_R$ is a completion
\emph{weight}, rather than a probability for a general interaction.
For hard-core it is
$p_R(k)=\lambda^{k/d}2^k\binom{R/2}{k}/\binom Rk$, where $k$ counts
occupied labels. 

To sample the initial configuration from $\nu_{\varnothing}$, first
choose how many vertices receive each spin. Let
$\boldsymbol n=(n_1,\ldots,n_q)$ be a vector of nonnegative integers
with $\sum_i n_i=n$. Since all $d$ half-edges at each vertex are
unmatched, each configuration with these vertex counts has
half-edge counts $d\boldsymbol n$ and weight $p_{dn}(d\boldsymbol n)$.
There are $n!/\prod_i n_i!$ such configurations. Grouping them by
their vertex counts gives
\begin{equation}\label{eq:initial-measure}
 \auxZ_{\varnothing}=\E[Z_{\rG}]
 =\sum_{n_1+\cdots+n_q=n}
   \frac{n!}{\prod_i n_i!}\,p_{dn}(d\boldsymbol n).
\end{equation}
To sample from $\nu_{\varnothing}$, choose a count vector
$\boldsymbol n$ with probability proportional to its summand, then
assign the spins uniformly among configurations with those counts.

Before the first trial, we use~\eqref{eq:completion-probability} to
compute and store $p_R(\boldsymbol k)$ for every even $R\le dn$ and
every nonnegative integer vector $\boldsymbol k$ with coordinate sum
$R$. For each $R$, there are $\binom{R+q-1}{q-1}$ such vectors, and
each value uses at most $q$ previously computed values, so the
total cost is $O(n^q)$ operations for fixed $q$. We also store the
$\binom{n+q-1}{q-1}=O(n^{q-1})$ sampling weights
from~\eqref{eq:initial-measure}. We reuse all stored weights in every
trial.

\subsection{The exact edge update}\label{sec:completion}\label{sec:insertion}
In this subsection we describe the exact update with a helper pair
and prove its sampling identity and score bounds. We first collect
the notation and basic properties needed to state it.

Recall $\mathcal U(H)=\binom{\mathcal L_H}{2}$, and set
$R=R_H\ge2$ and $U=|\mathcal U(H)|=\binom R2$.
For $\sigma\in\Omega^{\pl}(H)$ and $e\in\mathcal U(H)$, recall
from~\eqref{eq:insertion-factor} that the insertion factor is
$b_{H,e}(\sigma)=\auxw_{H+e}(\sigma)/\auxw_H(\sigma)$, where
$\auxw_H$ is the unnormalised weight function of the completion
measure $\nu_H$ defined in~\eqref{eq:prefix-measure}.
The completion recurrence~\eqref{eq:completion-probability} then gives
\begin{equation}\label{eq:factor-mean-one}
 \frac1U\sum_{e\in\mathcal U(H)}b_{H,e}(\sigma)=1
\end{equation}
and $0\le b_{H,e}(\sigma)\le R-1$.
Write $b_{\max}(H,\sigma)=\max_{e\in\mathcal U(H)}
b_{H,e}(\sigma)$, so $1\le b_{\max}(H,\sigma)\le R-1$.

The resampling sets will be specified in
Section~\ref{sec:block}; for now, for each set $\mathcal H$ of three or
four unmatched half-edge labels, fix $B(\mathcal H)\subseteq[n]$
depending only on $H$ and $\mathcal H$, not on the spins. For distinct
candidates $e,e'$, use $B=B(e\cup e')$; exchanging the candidates
therefore uses the same set. Only $e$ is inserted into the graph.

For a real number $x$, write $\pos{x}=\max\{x,0\}$ for its positive part.
In part~(i) below we fix the inserted pair and sample the incoming
configuration from $\nu_H$. In part~(ii) we fix the incoming
configuration and sample the inserted pair uniformly from $\mathcal U(H)$.
Both parts also average over the randomness of the update.

\begin{lemma}\label{lem:exact}
Let $N,\ell,r>0$ and let $H$ be a partial pairing with $R_H\ge2$.
For each distinct $e,e'\in\mathcal U(H)$, fix $B(e\cup e')\subseteq[n]$
 such that $H[B(e\cup e')]$ is a forest with at most $r$
rooted tree components, each of size at most $N$ and height at most $\ell$.

There is a randomized update rule which, on input
$\sigma\in\Omega^{\pl}(H)$ and $e\in\mathcal U(H)$, returns in time $O((r N)^{2q})$ a configuration
$\rtau_{e}(\sigma)\in\Omega^{\pl}(H)$ and a score $\rs_e(\sigma)\in[0,b_{\max}(H,\sigma)]$, with $\rtau_{e}(\sigma)\in \Omega^{\pl}(H+e)$ whenever $\rs_e(\sigma)>0$. Moreover, the following hold: 
\begin{enumerate}[label=(\roman*),wide=0pt,labelsep=.5em]
\item \label{it:sampleid} \textbf{Sample identity:}
If $\rsigma\sim\nu_H$, then for every $e\in\mathcal U(H)$ and $\tau\in\Omega^{\pl}(H)$,
\begin{equation}\label{eq:exact-update}
 \E\big[\rs_{e}(\rsigma)\one\{\rtau_e(\rsigma)=\tau\}\big]
 =\nu_H(\tau)b_{H,e}(\tau)
 =\tfrac{\auxZ_{H+ e}}{\auxZ_H}\nu_{H+ e}(\tau).
\end{equation}
\item \label{it:scoremean} \textbf{Score mean and variance:}
For every $\sigma\in\Omega^{\pl}(H)$, if $\re$ is chosen u.a.r. from $\mathcal U(H)$, then 
\begin{equation}\label{eq:exact-variance}
 \begin{aligned}
 \E[\rs_{\re}(\sigma)]=1,\qquad 
 \E\big[\big(\rs_{\re}(\sigma)-1\big)^2\big] \le\frac{b_{\max}(H,\sigma)^2}{U^2}\sum_{e,e'\in\mathcal U(H)}
 \tfrac{\pos{\nu_H^{B,\sigma}\big[b_{H,e}-b_{H,e'}\big]}^{2}}
      {\big(\nu_H^{B,\sigma}\big[\pos{b_{H,e}-b_{H,e'}}\big]\big)^2}.
 \end{aligned}
\end{equation}
The sum ranges over distinct $e,e'\in \cal{U}(H)$ and  uses $B=B(e\cup e')$, with the convention $0/0:=0$.
\end{enumerate}
\end{lemma}
\begin{proof}
For distinct $e,e'\in\mathcal U(H)$ and $B=B(e\cup e')$, write
\[
 \Dpair{B}{\sigma}{e}{e'}
 =\nu_H^{B,\sigma}\big[\pos{b_{H,e}-b_{H,e'}}\big],\qquad
 \rpair{B}{\sigma}{e}{e'}
 =\Dpair{B}{\sigma}{e'}{e}/\Dpair{B}{\sigma}{e}{e'}.
\]
The ratio is defined when $\Dpair{B}{\sigma}{e}{e'}>0$.
These quantities depend on $\sigma$ only through its spins outside $B$;
the reversed quantity $\Dpair{B}{\sigma}{e'}{e}$ uses the same conditional
measure. We first define the update rule.

For the given $H,\sigma,e$, first compute
\[
 \bbar_{H,e}(\sigma)=\frac1U\sum_{e'\in\mathcal U(H)}
       \min\{b_{H,e}(\sigma),b_{H,e'}(\sigma)\}.
\]
The minimum captures the part common to the two insertion
factors. Its average $\bbar_{H,e}(\sigma)$ lies in $[0,1]$
by~\eqref{eq:factor-mean-one} and gives the probability
of Case~1 below, in which we keep the current configuration.

\smallskip\noindent\textbf{Case 1.}
W.p. $\bbar_{H,e}(\sigma)$, set $\rtau_e(\sigma)=\sigma$.
If $b_{H,e}(\sigma)=\bbar_{H,e}(\sigma)$, return score $\rs_e(\sigma)=1$.
Otherwise, choose a helper $\reprime=e'$ w.p. proportional to
$\pos{b_{H,e}(\sigma)-b_{H,e'}(\sigma)}$.
With $B=B(e\cup e')$, return score
\begin{equation}\label{eq:helper-larger-score}
 \rs_e(\sigma)=1+
 \Big(\frac{b_{H,e}(\sigma)}{\bbar_{H,e}(\sigma)}-1\Big)
 \pos[\Big]{1-\rpair{B}{\sigma}{e}{e'}}.
\end{equation}

\noindent\textbf{Case 2.}
W.p. $1-\bbar_{H,e}(\sigma)$, choose a helper $\reprime=e'$
w.p. proportional to
$\pos{b_{H,e'}(\sigma)-b_{H,e}(\sigma)}$, and set $B=B(e\cup e')$.
If $\Dpair{B}{\sigma}{e}{e'}=0$, return score zero and
$\rtau_e(\sigma)=\sigma$. Otherwise, return score
\[
 \rs_e(\sigma)=\min\Big\{
       \rpair{B}{\sigma}{e'}{e},1\Big\}, \mbox{ and sample $\rtau_e(\sigma)=\eta$ w.p. proportional to
$\nu_H^{B,\sigma}(\eta)\pos{b_{H,e}(\eta)-b_{H,e'}(\eta)}$.}
\]

This completes the definition of the update rule, but before we proceed we record four observations relating to well-definedness and some score bounds.
\begin{enumerate}[label=(\roman*),wide=0pt,labelsep=.5em]
\item \textbf{Helper choices.}
In Case~1, the total helper weight is
$U(b_{H,e}(\sigma)-\bbar_{H,e}(\sigma))$. If this vanishes,
the rule returns score one. In Case~2 the total helper weight is
$U(1-\bbar_{H,e}(\sigma))$, which is positive whenever this case occurs.

\item \textbf{Denominators and conditional sampling.}
A selected helper has $\Dpair{B}{\sigma}{e}{e'}>0$ in Case~1,
and $\Dpair{B}{\sigma}{e'}{e}>0$ in Case~2: the corresponding
incoming difference is positive and $\sigma$ has positive mass under
$\nu_H^{B,\sigma}$. Also, Case~1 occurs only when
$\bbar_{H,e}(\sigma)>0$, and the repair distribution is sampled only
when its normalising factor $\Dpair{B}{\sigma}{e}{e'}$ is positive.

\item \textbf{Score bounds.}
Since
$\min\{b_{H,e}(\sigma),b_{H,e'}(\sigma)\}
 \ge b_{H,e}(\sigma)b_{H,e'}(\sigma)/b_{\max}(H,\sigma)$,
averaging over $e'$ gives
$\bbar_{H,e}(\sigma)\ge b_{H,e}(\sigma)/b_{\max}(H,\sigma)$.
Thus in Case~1,
\[
 1\le\rs_e(\sigma)
   \le\frac{b_{H,e}(\sigma)}{\bbar_{H,e}(\sigma)}
   \le b_{\max}(H,\sigma).
\]
The score in Case~2 lies in $[0,1]$.

\item \textbf{Output support.}
Every output lies in $\Omega^{\pl}(H)$.
In Case~1, $b_{H,e}(\sigma)>0$ whenever the case occurs.
In Case~2, a positive-score output $\tau$ satisfies
$b_{H,e}(\tau)>b_{H,e'}(\tau)\ge0$.
Hence every positive-score output belongs to $\Omega^{\pl}(H+e)$,
cf.~\eqref{eq:insertion-factor}.
\end{enumerate}

For the calculations below, define
\[
 D_{H,e}(\sigma)=b_{H,e}(\sigma)-\bbar_{H,e}(\sigma)
 =\frac1U\sum_{e'}\pos{b_{H,e}(\sigma)-b_{H,e'}(\sigma)}.
\]

\medskip\noindent\textbf{Part (i): the sample identity.}
Fix $e\in\mathcal U(H)$ and an output $\tau\in\Omega^{\pl}(H)$, and
sample $\rsigma\sim\nu_H$. The baseline contribution from Case~1 is
$\nu_H(\tau)\bbar_{H,e}(\tau)$, including when all helper weights vanish.
For each helper $e'$ with $b_{H,e}(\tau)>b_{H,e'}(\tau)$, set
$B=B(e\cup e')$. The correction to the Case~1 score contributes
\[
 \frac{\nu_H(\tau)}U\big(b_{H,e}(\tau)-b_{H,e'}(\tau)\big)
 \pos[\Big]{1-\rpair{B}{\tau}{e}{e'}}.
\]

For Case~2, condition on the exterior of $B$ being that of $\tau$.
At an incoming configuration $\sigma$, the joint probability of taking
this case and choosing $e'$ is
$U^{-1}\pos{b_{H,e'}(\sigma)-b_{H,e}(\sigma)}$.
Both ordered $\Delta$ quantities are constant under this conditioning.
Averaging this probability times the score gives conditional weighted
mass $U^{-1}\min\{\Dpair{B}{\tau}{e}{e'},\Dpair{B}{\tau}{e'}{e}\}$.
The contribution at $\tau$ is therefore
\[
 \frac{\nu_H(\tau)}U\big(b_{H,e}(\tau)-b_{H,e'}(\tau)\big)
 \min\Big\{\rpair{B}{\tau}{e}{e'},1\Big\}.
\]
The denominator is positive by the chosen orientation at $\tau$;
the expression is zero if the reversed $\Delta$ is zero. The two displayed coefficients sum to one. Adding the baseline and
summing over helpers gives weighted output probability
\[
 \nu_H(\tau)\Big[\bbar_{H,e}(\tau)
   +\frac1U\sum_{e'}\pos{b_{H,e}(\tau)-b_{H,e'}(\tau)}\Big]
 =\nu_H(\tau)b_{H,e}(\tau).
\]
This proves the first identity in~\eqref{eq:exact-update}; the second equality $\nu_H(\tau)b_{H,e}(\tau)=\tfrac{\auxZ_{H+ e}}{\auxZ_H}\nu_{H+ e}(\tau)$ 
follows from the definition~\eqref{eq:insertion-factor} of the insertion factor.

\medskip\noindent\textbf{Part (ii): the score mean and variance.}
Fix $\sigma\in\Omega^{\pl}(H)$ and candidates with
$b_{H,e}(\sigma)>b_{H,e'}(\sigma)$. Set $B=B(e\cup e')$ and
\[
 a=b_{H,e}(\sigma)-b_{H,e'}(\sigma),\qquad
 \gamma=\pos[\Big]{1-\rpair{B}{\sigma}{e}{e'}}.
\]
Pair Case~1 with inserted pair $e$ and helper $e'$ with Case~2 having
the roles reversed. Including the uniform choice of inserted pair,
their probabilities and centred scores are
\[
\begin{array}{c|cc}
 &\text{probability}&\text{score}-1\\[3pt]
 \text{Case 1, }(e,e')
 &\displaystyle\frac{\bbar_{H,e}(\sigma)a}{U^2D_{H,e}(\sigma)}
 &\displaystyle\frac{D_{H,e}(\sigma)}{\bbar_{H,e}(\sigma)}\gamma\\[15pt]
 \text{Case 2, }(e',e)
 &a/U^2&-\gamma
\end{array}
\]
The resampling set and conditional measure agree in the two rows.
Multiplying each centred score by its probability shows that their
contributions cancel. All branches without a helper have score one,
which proves the pointwise mean-one identity.

The contributions to the second moment of the centred score sum to
\[
 \frac a{U^2}
 \Big(\frac{D_{H,e}(\sigma)}{\bbar_{H,e}(\sigma)}+1\Big)\gamma^2
 =\frac a{U^2}\frac{b_{H,e}(\sigma)}{\bbar_{H,e}(\sigma)}\gamma^2.
\]
Since
$\Dpair{B}{\sigma}{e}{e'}-\Dpair{B}{\sigma}{e'}{e}
 =\nu_H^{B,\sigma}\big[b_{H,e}-b_{H,e'}\big]$,
the factor $\gamma^2$ is the summand in~\eqref{eq:exact-variance}.
Use $a\le b_{\max}(H,\sigma)$ and
$b_{H,e}(\sigma)/\bbar_{H,e}(\sigma)\le b_{\max}(H,\sigma)$,
then sum over pairs with $b_{H,e}(\sigma)>b_{H,e'}(\sigma)$.
Dropping this restriction only enlarges the nonnegative sum.

If a denominator in the enlarged sum is zero, its numerator is also
zero: $\nu_H^{B,\sigma}\big[\pos{b_{H,e}-b_{H,e'}}\big]=0$ implies
$\nu_H^{B,\sigma}\big[b_{H,e}-b_{H,e'}\big]\le0$.
Also, $\pos{\nu_H^{B,\sigma}\big[f\big]}
\le\nu_H^{B,\sigma}\big[\pos{f}\big]$, so every summand lies in $[0,1]$.
This proves~\eqref{eq:exact-variance}, including the zero conventions.

\medskip\noindent\textbf{Running time.}
Fix $H$ and $\sigma$, and write $R=R_H$ and
$\boldsymbol k=\boldsymbol R_{H,\sigma}$. Inserting a pair with
endpoint spins $i,j$ contributes the factor $\matM_{ij}$ and
removes one half-edge of each spin from the residual matching.
Thus all candidate pairs with endpoint spins $i,j$ have the
same insertion factor
\begin{equation}\label{eq:factor-values}
 b_H^{ij}(\sigma)
 = \matM_{ij}
   \frac{p_{R-2}(\boldsymbol k-\unit{i}-\unit{j})}{p_R(\boldsymbol k)}.
\end{equation}

Maintain an indexed list $\mathcal L_{H,i}(\sigma)$ of unmatched
half-edges for each spin $i$. The factor of a candidate depends only
on its endpoint spins and the unmatched spin counts. Thus the branch
and helper can be chosen by first selecting one of the at most
$q(q+1)/2$ endpoint types.

Tree dynamic programming, indexed by the unmatched spin counts and
the at most four endpoint spins, computes the two positive-part
averages and samples the repair distribution. Each table has
$O((1+drN)^{q-1})$ entries. Convolution over the $O(rN)$ tree vertices,
followed by backward sampling, takes
$O(rN(1+drN)^{2(q-1)})=O((r N)^{2q})$ operations.
All calls use the completion table precomputed in
Section~\ref{sec:completion-measure}.
\end{proof}

\subsection{The resampling neighbourhoods}\label{sec:block}
We now specify the sets in the update. Set
\begin{equation}\label{eq:runtime-slack}
 D=d-1,\qquad \rho_0=2\varepsilon\in(0,1/20].
\end{equation}
Fix an order of vertices and half-edge labels, independently of the spins. For an integer $L\ge0$ and a root set
$\mathcal R$, perform breadth-first exploration of $H$ from all roots
simultaneously, to depth $L$. Query every incident edge of a vertex at
depth less than $L$ and resolve ties using the fixed order. Each newly
discovered vertex is attached to the vertex that first discovers it.
These edges form the full discovery forest. An exposed edge that is not
a discovery edge is an \emph{excess edge}; mark both of its endpoints.
Loops and parallel edges are treated in the same way. Edges whose two
endpoints have depth $L$ need not be queried.

For each discovered vertex $v$, let $P_v$ be the vertex set of the path
from its discovery root to $v$, including both endpoints, and measure
its depth in the discovery forest. Among the discovered vertices, define
\[
 B_{H,L}(\mathcal R)
 =\big\{v:\operatorname{depth}(v)<L,\ P_v\text{ has no marked vertex}\big\}.
\]
Equivalently, prune each marked vertex and all its descendants, and
retain the remaining vertices of depth less than $L$. Thus
$B_{H,L}(\mathcal R)$ is a vertex set, and $H[B_{H,L}(\mathcal R)]$ is
its induced resampling subgraph. The depth-$L$ boundary and all pruned
vertices lie outside the resampling set.

Write $\exc(B)$ for all excess edges recorded during the exploration
producing $B$, including edges incident to vertices later pruned.
The depth of an excess edge is the smaller of its endpoint
depths. For every $h\ge0$, write
\[
 \exc_h(B)=\big\{f\in\exc(B):\operatorname{depth}(f)\le h\big\}.
\]
To express the conditional distribution on this forest, a \emph{cut}
at a marked endpoint $x$ fixes its spin to $\sigma_x$ and deletes
its strict descendants. Thus $x$ remains as a fixed leaf of the
conditional tree, although it is outside the resampling set $B$.
If several cut endpoints lie on one root-to-leaf path, only the
one nearest the root affects the remaining tree. A cut associated
with an excess edge $f$ is \emph{early} if $f\in\exc_h(B)$,
and \emph{deep} otherwise. This classification uses the depth of
the edge, rather than the depth of the individual endpoint; repeated
incidences at the same vertex give the same fixed spin.

For any discovered vertex $v$, its descendant tree $T_v$ is
always taken in the full discovery forest, before pruning. These trees
will be used later to apply tree non-reconstruction, with the spins at
global depth $L$ fixed and earlier leaves left free.

\begin{lemma}\label{lem:blockproperties}
Let $H$ be a partial pairing of maximum degree at most $d$,
$L\ge0$ an integer, and $\mathcal R\subseteq[n]$ a root set.
The following hold for $B=B_{H,L}(\mathcal R)$.
\begin{enumerate}[label=(\roman*)]
\item $H[B]$ is a forest. Every component contains
exactly one root from $\mathcal R\cap B$, and distinct
such roots belong to distinct components. Rooted at these vertices,
the components have height at most $L$.
\item Every edge from $B$ to its complement is a
first-discovery edge to a marked vertex or to a vertex of depth $L$.
In particular, conditioning outside $B$ fixes all boundary spins needed
for the conditional forest measure.
\item The full exploration contains $O(|\mathcal R|D^L)$ vertices and
takes $O(|\mathcal R|D^L)$ time using adjacency lists.
\end{enumerate}
\end{lemma}
\begin{proof}
Every excess edge has both endpoints marked and hence outside $B$.
The remaining edges of $H[B]$ are discovery edges. Pruning a vertex
also removes its descendants, so every vertex in $B$ is joined to
its original root by an unpruned discovery path of length at most $L$.
This proves (i).
If a discovery edge first leaves $B$, its child is either marked or
has depth $L$; otherwise its child would also belong to $B$. An excess
edge cannot leave $B$, since both its endpoints are marked. This proves
(ii). The degree bound gives at most $dD^{\ell-1}$ discoveries at depth
$\ell\ge1$ per root. Summing over $\ell\le L$ and querying at most $d$ edges
per vertex proves (iii). Reusable visit marks avoid
initialising an array of size $n$ at each exploration.
\end{proof}

For candidates $e,e'$, let $\mathcal R$ be their distinct endpoint
vertices and use $B=B_{H,L}(e\cup e')$ as shorthand for
$B_{H,L}(\mathcal R)$. This choice is symmetric and independent of the
incoming configuration. An endpoint can lie outside $B$, for example
when it is incident to an excess edge; its spin is then fixed by the
conditional measure. Throughout the individual updates we use
\begin{equation}\label{eq:exploration-radius}
 D=d-1,\qquad L=\big\lfloor(1/2+\rho_0)\log_D n\big\rfloor.
\end{equation}
Thus $|B|=O(n^{1/2+\rho_0})$ for every input of maximum degree $d$.
Lemma~\ref{lem:blockproperties} gives at most four rooted tree components
of height at most $L$. Thus Lemma~\ref{lem:exact} applies with
$N=CD^L$ for a fixed constant $C>0$ and $\ell=L=O(\log n)$.
Constructing the rooted forest takes $O(D^L)$ time. The update
then takes $O(D^{2qL})=O(n^{q(1+2\rho_0)})$ operations by Lemma~\ref{lem:exact}.

\subsection{The final block of edges}\label{sec:terminal}
The completion weight becomes more sensitive to the spin counts when
few half-edges remain. We finish those edges with one exact update. Set
\begin{equation}\label{eq:terminal-parameters}
 \widetilde R=2\big\lfloor\tfrac12 n^{1/5}\big\rfloor,\qquad
 \widetilde L=\big\lfloor\tfrac14\log_D n\big\rfloor,\qquad
 \mtilde=m-\widetilde R/2.
\end{equation}
The construction below is defined for any even residual count $R$.

\begin{lemma}\label{lem:terminal-exact}
Let $H$ be a partial pairing and set $R=R_H$.
There is a randomised rule which,
on input $\sigma\in\Omega^{\pl}(H)$ and a matching $\mathfrak m$ of
the residual half-edges, returns in time
$O(RD^{\widetilde L}+R(1+R)^{q-1})$
a configuration $\rtau(\sigma)\in\Omega^{\pl}(H)$ and a score
$\widetilde{\rs}(\sigma)\ge0$. A positive-score output belongs to
$\Omega(H+\mathfrak m)$. Moreover:
\begin{enumerate}[label=(\roman*)]
\item \textbf{Sample identity:} for $\rsigma\sim\nu_H$ and bounded $g$,
\begin{equation}\label{eq:terminal-exact}
 \E\big[\widetilde{\rs}(\rsigma)g(\rtau(\rsigma))\big]
 =\frac{\auxZ_{H+\mathfrak m}}{\auxZ_H}\mu_{H+\mathfrak m}[g].
\end{equation}
\item \textbf{Score mean:} for every incoming $\sigma$, averaging the
score over $\mathfrak m=\rG\setminus H$ under $\Prb_H$ gives
$\E_H[\widetilde{\rs}(\sigma)]=1$.
\end{enumerate}
\end{lemma}
\begin{proof}
Explore $H$ jointly from $\mathcal R=\{v:r_v(H)>0\}$ to depth
$\widetilde L$. Declare a root bad if it has at least two residual
half-edges or its discovery tree contains an excess-edge endpoint.
Exclude its whole tree. Let $\widetilde B$ contain the vertices at
depth less than $\widetilde L$ in the remaining trees, and write
$\mathcal R_{\rm good}$ for their roots. This construction depends
only on $H$. Every retained tree has one residual half-edge, at its
root, and every nonboundary vertex has $D$ children. Set
$\widetilde b=\sum_{v\in\mathcal R\setminus\mathcal R_{\rm good}}r_v(H)$.

Write $\widetilde\mu=\mu_H^{\widetilde B,\sigma}$.
Under this conditional distribution, the good-root spins are
independent with marginal vectors $p_v=\{p_v(i)\}_{i\in[q]}=\widetilde\mu_v$; all bad-root
spins are fixed. For $a\in\mathcal L_H$, let
$\xi_a(\tau)=\tau_{v(a)}$. Define
\begin{equation}\label{eq:terminal-normalisers}
 \widetilde w(\mathfrak m)
 =\widetilde\mu
       \Big[\prod_{ab\in\mathfrak m}\matM_{\xi_a,\xi_b}\Big],
 \qquad
 \widetilde W=\E_H[\widetilde w(\rG\setminus H)].
\end{equation}
Equivalently,
\begin{equation}\label{eq:terminal-old-normaliser}
 \widetilde W
 =\widetilde\mu
       \big[p_R(\boldsymbol R_{H,\tau})\big]>0.
\end{equation}
Positivity follows from the incoming configuration. Return score
$\widetilde s=\widetilde w(\mathfrak m)/\widetilde W$ and,
if its numerator is positive, sample the final conditional distribution on
$H+\mathfrak m$ inside $\widetilde B$. Otherwise return $\sigma$
with score zero.

Conditional on the exterior spins $\sigma_{\widetilde B^c}$,
the incoming configuration has distribution
$\nu_H^{\widetilde B,\sigma}$, whose density at $\tau$ relative
to $\widetilde\mu$ is $p_R(\boldsymbol R_{H,\tau})/\widetilde W$.
For $\tau$ in the support of $\nu_H^{\widetilde B,\sigma}$,
the insertion factor for the prescribed matching $\mathfrak m$
is $w_{H+\mathfrak m}(\tau)/\auxw_H(\tau)$.
By~\eqref{eq:completion-probability}, multiplying by this factor
cancels $p_R(\boldsymbol R_{H,\tau})$, leaving the density
\[
 \frac1{\widetilde W}\prod_{ab\in\mathfrak m}
      \matM_{\xi_a(\tau),\xi_b(\tau)}.
\]
Its mass is $\widetilde s$, and normalising gives the distribution
sampled by the update. Averaging the exterior proves the sample identity.
Averaging the numerator over the uniform matching proves the
pointwise mean-one identity.

Tree dynamic programming computes the root marginals in
$O(RD^{\widetilde L})$ time. A count-vector dynamic program gives
$\widetilde W$: there are $O((R+1)^{q-1})$ entries at each
of at most $R$ root additions. For the prescribed
matching, each good root is coupled only to one other good root or
to a fixed bad-root spin, so the final root spins can be sampled in
pairs, followed by backward sampling on the trees. These operations
give the stated polynomial bound.
\end{proof}

The typical good-root marginal in the ordinary prefix measure is
$\cavmarg$, since one incident edge is missing. The next bound applies
to any positive reference marginal; its use with $\cavmarg$ is justified
in Lemma~\ref{lem:planted-terminal}.

\begin{lemma}\label{lem:terminal-score}
Let $p$ be a positive probability vector on $[q]$ with
$(\matM p)_i>0$ for every $i\in[q]$. There are constants
$C,\varepsilon_0>0$, depending only on $\matM,p$, such that the
following holds for every partial pairing $H$ and
$\sigma\in\Omega^{\pl}(H)$. In the terminal update of
Lemma~\ref{lem:terminal-exact}, set $R=R_H$ and let
$p_v=\mu_{H,v}^{\widetilde B,\sigma}$ be the good-root marginals and
$\widetilde b$ the number of residual half-edges at bad roots.
If $0\le\varepsilon\le\varepsilon_0$, $\widetilde b\le R/4$ and
$\max_{v\in\mathcal R_{\rm good}}\|p_v-p\|_{\TV}\le\varepsilon$,
then, for every matching of the residual half-edges,
\begin{equation}\label{eq:terminal-score-bound}
 0\le\widetilde s\le\emm^{C(\widetilde b+R\varepsilon^2)}.
\end{equation}
\end{lemma}
\begin{proof}
Write $a=p^{\mathsf T}\matM p>0$ and $\delta_v=\{p_v(i)-p(i)\}_{i\in[q]}$.
Taylor expansion on a neighbourhood of $(p,p)$ gives
\[
 \log(p_u^{\mathsf T}\matM p_v)
 =\log a+
   \frac{\delta_u^{\mathsf T}\matM p+\delta_v^{\mathsf T}\matM p}{a}
   +O(\|\delta_u\|_{\TV}^2+\|\delta_v\|_{\TV}^2).
\]
The sum of the linear terms over good--good pairs depends only on
the good-root marginals, apart from at most $\widetilde b$ omitted
roots. Thus their product is within a factor
$\emm^{C(\widetilde b+R\varepsilon^2)}$ of the common quantity
$a^{R/2}\emm^{a^{-1}\sum_{v\ {\rm good}}\delta_v^{\mathsf T}\matM p}$.
All remaining pair weights are bounded above by a constant.

For a denominator lower bound, restrict the uniform matching to have
no bad--bad pair. Its probability is at least
$\emm^{-C\widetilde b^2/R}$, by successively matching the bad labels
to distinct good labels. Every resulting good--bad factor is at least
$\tfrac12\min_i(\matM p)_i>0$ when $\varepsilon_0$ is sufficiently
small. The same common quantity therefore bounds the denominator
from below within $\emm^{C(\widetilde b+R\varepsilon^2)}$.
Division proves the claim.
\end{proof}

\subsection{Screening an edge order}\label{sec:screen}
We have now bounded the score of the terminal update.
It remains to control the product of the scores of the
individual edge insertions. To do so, we will bound the
sum of their conditional variances. As we will see in
Lemma~\ref{lem:local-states}, excess edges close to the
exploration roots can contribute substantially to this
bound. We can estimate this contribution from the graph
and the proposed edge order alone, allowing us to screen
the order before sampling any spins.
Set
\begin{equation}\label{eq:cut-parameters}
 h=\big\lfloor(1/2-\rho_0)\log_D n\big\rfloor,
 \qquad \ell_0=\lfloor L/2\rfloor,
 \qquad \zeta=D^{-(1-\rho_0)}.
\end{equation}
For a partial pairing $H$, recall that the set $\exc_h(B)$ consists of the early excess edges in the exploration process $B$, i.e., those at depth
at most $h$. For $H$ with at least four residual half-edges, define
\begin{equation}\label{eq:prefix-geometry}
 \Gamma(H)=\frac1{|\mathcal U(H)|^2}
 \sum_{e,e'\in\mathcal U(H)}
 \sum_{f\in\exc_h(B_{H,L}(e\cup e'))}
       \zeta^{4\min\{\operatorname{depth}(f),\ell_0\}}.
\end{equation}

For a full input graph $G$ and a realisation $o$ as in
Section~\ref{sec:main-setup}, write $H_t$ for its prefix of $t$
labelled pairs, write $R_t=dn-2t$, and set
\begin{equation}\label{eq:screen-statistic}
 \Psi(G,o)=\sum_{t<\mtilde}\Gamma(H_t).
\end{equation}
We estimate this statistic using independent samples. Let
$b=\lceil(\log n)^2\rceil$ and $a=(\log n)^{1/4}$, and let
$\gamma_H(e,e')$ denote the summand inside the outer sum
in~\eqref{eq:prefix-geometry}. For every $t<\mtilde$ and $k\in[b]$, sample
$\boldsymbol e_{t,k},\boldsymbol e'_{t,k}$ independently and uniformly
from $\mathcal U(H_t)$, with all these choices independent conditional
on $G,o$. Define
\begin{equation}\label{eq:sampled-screen}
 \widehat\Psi(G,o)=\frac1b\sum_{t<\mtilde}\sum_{k=1}^b
    \gamma_{H_t}(\boldsymbol e_{t,k},\boldsymbol e'_{t,k}).
\end{equation}
The proposed order passes the screen if $\widehat\Psi(G,o)\le a/2$.
Write $p_{\rm scr}(G)$ for the probability of passing, averaged over
both the order and the screening samples. All screening choices are
independent of the spin samples and local updates, conditional on the
graph and order. The helper is still chosen by the update of
Lemma~\ref{lem:exact}; the uniform pairs used in the screen do not
change its distribution.

\begin{lemma}\label{lem:sampled-screen}
Uniformly over all
$n$-vertex $d$-regular multigraphs $G$ and all orders $o$, the screen takes time $O(n^{3/2-\rho_0}(\log n)^2)$
and
\[
 \Prb(\text{screening passes}\mid G,o)\le\emm^{-\Omega((\log n)^{9/4})}
       \qquad\text{if }\Psi(G,o)>a.
\]
\end{lemma}
\begin{proof}
At most $CD^\ell$ excess edges have depth $\ell$, by the degree bound.
Thus every sampled contribution is nonnegative and at most
\[
 C\sum_{\ell=0}^{\ell_0}(D\zeta^4)^\ell
   +C\zeta^{4\ell_0}\sum_{\ell=\ell_0+1}^hD^\ell=O(1).
\]
Indeed $D\zeta^4=D^{-3+4\rho_0}<1$, while the last term is
$O(D^h\zeta^{4\ell_0})=O(n^{-1/2-2\rho_0+2\rho_0^2})=o(1)$. Fix a constant $C_{\rm scr}$ bounding
all contributions. Conditional on $G,o$, they are independent and their
sum has expectation $b\Psi(G,o)$. The multiplicative Chernoff bound
for these contributions divided by $C_{\rm scr}$ gives, whenever
$\Psi(G,o)>a$,
\[
 \Prb(\widehat\Psi\le a/2\mid G,o)
 \le\emm^{-\frac{b\Psi(G,o)}{8C_{\rm scr}}}
 \le\emm^{-\frac{ba}{8C_{\rm scr}}}.
\]
Since $ba\ge(\log n)^{9/4}$, this proves the probability bound.

For the implementation, store each edge's position in the proposed
order. Membership in $H_t$ can then be tested in constant time during
an exploration. Store also an array of the half-edge labels, listing
the two labels of each edge consecutively in that order. The residual
labels at prefix $t$ form a suffix of this array, so a uniform residual
pair is sampled in constant time. To compute a contribution, it is
enough to process all breadth-first vertices through depth $h$, thereby
discovering depth $h+1$. This records exactly the excess edges of depth
at most $h$ in the full exploration: later queries cannot change their
depths or discovery status. Each such exploration takes
$O(D^{h+1})=O(n^{1/2-\rho_0})$ time. Adjacency lists and reusable visit marks
avoid an additional $O(n)$ initialisation for each sample. There are
$b\mtilde=O(n(\log n)^2)$ samples, proving the stated cost.
\end{proof}

\subsection{The full sampler and the main theorem}\label{sec:mainproof}
We are now able to state the main algorithm for Theorem~\ref{th:general}. Set the acceptance threshold
$T=\exp\big(\frac{2\log n}{\sqrt{\log\log n}}\big)=n^{o(1)}$.

\begin{algorithm}[$\mathcal A$]\label{alg:sampler}
On input a simple $d$-regular graph $G$, precompute the completion tables
and initial weights from~\eqref{eq:initial-measure}. Repeat independent
trials until one is accepted. In a trial:
\begin{enumerate}[label=\arabic*.]
\item Propose an order and half-edge labelling $o$, with fresh
screening samples. If the order fails the screen, reject this trial
and start a fresh one. Otherwise let
$H_0,\ldots,H_m=G$ be its prefixes.
Sample $\sigma_0\sim\nu_{\varnothing}$ and set the total score $S=1$.
Initialise the indexed lists $\mathcal L_{\varnothing,i}(\sigma_0)$ from the proof of
Lemma~\ref{lem:exact}, and maintain them throughout the trial.
\item For $0\le t<\mtilde$, apply the update of Lemma~\ref{lem:exact} to
$(H_t,\sigma_t)$ with the prescribed inserted pair $e_{t+1}$ and
$B=B_{H_t,L}(e_{t+1}\cup e')$ for its chosen helper $e'$.
Let $s_{t+1}=s_{e_{t+1}}$ be the score and $\sigma_{t+1}$ the output; multiply
$S$ by $s_{t+1}$.
\item Apply the terminal update from Section~\ref{sec:terminal} to
$H_{\mtilde}$ and its actual remaining matching. Multiply $S$ by its score
$\widetilde{s}$, and let $\sigma_{\rm out}$ be its output.
\item Accept and return $\sigma_{\rm out}$ with probability
$\min\{S,T\}/T$; otherwise start a fresh trial, including a fresh
order and screening samples.
\end{enumerate}
\end{algorithm}
A zero score makes the total score zero, so the trial is rejected and
its remaining computations can be skipped. For the analysis, keep its
last configuration and give every later update score one. No further
conditional measure is evaluated on this formal continuation; its
conditional score variance is defined to be zero. This leaves every
weighted identity unchanged.

For fixed $G,o$, consider one trial in which we perform the updates
even if the screen fails. Let $\rsigma_0\sim\nu_{\varnothing}$ and
let $\rsigma_t$ be the configuration after $t$ individual insertions.
Thus $\rsigma_{\mtilde}$ is the input to the terminal update. Write
\[
 \rS_{G,0}=1,\qquad
 \rS_{G,t}=\prod_{t'=1}^t\rs_{t'},\qquad
 \rS_G=\rS_{G,\mtilde}\widetilde{\rs},\qquad
 \Znorm_G=\frac{Z_G}{\auxZ_{\varnothing}}.
\]
Here $\Znorm_G$ is the normalized partition function, while
$\auxZ_{\varnothing}=\E[Z_{\rG}]$ is the initial completion partition
function. We omit $G$ from the score subscript when it is clear. The notation
$\rS_G$ includes the terminal score. By Lemmas~\ref{lem:exact}
and~\ref{lem:terminal-exact}, for every fixed $G,o$ and bounded $g$,
\begin{equation}\label{eq:fixed-order-identity}
 \E[\rS_G g(\rsigma_{\rm out})\mid G,o]
       =\Znorm_G\mu_G[g].
\end{equation}
Indeed the normalising ratios telescope, starting from
$\nu_{\varnothing}$. The identity also holds after averaging over any
spin-independent distribution of orders, including those selected by
the sampled screen.

For a graph with $p_{\rm scr}(G)>0$, define the loss conditional on a
trial passing the screen
as
\begin{equation}\label{eq:trial-loss}
 \delta_G=\E\big[\rS_G-\min\{\rS_G,T\}\mid G,
                   \text{screening passes}\big].
\end{equation}
Note that conditioning on a pass can change the distribution of $\ro$.
For fixed $G,o$, the screening samples are independent of the initial
configuration, the updates and the final acceptance coin.
Thus $\delta_G\ge0$ and, conditional on passing the screen, a trial
succeeds with probability $(\Znorm_G-\delta_G)/T$.

\newcommand{\statelemrandomgrapherror}{Assume \REC, \DEC\ and \MAX. There is a set $\mathcal Q$ of simple
$d$-regular graphs with $\Prb(\rG\in\mathcal Q)=1-o(1)$ for
$\rG\sim\mathcal G_{n,d}$ such that, uniformly over $G\in\mathcal Q$,
\[
 p_{\rm scr}(G)\ge\tfrac12,\qquad
 \Znorm_G\ge\frac1{\log n},\qquad
 \delta_G\le n^{-\omega(1)}.
\]}
\begin{lemma}\label{lem:randomgrapherror}
\statelemrandomgrapherror
\end{lemma}
The proof is given in Section~\ref{sec:error}. This is the only
random-graph input needed to complete the proof of the main theorem.
The neighbourhood and local-computation bounds hold deterministically
because the maximum degree is $d$.

\begin{thgeneral}
\statethgeneral
\end{thgeneral}
\begin{proof}
Under the hypotheses of Theorem~\ref{th:general}, let $\mathcal Q$ be
the graph set supplied by Lemma~\ref{lem:randomgrapherror}.
Fix $G\in\mathcal Q$. Let $p_G$ be the success probability of a trial
conditional on its order passing the screen.
By~\eqref{eq:fixed-order-identity} and~\eqref{eq:trial-loss},
\[
 p_G=\frac{\Znorm_G-\delta_G}{T}
       \ge\frac1{2T\log n}
\]
for sufficiently large $n$. Independent repetition therefore terminates
with probability one. For any set $\Sigma\subseteq\Omega(G)$, its output
distribution satisfies
\[
 \Prb[\mathcal A(G)\in\Sigma]=
 \frac{\E[\min\{\rS_G,T\}
             \one\{\rsigma_{\rm out}\in\Sigma\}\mid G,\text{screening passes}]}
      {\Znorm_G-\delta_G}.
\]
Subtracting this identity from the exact weighted one gives
\[
 \Znorm_G\mu_G(\Sigma)
 = (\Znorm_G-\delta_G)\Prb[\mathcal A(G)\in\Sigma]
 +\E\big[(\rS_G-\min\{\rS_G,T\})
          \one\{\rsigma_{\rm out}\in\Sigma\}\mid G,\text{screening passes}\big].
\]
The final term lies in $[0,\delta_G]$. Hence
\[
 \|\mathcal A(G)-\mu_G\|_{\TV}
 \le\frac{\delta_G}{\Znorm_G}
 \le\delta_G\log n=n^{-\omega(1)}.
\]
Positive-score outputs lie in the support of the final graph measure by the
exact update identities; zero-score trials are never accepted.

We next bound the running time. Each trial proposes one order and
ends immediately if the order fails the screen. The trials are
independent, and each succeeds
with probability $p_{\rm scr}(G)p_G\ge1/(4T\log n)$. Thus, if
$\boldsymbol N_G$ is the number of trials before the algorithm
returns, then for every integer $k\ge0$,
\begin{equation}\label{eq:runtime-trialtail}
 \E[\boldsymbol N_G]\le4T\log n,\qquad
 \Prb(\boldsymbol N_G>k)
 \le\emm^{-\frac{k}{4T\log n}}.
\end{equation}

The count-table implementations in Lemmas~\ref{lem:exact}
and~\ref{lem:terminal-exact}, together with the $O(n^q)$ completion
preprocessing, give polynomial preprocessing time and polynomial time
per trial. Indeed, a trial has $O(n)$ local updates on trees
of size $O(n^{1/2+\rho_0})$, where $\rho_0=2\varepsilon$, and the
screen and terminal update also take polynomial time for $q=O(1)$.
If the preprocessing and each trial take at most $t(n)$ time, then
$\rTime_G\le t(n)(1+\boldsymbol N_G)$.
Since $T=n^{o(1)}$,~\eqref{eq:runtime-trialtail} gives
$\E[\boldsymbol N_G]=n^{o(1)}$ and
$\Prb(\boldsymbol N_G>4T(\log n)^3)
\le\emm^{-(\log n)^2}$.
Consequently $\E[\rTime_G]\le t(n)n^{o(1)}$.
For every $\rho>0$, we also have
$1+4T(\log n)^3\le n^\rho$ for sufficiently large $n$, and hence
$\Prb(\rTime_G>t(n)n^\rho)\le\emm^{-(\log n)^2}
=n^{-\Omega(\log n)}$.
\end{proof}

\section{Proof of Lemma~\ref{lem:randomgrapherror}}\label{sec:error}
We first analyse $(\rG,\ro)$, where $\rG\sim\mathsf P_n$ and
$\ro$ is a uniform order of its pairs. Given this pair, perform the
initial sampling, individual updates and terminal update of
Algorithm~\ref{alg:sampler}, whether or not screening passes, and
record the score before final rejection. Conditional on $(\rG,\ro)$,
the screening samples are independent of the updates.
Unsubscripted probabilities and expectations use this distribution
unless stated otherwise; conditioning on screening is always explicit.
We impose the screening event only after the moment estimate, since
conditioning on it can change the distribution of the next edge given
the exposed prefix.

Let $\mathcal F_t$ be generated by the first $t$ exposed ordered pairs,
the initial configuration and all local-update random choices up to
time $t$. Neither the unexposed matching nor the screening random numbers are in
$\mathcal F_t$.
The next pair is therefore uniform in $\mathcal U(\rH_t)$, conditional
on $\mathcal F_t$. With the zero-score convention after
Algorithm~\ref{alg:sampler}, Lemma~\ref{lem:exact} gives
\begin{equation}\label{eq:score-martingale}
 \E[\rs_{t+1}\mid\mathcal F_t]=1,\qquad
 0\le\rs_{t+1}\le R_t-1,\qquad
 v_t=\Var(\rs_{t+1}\mid\mathcal F_t).
\end{equation}
Thus $\rS_t$ is a nonnegative martingale. For fixed $(H,\sigma)$,
let $\mathcal V(H,\sigma)=\Var(\rs_{\re}(\sigma))$, where $\re$
is uniform in $\mathcal U(H)$ and the variance is taken over
both $\re$ and the randomness of the edge-insertion update. Then
$v_t=\mathcal V(\rH_t,\rsigma_t)$ on positive-score histories. After a zero score, the formal continuation has variance zero.

\subsection{The planted graph and the transfer lemma}\label{sec:planting}
We now formalise the comparison between the state
$(\rH_t,\rsigma_t)$ of the algorithm after $t$ insertions
and the planted process $(\widehat{\rH}_t,\rsigma)$ introduced in Section~\ref{sec:overview}.
In the latter, we sample a $d$-regular graph $\widehat{\rG}$
and a configuration $\rsigma$ jointly according to the
planted distribution
\begin{equation}\label{eq:planted-law}
 \mathsf Q_n(G,\sigma)
   =\frac{\mathsf P_n(G)w_G(\sigma)}{\E[Z_{\rG}]}.
\end{equation}
Thus, conditional on $\widehat{\rG}=G$, the planted
configuration $\rsigma$ has distribution $\mu_G$.
We expose the pairs of $\widehat{\rG}$ in a uniformly
random order, keeping $\rsigma$ fixed throughout, and
let $\widehat{\rH}_t$ consist of the first $t$ exposed pairs.
In particular, conditional on $\widehat{\rH}_t=H$,
the distribution of $\rsigma$ is precisely $\nu_H$.

The following lemma identifies the distribution of the
algorithm's state, weighted by the cumulative score $\rS_t$,
with that of the planted prefix $(\widehat{\rH}_t,\rsigma)$. 

\begin{lemma}\label{lem:transfer}
For every nonnegative function $g$ and every integer $0\le t\le\mtilde$,
\begin{equation}\label{eq:planted-transfer}
 \E[\rS_t\, g(\rH_t,\rsigma_t)]
       =\E_{\mathsf Q_n}[g(\widehat{\rH}_t,\rsigma)],
\end{equation}
where the left-hand side averages over $\rG\sim\mathsf P_n$, a uniform
order $\ro$ of its pairs, the initial sample $\rsigma_0\sim\nu_{\varnothing}$
and the randomness of the first $t$ updates.
\end{lemma}
\begin{proof}
For a fixed ordered prefix $H$, we iterate the sample identity
\eqref{eq:exact-update} of Lemma~\ref{lem:exact}, starting
from $\nu_{\varnothing}$. The normalising ratios telescope,
giving
\[\E[\rS_t\one\{\rsigma_t=\sigma\}\mid H]
=\auxw_H(\sigma)/\E[Z_{\rG}].\]
Since the right-hand side is independent of the ordering of
the pairs of $H$, the same identity holds conditional on
$\rH_t=H$. On the other hand, for $\rG\sim\mathsf P_n$, conditional on
$\rH_t=H$, the distribution of $\rG$ is given by
$\Prb_H$ in~\eqref{eq:prH}. Thus, averaging
$w_G(\sigma)$ over the completions of $H$ shows that the planted prefix density is
$\mathsf P_n(\rH_t=H)\auxw_H(\sigma)/\E[Z_{\rG}]$.
Summing over $(H,\sigma)$ gives the desired identity.
\end{proof}

For each $t<\mtilde$, let $\mathcal E_t$ be a set of pairs
$(H,\sigma)$, where $H$ is a partial pairing of size $t$ and
$\sigma\in[q]^V$. With expectations taken as on the left-hand
side of~\eqref{eq:planted-transfer}, the union bound, the
martingale property of $\rS_t$ and Lemma~\ref{lem:transfer} give
\begin{equation}\label{eq:weighted-union}
\begin{aligned}
 \E[\rS_{\mtilde}\one\{\exists\,t<\mtilde:
          (\rH_t,\rsigma_t)\in\mathcal E_t\}]
 &\le\sum_{t<\mtilde}\E[\rS_t\one\{(\rH_t,\rsigma_t)
          \in\mathcal E_t\}]\\
 &=\sum_{t<\mtilde}\mathsf Q_n((\widehat{\rH}_t,\rsigma)
          \in\mathcal E_t).
\end{aligned}
\end{equation}
The scores need not be bounded on atypical states for this identity.
The bound needed for growing moments is imposed only before the
stopping time in the score argument below.

\subsection{The probabilistic inputs}\label{sec:planted-inputs}
Recall that $\Znorm_G=Z_G/\E[Z_{\rG}]$,
$\Psi(G,o)=\sum_{t<\mtilde}\Gamma(H_t)$ is the screening statistic,
and $p_{\rm scr}(G)$ is the probability that a proposed order passes
the sampled screen, averaging over both the random choice of
$\ro$ and the screening samples.

We start with the following lemma.
\begin{lemma}\label{lem:graph-bounds}
Assume \REC, \DEC\ and \MAX. Then for $\rG\sim\mathcal G_{n,d}$
and a uniformly random edge order and half-edge labelling $\ro$,
we have
\[
 \Prb(\Znorm_{\rG}<1/\log n)=o(1) \mbox{ and }
 \qquad \E[\Psi(\rG,\ro)]=O(1).
\]
\end{lemma}
The first bound is proved in Appendix~\ref{app:countlower} and the
second in Appendix~\ref{app:screen-first-moment}.
The restriction to simple graphs in the first bound is needed for
interactions such as colourings: loops in the configuration model can
force $Z_G=0$ with probability bounded away from zero.

The sampled statistic satisfies
$\E[\widehat\Psi\mid G,o]=\Psi(G,o)$. Thus Markov's inequality gives
\[
 \E[1-p_{\rm scr}(\rG)]
 =\Prb(\widehat\Psi>a/2)
 \le\frac{2\E[\widehat\Psi]}{a}
 =\frac{2\E[\Psi]}{a}=O((\log n)^{-1/4})
\]
for $\rG\sim\mathcal G_{n,d}$, where $a=(\log n)^{1/4}$.
A second application of Markov's inequality gives
$p_{\rm scr}(\rG)\ge1/2$ with high probability.

For the next two estimates, we return to the planted process
$(\widehat{\rH}_t,\rsigma)$ of Section~\ref{sec:planting}.
The proofs of the following Lemmas are given in
Sections~\ref{sec:local-states-proof}
and~\ref{sec:terminal-probability}, respectively.
Recall that $\Gamma(H)$ is the uniform candidate-pair average of
weighted early excess edges. The first estimate
controls individual-update scores; the second controls the terminal
score. Recall that $b_{\max}(H,\sigma)=\max_e b_{H,e}(\sigma)$ is the
largest insertion factor at the current state.
\newcommand{\statelemlocalstates}
{Assume \REC, \DEC\ and \MAX. There is $C>0$ and, for every integer
$0\le t<\mtilde$, a set $\mathcal B_t$ of states $(H,\sigma)$
with $|H|=t$ and $\sigma\in\Omega^{\pl}(H)$, such that
$\mathsf Q_n((\widehat{\rH}_t,\rsigma)\in\mathcal B_t)=n^{-\omega(1)}$.
Every such state outside $\mathcal B_t$ satisfies
$b_{\max}(H,\sigma)\le C$ and
\[
 \mathcal V(H,\sigma)\le(\log n)^{o(1)}\Gamma(H)
                 +\frac Cn+\frac{n^{-\Omega(1)}}{R_t}.
\]
All bounds hold uniformly for $0\le t<\mtilde$.
}
\begin{lemma}\label{lem:local-states}\statelemlocalstates\end{lemma}

Recall from Section~\ref{sec:terminal} that the terminal update starts
at $\mtilde=m-\widetilde R/2$. A root is bad if it has at least
two residual half-edges or its discovery tree contains an excess-edge
endpoint; $\widetilde B$ contains the vertices at depth less than
$\widetilde L$ in the remaining trees.

\newcommand{\statelemplantedterminal}{Assume \REC, \DEC~and~\MAX. Let $(\widehat{\rG},\rsigma)\sim\mathsf Q_n$ and write
$H=\widehat{\rH}_{\mtilde}$ for the planted terminal prefix.
With probability $1-n^{-\omega(1)}$, at most $\log\log n$ residual
half-edges are incident to bad roots, and every good root $v$ satisfies
$\|\mu_{H,v}^{\widetilde B,\rsigma}-\cavmarg\|_{\TV}\le n^{-11/100}$.
This event is determined by $H$ and the planted spins outside
$\widetilde B$. On this event, 
$\tilde{s}\le (\log n)^C$ for every matching of the residual half-edges, for some
constant $C>0$.
}
\begin{lemma}\label{lem:planted-terminal}\statelemplantedterminal\end{lemma}

\subsection{The score bound}\label{sec:score-bound}
Recall the acceptance threshold
$T=\emm^{2\log n/\sqrt{\log\log n}}$ from Section~\ref{sec:mainproof}.

\begin{lemma}\label{lem:annealed-loss}
Assume \REC, \DEC\ and \MAX. Sample $\rG\sim\mathsf P_n$ and a
uniform order $\ro$ of its edges. Run a single trial, performing
the updates even when the screen does not pass. Then the total
score $\rS_{\rG}$ satisfies
\[
\mathbb E\!\left[(\rS_{\rG}-\min\{\rS_{\rG},T\})\,
\mathbf 1_{\{\text{screening passes}\}}\right]=n^{-\omega(1)}.
\]
\end{lemma}
\begin{proof}
Set $F_t=\{(\rH_t,\rsigma_t)\in\mathcal B_t\}\in\mathcal F_t$.
Let $\widetilde{\mathcal B}$ consist of the states $(H,\sigma)$ with
$|H|=\mtilde$ and $\sigma\in\Omega^{\pl}(H)$ that violate either
the bound on the number of residual half-edges at bad roots or
the marginal bound in Lemma~\ref{lem:planted-terminal}. Set
$\widetilde F=\{(\rH_{\mtilde},\rsigma_{\mtilde})
\in\widetilde{\mathcal B}\}$.
If $\rs_i=0$ for some $1\le i\le t$, then $\rs_{t+1}=1$ and $v_t=0$.
Otherwise, on $F_t^c$, Lemma~\ref{lem:local-states} and Lemma~\ref{lem:exact} give
$\rs_{t+1}\le C$ and
\[
 v_t=\mathcal V(\rH_t,\rsigma_t)
 \le (\log n)^{o(1)}\Gamma(\rH_t)+\frac Cn+\frac{n^{-\Omega(1)}}{R_t}.
\]
We claim that
\begin{equation}\label{eq:weighted-exceptions}
 \E\big[\rS_{\mtilde}\one\{\cup_{t<\mtilde} F_t\}\big]
 = n^{-\omega(1)},\qquad
 \E\big[\rS_{\rG}\one\{\widetilde F\}\big]=n^{-\omega(1)}.
\end{equation}
For the first estimate in~\eqref{eq:weighted-exceptions},
apply~\eqref{eq:weighted-union} with $\mathcal E_t=\mathcal B_t$.
By Lemma~\ref{lem:local-states}, each of the $O(n)$ summands
is $n^{-\omega(1)}$ uniformly in $t$.
Also, the event $\widetilde F$ is $\mathcal F_{\mtilde}$-measurable.
By Lemma~\ref{lem:terminal-exact}(ii),
 $\E[\rS_{\rG}\one\{\widetilde F\}]
= \E[\rS_{\mtilde}\one\{\widetilde F\}]$.
Lemma~\ref{lem:transfer} identifies the latter expectation with
$\mathsf Q_n((\widehat{\rH}_{\mtilde},\rsigma)
\in\widetilde{\mathcal B})$, which is $n^{-\omega(1)}$ by
Lemma~\ref{lem:planted-terminal}.

Set $V=(\log n)^{1/2}$ and let $\tau$ be the first $t<\mtilde$ such that
$F_t$ holds or $\sum_{t'\le t}v_{t'}>V$, and set $\tau=\mtilde$ if there
is no such time. This is a stopping time and
$\sum_{t<\tau}v_t\le V$ on every trajectory.
Take $C\ge1$. For any real $r\ge2$, Taylor's theorem about $x=1$ gives
\begin{equation}\label{eq:score-taylor-bound}
 x^r\le1+r(x-1)+a_r(x-1)^2,\qquad
 a_r=\tfrac12r(r-1)C^{r-2},\qquad x\in[0,C].
\end{equation}
On $\{t<\tau\}$, we have $\rs_{t+1}\in[0,C]$. Applying
\eqref{eq:score-taylor-bound} with $x=\rs_{t+1}$ and using the conditional
mean and variance in~\eqref{eq:score-martingale} gives
\[
 \E[\rs_{t+1}^r\mid\mathcal F_t]
 \le 1+\E\big[r(\rs_{t+1}-1)+a_r(\rs_{t+1}-1)^2\mid\mathcal F_t\big]
 =1+a_rv_t\le\emm^{a_rv_t}.
\]
Consequently
$\rS_{t\wedge\tau}^{r}
\emm^{-a_r\sum_{t'<t\wedge\tau}v_{t'}}$
is a non-negative supermartingale, so we have
\begin{equation}\label{eq:stopped-moment}
 \E\big[\rS_{\tau}^{r}\big]\le\emm^{a_rV}.
\end{equation}
Take $r=\tfrac14\log_{\max\{C,2\}}\log n$.  Then
\[
 a_rV=O((\log n)^{3/4}(\log\log n)^2),\qquad
 \tfrac{r-1}{2}\log T=\Theta(\log n\sqrt{\log\log n}),
\]
and hence \eqref{eq:stopped-moment} implies
\begin{equation}\label{eq:moment-tail}
 \frac{\E\big[\rS_{\tau}^{r}\big]}{T^{(r-1)/2}}
       \le\emm^{-\Omega(\log n\sqrt{\log\log n})}
       =n^{-\omega(1)}.
\end{equation}
If $\Psi(\rG,\ro)\le(\log n)^{1/4}$ and no $F_t$ occurs,
Lemma~\ref{lem:local-states} gives
\[
 \sum_{t<\mtilde}v_t
 \le(\log n)^{o(1)}\Psi(\rG,\ro)+O(1)
       +n^{-\Omega(1)}\sum_{t<\mtilde}\frac1{R_t}
 \le(\log n)^{1/4+o(1)}+O(1)<V
\]
for sufficiently large $n$, since $R_t=dn-2t$ and
$\sum_{t<\mtilde}1/R_t=O(\log n)$. Thus $\tau=\mtilde$ on that event. Splitting
according to whether some $F_t$ occurs, and using
$x-\min\{x,\sqrt{T}\}\le x^r/T^{(r-1)/2}$ for $x\ge0$, we obtain
\begin{equation}
    \label{eq: bound on Sm}
 \E\big[(\rS_{\mtilde}-\min\{\rS_{\mtilde},\sqrt{T}\})
           \one\{\Psi(\rG,\ro)\le(\log n)^{1/4}\}\big]\le
 \frac{\E\big[\rS_{\tau}^{r}\big]}{T^{(r-1)/2}}
 +\E\big[\rS_{\mtilde}\one\{\cup_{t<\mtilde} F_t\}\big]
 =n^{-\omega(1)}.
\end{equation}

On $\widetilde F^c$, 
$\tilde{s}\le (\log n)^{\widetilde C}$ for a constant $\widetilde C>0$.
For
sufficiently large $n$, $(\log n)^{\widetilde{C}}\sqrt{T}\le T$, so  on $\widetilde{F}^c$ we have
\[
 \rS_{\rG}-\min\{\rS_{\rG},T\}
 \le (\log n)^{\widetilde C} \rS_{\mtilde} - 
 \min\{(\log n)^{\widetilde C} \rS_{\mtilde}, 
 T\}
 \le (\log n)^{\widetilde{C}}\big(\rS_{\mtilde}-\min\{\rS_{\mtilde},\sqrt{T}\}\big).
\]
On $\widetilde{F}$, the loss is at most $\rS_{\rG}$. The bounds \eqref{eq: bound on Sm} and
\eqref{eq:weighted-exceptions} therefore give, with $a=(\log n)^{1/4}$,
\begin{equation}
    \label{eq: small Psi case}
 \E\big[(\rS_{\rG}-\min\{\rS_{\rG},T\})
          \one\{\Psi(\rG,\ro)\le a\}\big]=n^{-\omega(1)}.
\end{equation}
It remains to account for orders with $\Psi>a$ that pass the sampled
screen. Conditional on the graph $\rG$ and order $\ro$, the screening random
numbers are independent of the updates, and
$\E[\rS_{\rG}\mid\rG,\ro]=\Znorm_{\rG}$ by~\eqref{eq:fixed-order-identity}.
Consequently Lemma~\ref{lem:sampled-screen} gives
\begin{align}
 \E\big[\rS_{\rG}\one\{\text{screening passes},\ \Psi(\rG,\ro)>a\}\big]
 &=\E\big[\Znorm_{\rG}\one\{\Psi(\rG,\ro)>a\}
                    \Prb(\text{screening passes}\mid\rG,\ro)\big] \nonumber\\
 &\le\emm^{-\Omega((\log n)^{9/4})}\E[\Znorm_{\rG}]
       =n^{-\omega(1)}. \label{eq: big Psi case}
\end{align}
The equality $\E[\Znorm_{\rG}]=1$ follows from
$\auxZ_{\varnothing}=\E[Z_{\rG}]$. The loss is at most
$\rS_{\rG}$, so adding  contributions from \eqref{eq: big Psi case} and \eqref{eq: small Psi case} proves the lemma.
\end{proof}

\begin{lemrandomgrapherror}
\statelemrandomgrapherror
\end{lemrandomgrapherror}
\begin{proof}
Lemma~\ref{lem:annealed-loss} bounds the mean loss over the configuration
model. To control the loss for most simple input graphs, we first
condition on simplicity and then apply Markov's inequality to the mean
loss on a fixed graph.
For a fixed simple graph $G$, let
\[
 \ell_G=\E\big[(\rS_G-\min\{\rS_G,T\})
          \one\{\text{screening passes}\}\mid G\big],
\]
where, for fixed $G$, we average over the random labelling and order
$\ro$, the screening samples, the initial configuration
$\rsigma_0\sim\nu_{\varnothing}$ and all random choices in the updates. Conditional on simplicity, the
configuration model gives $\rG\sim\mathcal G_{n,d}$ with the same uniform
labelling and order as in the sampler, and conditioning increases the
mean of the non-negative loss by at most a constant factor because
simplicity has probability bounded below. Hence
Lemma~\ref{lem:annealed-loss} gives $\E[\ell_{\rG}]=n^{-\omega(1)}$.

Set $b_n=\E[\ell_{\rG}]+\emm^{-(\log n)^2}$, so that $b_n>0$ and
$b_n=n^{-\omega(1)}$. Markov's inequality gives
$\Prb(\ell_{\rG}>\sqrt{b_n})\le\E[\ell_{\rG}]/\sqrt{b_n}\le\sqrt{b_n}$.

Let $\mathcal Q$ consist of the simple graphs for which
$p_{\rm scr}(G)\ge1/2$, $\Znorm_G\ge1/\log n$ and
$\ell_G\le\sqrt{b_n}$. 
Lemma~\ref{lem:graph-bounds}, the screening
bound immediately following it, and the preceding Markov bound give
$\Prb(\rG\in\mathcal Q)=1-o(1)$. 
For $G\in\mathcal Q$, the definition of $\delta_G$
in~\eqref{eq:trial-loss} gives
\[
 \delta_G=\frac{\ell_G}{p_{\rm scr}(G)}
       \le2\sqrt{b_n}=n^{-\omega(1)}.
\]
\end{proof}

\section{Planted neighbourhoods and tree estimates}\label{sec:planted-estimates}
We first establish balance for planted prefixes and compare their
explorations with broadcast forests. The broadcast tree estimates
then control the probability of tameness and the conditional
marginals in the resampling forest. 
 These marginals will be used in Section~\ref{sec:local-estimates} to prove the two planted estimates stated in
Section~\ref{sec:planted-inputs}.

\subsection{Planted spin counts and balanced prefixes}\label{sec:countlower}\label{sec:profile}
We first control the number of vertices of each spin in the
planted configuration.

\begin{lemma}\label{lem:countlower}
Assume \REC, \DEC\ and \MAX. Let
$(\widehat{\rG},\rsigma)\sim\mathsf Q_n$ and, for each
$i\in[q]$, let $N_i=|\{v\in[n]:\rsigma_v=i\}|$. Then
\[
 \mathsf Q_n\big(\max_i|N_i-n\spinmarg(i)|>\sqrt n\log n\big)
       =\emm^{-\Omega((\log n)^2)}.
\]
\end{lemma}
The proof is given in Appendix~\ref{app:countlower}.

We next control the spin counts along the planted prefixes.
Recall from~\eqref{eq:defresid} that $\boldsymbol R_{H,\sigma}$
counts residual half-edges by spin.
Let $\mathcal J_{ij}(H,\sigma)$ count exposed half-edges of spin $i$
paired with a half-edge of spin $j$. Thus $\mathcal J_{ij}=\mathcal J_{ji}$,
and $\mathcal J_{ii}$ counts each exposed $ii$ pair twice.
Fix a sufficiently large model-dependent constant $C_0>0$.
\begin{definition}[$\spinmarg$-balance]\label{def:balanced}
We call $(H,\sigma)$ \emph{$\spinmarg$-balanced} if
\begin{equation}\label{eq:balanced-counts}
 \begin{split}
 \|\boldsymbol R_{H,\sigma}-R_H\spinmarg\|_1
       &\le C_0\sqrt{R_H}\log n,\\
 \big|\mathcal J_{ij}(H,\sigma)-2|H|\spinmarg(i)\matP_{ij}\big|
       &\le C_0\sqrt{|H|}\log n\qquad\text{for all }i,j\in[q].
 \end{split}
\end{equation}
\end{definition}
If $N_i(\sigma)$ counts vertices of spin $i$, then
$dN_i(\sigma)=R_{H,\sigma}(i)+\sum_j\mathcal J_{ij}(H,\sigma)$.
Since $R_H+2|H|=dn$, balance also gives
$N_i(\sigma)=n\spinmarg(i)+O(\sqrt n\log n)$.

At a planted prefix, write $N_i=N_i(\rsigma)$, $R=dn-2t$,
$R_i=R_{\widehat{\rH}_t,\rsigma}(i)$, and
$\mathcal J_{ij}(t)=\mathcal J_{ij}(\widehat{\rH}_t,\rsigma)$.

\begin{lemma}\label{lem:profile}\label{lem:planted-profile}
Assume \REC, \DEC\ and \MAX. Except with probability
$\emm^{-\Omega((\log n)^2)}$ under $\mathsf Q_n$, the planted
prefixes $(\widehat{\rH}_t,\rsigma)$ are $\spinmarg$-balanced
simultaneously for every $0\le t\le m$.
\end{lemma}
\begin{proof}
By Lemma~\ref{lem:countlower},
$|N_i-n\spinmarg(i)|\le\sqrt n\log n$ for every $i$, with the
stated probability. Conditional on $\rsigma=\sigma$, the probability of a pairing
$\widehat{\rG}=G$ is proportional to $w_G(\sigma)$. Given also
the spin-pair counts, $\widehat{\rG}$ is uniform over the
labelled pairings with those counts. The factorial enumeration of
these counts has a strictly concave entropy in the allowed pair
frequencies. Its maximiser at $N_i/n=\spinmarg(i)$ is
$\mathcal J_{ij}(m)/(dn)=\spinmarg(i)\matP_{ij}$. This is also the calculation
in Appendix~\ref{app:matching-weights}; moving $N/n$ by
$O(n^{-1/2}\log n)$ moves the maximiser by the same order.
Stirling's formula and the negative definite entropy Hessian on the
feasible affine space give
$|\mathcal J_{ij}(m)-dn\spinmarg(i)\matP_{ij}|\le C\sqrt n\log n$
for all $i,j$ with the same Gaussian tail. Entries forbidden by
$\matM$ vanish identically. Spin frequencies outside a fixed
neighbourhood have an exponential entropy loss.

Given the full graph and spins, each edge contributes $0,1$ or $2$
to each residual spin count and to each oriented pair count. A uniform
edge order samples these bounded contributions without replacement.
Hoeffding's bound, applied to the smaller of the prefix and its
complement, and a union bound over prefixes and spin coordinates give
\begin{equation}\label{eq:planted-profile-bounds}
 |R_i-(N_i/n)R|
 +|\mathcal J_{ij}(t)-(t/m)\mathcal J_{ij}(m)|
 \le C\sqrt{\min\{t,m-t\}}\log n
\end{equation}
with the stated probability. Since $m-t=R/2$ and $R\le dn$,
combining these estimates gives
$\|\boldsymbol R_{\widehat{\rH}_t,\rsigma}-R\spinmarg\|_1
=O(\sqrt R\log n)$ and
$|\mathcal J_{ij}(t)-2t\spinmarg(i)\matP_{ij}|
=O(\sqrt t\log n)$, using $t\le dn/2$.
Taking $C_0$ sufficiently large proves balance.
\end{proof}

\subsection{The augmented forest}\label{sec:forest-comparison}\label{sec:forest-section}
We want to transfer the tree non-reconstruction estimates to
neighbourhoods in the planted graph. Balance gives approximately the
right probabilities for each newly exposed edge and spin, but an
exploration edge may lead back to a vertex already discovered. In a
tree, this step would instead produce a new child and continue along a
fresh branch. We keep the discovery forest, whose vertices we call
\emph{graph vertices}, and mark both endpoints of each excess edge.
In place of the missing continuations, we attach branches of new
\emph{auxiliary vertices}, which do not belong to $H$.

Recall that $\refmu_H$ has vertex weights $\spinmarg$ and edge
interaction $\matK_{ij}=\matP_{ij}/\spinmarg(j)$.
For $p\in[0,1]$ and $k\le4$, write
$(\rTree,\rxi)\sim\mathbb T_{p,k,L}$ for $k$ independent broadcast
trees with their spins. Each tree is the root component obtained by
retaining each edge of a depth-$L$ $D$-ary tree independently with
probability $p$. The roots have independent spins with distribution
$\spinmarg$, and the remaining spins are sampled by broadcasting using $\matP$.
When computing conditional marginals, we fix only the spins at global depth $L$. Leaves at smaller depths remain free.

\paragraph{Construction of the augmented forest.}
Given $(H,\sigma)$ and unmatched half-edges at $k$ distinct root
vertices, set $p=|H|/m$ and use the breadth-first exploration of
Section~\ref{sec:block}. When processing a vertex $v$ of $H$ at depth
less than $L$, omit its selected half-edge if $v$ is a root and its
parent half-edge otherwise. Examine the remaining $D$ half-edges in
the prescribed order. If the current half-edge $a$ is paired in $H$
to a half-edge $b$, write $w$ for the vertex incident to $b$.
Proceed according to the following cases.
\begin{enumerate}[label=(\roman*),wide=0pt,labelsep=.5em]
\item \textbf{Unmatched half-edge.} If $a$ is unmatched in $H$, add no child.
\item \textbf{New vertex.} If $a$ is paired and $w$ has not yet been
discovered, attach $w$ as a child of $v$, with spin $\sigma_w$.
\item \textbf{First encounter with an excess edge.} If $a$ is paired,
$w$ has already been discovered, and $\{a,b\}$ has not yet been
exposed, mark $v,w$ and attach an auxiliary child to $v$ with spin $\sigma_w$.
\item \textbf{Second encounter with an excess edge.} If $a$ is paired
and the excess edge $\{a,b\}$ was exposed earlier, add no child with probability
$1-p$; otherwise attach an auxiliary child to $v$ whose spin is sampled
from $\matP_{\sigma_v,\cdot}$, independently of the earlier choices.
\end{enumerate}
The first encounter records a newly exposed pair; at the second encounter,
both the edge and its endpoint spins are already known, so fresh
randomness supplies the independent Bernoulli-$p$ edge and
$\matP$-spin choice needed for the broadcast comparison.

Give each auxiliary vertex $D$ further half-edges. Independently for
each one, attach a new auxiliary child with probability $p$ and, if
attached, sample its spin using $\matP$. Stop at depth $L$.
Every auxiliary branch therefore starts at a marked graph vertex.
The discovered vertices of $H$ retain their depths, spins and marks;
auxiliary vertices are distinguished from them.

Write $(\widehat{\rTree},\widehat{\rxi})$ for the resulting random
augmented forest and its spin assignment. On graph vertices,
$\widehat{\rxi}$ agrees with $\sigma$. The auxiliary child attached
in case~(iii) has spin $\sigma_w$; every other auxiliary vertex receives
a spin sampled from its
parent's row of $\matP$, using fresh randomness. Restricting
$\widehat{\rxi}$ to vertices at depth $L$ gives the boundary spins
used below. Conditional on $(H,\sigma)$ and the chosen root half-edges,
only the auxiliary branches are random.

The augmented forest lets us use estimates for independent broadcast trees to analyse the planted exploration. Pinning the marked graph vertices cuts off the auxiliary branches. With the depth-$L$ spins fixed as well, the augmented forest gives the conditional root marginals needed for resampling.

\newcommand{\statelemforestcomparison}{Assume \REC, \DEC{} and \MAX. Let $0\le t\le\mtilde$ be an integer and let $k\in\{2,3,4\}$. At the planted prefix $\widehat{\rH}_t$, choose $k$ distinct unmatched half-edges uniformly, conditional on their incident vertices being distinct. Let $\mathcal R$ be the set of these vertices and set $p=t/m$. Write $(\widehat{\rTree},\widehat{\rxi})$ for the augmented forest and $(\rTree,\rxi)\sim\mathbb T_{p,k,L}$ for the forest of independent broadcast trees.
\begin{enumerate}[label=(\roman*)]
\item View both forests as unlabelled rooted forests with spins, discarding the marks and the distinction between graph and auxiliary vertices. For every $[0,1]$-valued function $f$ of such a forest,
\[
 \E_{\mathsf Q_n}[f(\widehat{\rTree},\widehat{\rxi})]
 \le \emm^{-\Omega((\log n)^2)}
       + C\bigl(\E[f(\rTree,\rxi)^2]\bigr)^{1/2}.
\]
The expectation on the left includes the choice of root half-edges and the randomness of the auxiliary branches.
\item Let $B=B_{\widehat{\rH}_t,L}(\mathcal R)$. In $\refmu_{\widehat{\rTree}}$, fix the depth-$L$ spins to their values in $\widehat{\rxi}$ and the spins at the marked graph vertices to their planted values in $\rsigma$. Then the marginal at each root $v\in\mathcal R$ is exactly $\refmu_{\widehat{\rH}_t,v}^{B,\rsigma}$.
\end{enumerate}}
\begin{lemma}\label{lem:forest-comparison}
\statelemforestcomparison
\end{lemma}

\begin{proof}
We first prove the deterministic marginal identity, then compare the
exploration probabilities with broadcasting.

\medskip\noindent\textbf{Claim 1.}
\emph{Fixing the depth-$L$ spins and the marked graph vertices gives
the marginals in (ii).}

\smallskip\noindent\emph{Proof of Claim 1.}
Fix $(H,\sigma)$ and a realisation $(\widehat T,\widehat\xi)$ of
the augmentation, and apply the cuts from Section~\ref{sec:block}.
Every auxiliary branch lies beyond a marked vertex, so summing over
it contributes a factor depending only on fixed spins. The same holds
for graph vertices below a cut. Every excess edge has fixed endpoints,
as do unexposed edges between depth-$L$ vertices.
After these factors cancel in the normalisation, the remaining
vertex and edge weights are precisely those of $\refmu_H^{B,\sigma}$.
A marked root has its prescribed spin under both distributions.

For (i), set $p=t/m$ and condition on $\sigma$ and balanced counts
$N_i,R_i,\mathcal J_{ij}(t)$, as permitted by Lemma~\ref{lem:profile}.
The excluded probability is $\emm^{-\Omega((\log n)^2)}$.
The sampled root half-edges belong to distinct vertices except with
probability $O(1/R)$, so this conditioning costs a bounded factor.
Reserve their at most four labels as unmatched.

Given these counts, all compatible partial pairings have the same
weight: the exposed weight depends only on $\mathcal J(t)$ and the
completion weight only on $\boldsymbol R$. We can therefore generate
the exploration as follows. Each exposure step starts with an unclassified half-edge $a$
incident to a vertex $v$ of spin $i$. We expose the \emph{pairing class} of $a$,
which is $0$ if $a$ is unmatched and $j\in[q]$ if $a$ is paired to a
half-edge at a spin-$j$ vertex. The probabilities are proportional to
the remaining counts in each class.
If the class is $j\in[q]$, choose a half-edge $b$ uniformly among the still
unclassified spin-$j$ labels, excluding $a$ itself. Write $w$ for its
incident vertex, pair $a$ with $b$, and assign $b$ to
pairing class $i$. Remove $a,b$ from their pools. All other unclassified
labels remain so until a later exposure step. This is exactly uniform allocation and
matching conditional on the counts. In particular, $b$ is chosen from a pool of
$dN_j-O(D^L)=\Theta(n)$ labels, even when its class is small.

Write $Q_s=\{Q_s(a)\}_{a\in\{0\}\cup[q]}$ for the vector of class probabilities
at exposure step $s$ and $i(s)$ for the spin of the vertex incident
to the half-edge being examined.
Their initial and broadcast values, with the same coordinate indexing, are
\[
 Q_i^0=\frac{(R_i,\mathcal J_{i1}(t),\ldots,\mathcal J_{iq}(t))}{dN_i},
 \qquad Q_i=(1-p,p\matP_{i1},\ldots,p\matP_{iq}).
\]
For these vectors, set
$\chi^2(u\|v)=\sum_{a:v_a>0}(u_a-v_a)^2/v_a$;
forbidden spin pairs have probability zero throughout.

\medskip\noindent\textbf{Claim 2.}
\emph{Except with probability $\emm^{-\Omega((\log n)^2)}$, the
pairing classes selected in the construction of $\widehat{\rTree}$ satisfy
$\sum_s\chi^2(Q_s\|Q_{i(s)})=o(1)$.}

\smallskip\noindent\emph{Proof of Claim 2.}
Balance gives $\chi^2(Q_i^0\|Q_i)=O((\log n)^2/n)$, uniformly in $p$:
the matched-coordinate errors are $O(\sqrt{p/n}\log n)$, and the
unmatched-coordinate error is $O(\sqrt{(1-p)/n}\log n)$.
We bound the additional error from using up labels.

First suppose $p\ge p_0$ for a sufficiently small constant $p_0>0$.
There are at most $\ell=CD^L=O(n^{1/2+\rho_0})$ exposure steps.
If a class initially has proportion $u$ in a pool of size $M=\Theta(n)$,
removing $a$ labels, of which $b$ are in that class, changes its
probability by
\[
 \frac{Mu-b}{M-a}-u=\frac{au-b}{M-a}.
\]
For matched classes, $u$ is bounded below and $a,b=O(\ell)$.
For an unmatched class, each exposure step selects it with probability at
most $2u$; choosing the other half-edge of a pair never removes an unmatched label.
The exponential-moment bound for these indicators, including the
reserved root labels, gives
$b\le C(\ell u+(\log n)^2)$ except with probability
$\emm^{-\Omega((\log n)^2)}$.
Using $u\ge1/(dn)$ for a nonempty class, we obtain
\begin{equation}\label{eq:category-chisquare}
 \sum_{s\le\ell}\chi^2(Q_s\|Q_{i(s)}^0)
 \le C\Big(\frac{\ell^3}{n^2}
             +\frac{\ell(\log n)^4}{n}\Big)=o(1).
\end{equation}
Balance also gives $Q_i^0(a)/Q_i(a)=1+o(1)$ on allowed classes,
using $R\ge\widetilde R$ for the unmatched class.
Replacing $Q_{i(s)}^0$ by $Q_{i(s)}$ therefore adds at most
$O(\ell(\log n)^2/n)=o(1)$, up to a constant factor.

For $p<p_0$, keep the same partial-pairing exploration.
At each graph vertex the probability that an unclassified half-edge is
matched is at most $Cp_0$, since there are only $2t$ matched labels
and every pool has size $\Theta(n)$. Auxiliary continuations retain
their edges with probability $p$.
Choose $p_0$ so that this exploration is dominated by a subcritical
branching process. It then has at most $\ell=C(\log n)^2$ exposure steps
except with probability $\emm^{-\Omega((\log n)^2)}$.
The case $p=0$ is exact. Otherwise every positive entry of $Q_i$
is at least $c/n$, while depletion changes each coordinate of $Q_i^0$
by $O(\ell/n)$. Together with balance this gives
$\sum_s\chi^2(Q_s\|Q_{i(s)})=O((\log n)^6/n)=o(1)$.

\medskip\noindent\textbf{Claim 3.}
\emph{The two forest distributions satisfy (i).}

\smallskip\noindent\emph{Proof of Claim 3.}
Condition on the chosen root labels. Let $\widehat{\boldsymbol Y}$
record the pairing classes selected, the half-edges paired at each exposure step, and all auxiliary edge and spin
choices used to construct $(\widehat{\rTree},\widehat{\rxi})$.
Define $\boldsymbol Y$ by replacing $Q_s$ with $Q_{i(s)}$ at each
exposure step, keeping the same conditional choice of the half-edge
paired to the one being examined. At second encounters with excess edges and
below auxiliary vertices, the construction already uses independent
broadcast continuations.
If a chosen class is exhausted, continue with auxiliary vertices;
such a record has probability zero under $\widehat{\boldsymbol Y}$.
After forgetting labels and marks, the forest obtained from
$\boldsymbol Y$ has the distribution of $(\rTree,\rxi)$ conditional
on the prescribed root spins.

Let $A_s$ denote the pairing class selected at exposure step
$s$ in the comparison record $\boldsymbol Y$. Since only the
class probabilities differ between the two constructions,
the likelihood ratio of the distribution of the planted
record $\widehat{\boldsymbol Y}$ relative to that of the
comparison record $\boldsymbol Y$ gains a factor
$Q_s(A_s)/Q_{i(s)}(A_s)$ at step $s$.

Write $\delta_s=\chi^2(Q_s\|Q_{i(s)})$ and let
$\varepsilon_n=o(1)$ be the upper bound on
$\sum_s\delta_s$ from Claim~2. We stop just before the first
step $\tau$ for which $\sum_{s\le\tau}\delta_s>\varepsilon_n$,
setting $\tau=\infty$ if no such step exists. The resulting
stopped likelihood ratio is
\[
 L_{\rm stop}(\boldsymbol Y)
 =\prod_{s<\tau}\frac{Q_s(A_s)}{Q_{i(s)}(A_s)}.
\]
Note that $\delta_s$ is determined before $A_s$ is sampled.
Under the comparison distribution, the conditional second
moment of each included factor is $1+\delta_s$.
The squared running likelihood ratio divided by the product of
$1+\delta_s$ over the included steps is a martingale.
Since $\prod_{s<\tau}(1+\delta_s)\le\emm^{\varepsilon_n}$, we have
\[
 \E\big[L_{\rm stop}(\boldsymbol Y)^2\big]\le\emm^{o(1)}.
\]
This bound holds for every choice of root labels. Their joint spin
distribution has density at most $(\min_i\spinmarg(i))^{-4}$ relative
to independent $\spinmarg$ roots.
On the event $\tau=\infty$, the stopped likelihood ratio
coincides with the full likelihood ratio. By Claim~2, the
complementary event has probability
$\emm^{-\Omega((\log n)^2)}$ for the planted record
$\widehat{\boldsymbol Y}$.
Cauchy--Schwarz now gives (i), with the excluded events
contributing $\emm^{-\Omega((\log n)^2)}$.
\end{proof}

\subsection{The tree recursion and cut bounds}\label{sec:tree-recursion}
Recall that $\eta(\matP)$ is the total-variation contraction coefficient
of the broadcast matrix $\matP$.
For a vertex $v$ with $k$ children, let
$p_a=\{p_a(i)\}_{i\in[q]}$ denote the marginal of the
$a$-th child in its descendant subtree, for $a\in[k]$. We can compute the marginal at $v$ from the collection of vectors $\boldsymbol p=(p_a)_{a\in[k]}$ using tree recursions. Set in particular
\begin{equation}\label{eq:tree-recursion}
 A_i(p)=\sum_j\matK_{ij}p(j),\qquad
 Z(\boldsymbol p)=\sum_i\spinmarg(i)\prod_{a=1}^k A_i(p_a),\qquad
 F_i(\boldsymbol p)=\frac{\spinmarg(i)\prod_{a=1}^k A_i(p_a)}
                              {Z(\boldsymbol p)}.
\end{equation}
The marginal at $v$ is then given by $F(\boldsymbol p)=\{F_i(\boldsymbol p)\}_{i\in[q]}$; note here that we consider only compatible boundary conditions, for which the denominator is
positive. A free leaf has marginal $\spinmarg$ and a fixed leaf
has a point-mass marginal, with empty products giving $F=\spinmarg$.

When all children but one have marginal $\spinmarg$, $Z=1$ and
$F(p,\spinmarg,\ldots,\spinmarg)=p\matP$, using row-vector notation.
For the bias vectors $x_a=\{x_a(i)\}_{i\in[q]}=p_a-\spinmarg$, $a\in[k]$, this implies
\begin{equation}\label{eq:tree-quadratic-remainder}
 \big\|F(\boldsymbol p)-\spinmarg-\sum_a x_a\matP\big\|_{\spinmarg^{-1}}
       \le C\sum_{a<b}\|x_a\|_{\spinmarg^{-1}}\|x_b\|_{\spinmarg^{-1}},
 \quad
 |Z(\boldsymbol p)-1|\le C\sum_{a<b}\|x_a\|_{\spinmarg^{-1}}\|x_b\|_{\spinmarg^{-1}}.
\end{equation}
Here $\|x\|_{\spinmarg^{-1}}^2=\sum_i x(i)^2/\spinmarg(i)$.
To justify the first bound with hard constraints, use bounded mixed
derivatives on a neighbourhood of the union of the single-child axes,
where $Z$ is bounded away from zero. Outside that neighbourhood the
sum on the right is bounded below and both the output and the linear
term are bounded. Thus no positivity assumption on every entry of
$\matM$ is needed.

\begin{lemma}\label{lem:one-child}
There are $C,\varepsilon_0>0$ such that the following holds for
every integer $1\le k\le d$ and $0\le\varepsilon\le\varepsilon_0$.
Let $p_2,\ldots,p_k$ be probability vectors on $[q]$ satisfying
$\sum_{a=2}^k\|p_a-\spinmarg\|_{\TV}\le\varepsilon$.
Then, for all probability vectors $p,p'$ on $[q]$,
\[
 \|F(p,p_2,\ldots,p_k)-F(p',p_2,\ldots,p_k)\|_{\TV}
 \le(\eta(\matP)+C\varepsilon)\|p-p'\|_{\TV}.
\]
\end{lemma}
\begin{proof}
With the other children equal to $\spinmarg$, the map is $p\mapsto p\matP$,
whose Lipschitz constant in total variation is $\eta(\matP)$.
Its denominator is identically one on this whole simplex.
The derivative of the normalised map therefore changes by
$O(\varepsilon)$ uniformly when the other marginals are perturbed.
Integrating along the segment between $p,p'$ proves the claim.
\end{proof}

Recall that a set of vertices in a rooted tree is an \emph{antichain} if no vertex in the set is an ancestor of another.

\begin{lemma}\label{lem:sparse-cuts}
Let $\eta(\matP)<\zeta<1$. There are $\varepsilon>0$ and $C\ge1$
such that the following holds for every finite tree rooted at
$\varrho$ and of maximum degree $d$. Suppose its descendant marginals
$p_v$, computed from compatible boundary marginals using
\eqref{eq:tree-recursion}, satisfy
$\sum_{w\ {\rm child\ of}\ v}\|p_w-\spinmarg\|_{\TV}\le\varepsilon$
at each internal vertex. For every integer $k\ge0$ and antichain
$\Upsilon$ of at most $k$ vertices, replace their marginals by any
compatible probability vectors and let $\widetilde p_{\varrho}$ be
the resulting root marginal. Then
\[
 \|\widetilde p_{\varrho}-p_{\varrho}\|_{\TV}
       \le C^k\sum_{v\in\Upsilon}\zeta^{\operatorname{dist}(\varrho,v)}.
\]
\end{lemma}
\begin{proof}
Choose $\varepsilon$ so the one-child bound is at most $\zeta$ when
the other child-bias sum is at most $2\varepsilon$.
For arbitrary simultaneous changes from a clean vector, the coarser
bound $C_*\sum_w\|\widetilde p_w-p_w\|_{\TV}$ holds: if this sum is
at least $\varepsilon$, use the diameter of the simplex; otherwise
change the coordinates one at a time in the above neighbourhood.
At a vertex with one affected child propagate with coefficient
$\zeta$. At a vertex with two or more affected children use $C_*$.
The minimal subtree joining $k$ cuts to the root has at most $k-1$
branching vertices. Induction, charging a factor $C_*/\zeta$ at each
such vertex, proves the estimate.
\end{proof}

\subsection{Quantitative non-reconstruction}\label{sec:tree-moments}
Let $T_\ell$ be the complete $D$-ary tree of height $\ell$.
Sample the spin at the root $\varrho$ from $\spinmarg$ and
broadcast it down $T_\ell$ using the transition matrix $\matP$.
Let $\boldsymbol\xi_\ell$ denote the resulting spins at level
$\ell$ and $\refmu_{T_\ell,\varrho}^{\boldsymbol\xi_\ell}$
the conditional distribution of the root spin given these spins.
Set
$X_\ell=\{X_\ell(i)\}_{i\in[q]}=\refmu_{T_\ell,\varrho}^{\boldsymbol\xi_\ell}-\spinmarg$.
This random vector has mean zero by the tower property. By \REC,
$\E[\|X_\ell\|_{\spinmarg^{-1}}^2]\to0$; deleting one root branch from the
$d$-regular tree only removes observations.

\begin{lemma}\label{lem:tree-moments}
Assume \REC\ and \DEC, and recall $\zeta=D^{-(1-\rho_0)}$.
For every real $r\ge1$ there is $C_r>0$ such that, for every
integer $\ell\ge0$ and the broadcast boundary $\boldsymbol\xi_\ell$,
\begin{equation}\label{eq:tree-moment-bound}
 \E\big[\|\refmu_{T_\ell,\varrho}^{\boldsymbol\xi_\ell}-\spinmarg\|_{\TV}^r\big]
       \le C_r\zeta^{r\ell/2}.
\end{equation}
The same bound holds uniformly over subtrees of $T_\ell$ containing
its root, observing only their depth-$\ell$ vertices and leaving earlier leaves free. Allowing at most $d$ children at the root changes only $C_r$.
\end{lemma}
\begin{proof}
Let $\theta$ be the largest absolute nontrivial eigenvalue of $\matP$.
Reversibility identifies it with the operator norm on centred vectors
in $\|\cdot\|_{\spinmarg^{-1}}$, and $\theta\le\eta(\matP)$.
By \DEC, $D\theta^2\le\zeta<1$.
Sample $D$ independent copies $X_1,\ldots,X_D$ of $X_\ell$ and
write $\boldsymbol X=(X_a)_{a\in[D]}\in(\mathbb R^q)^D$.
These are the posterior biases obtained from independent broadcasts on the child subtrees.
We use $\spinmarg+\boldsymbol X$ as shorthand for the tuple
$(\spinmarg+X_a)_{a\in[D]}$.
Given parent spin $i$, the likelihood ratio of the boundary
of subtree $a$ relative to its independent broadcast distribution
is, by Bayes' rule,
\[
 \sum_j\matP_{ij}\frac{\spinmarg(j)+X_a(j)}{\spinmarg(j)}
 =A_i(\spinmarg+X_a).
\]
Since the subtrees are conditionally independent given the
parent spin, multiplying these ratios and averaging over
$i\sim\spinmarg$ gives the joint density relative to the
product of the independent boundary distributions
\[
 Z(\spinmarg+\boldsymbol X)
 =Z(\spinmarg+X_1,\ldots,\spinmarg+X_D)
 =\sum_i\spinmarg(i)\prod_{a=1}^D A_i(\spinmarg+X_a).
\]
Consequently, writing $m_r(\ell)=\E[\|X_\ell\|_{\spinmarg^{-1}}^r]$,
\begin{equation}\label{eq:tree-moment-recursion}
 m_r(\ell+1)=\E\big[
       Z(\spinmarg+\boldsymbol X)\|F(\spinmarg+\boldsymbol X)-\spinmarg\|_{\spinmarg^{-1}}^r\big].
\end{equation}
The expectation is over the independent copies $\boldsymbol X$.
On the set $Z=0$, assign $F=\spinmarg$; that set has zero density
under the boundary distribution of $T_{\ell+1}$.
The quadratic remainder in~\eqref{eq:tree-quadratic-remainder}
and independence give
\begin{equation}\label{eq:tree-second-moment}
 m_2(\ell+1)\le D\theta^2m_2(\ell)+C m_2(\ell)^{3/2}.
\end{equation}
Indeed the cross terms in the square of $\sum_aX_a\matP$ vanish.
Every mixed remainder has a child appearing twice and another at
least once, or two children appearing twice, and is bounded by
$C m_2^{3/2}$ or $C m_2^2$, respectively. The vectors and $Z$ are
uniformly bounded. Non-reconstruction makes $m_2$ tend to zero, so
the recursion eventually contracts at rate $(1+\zeta)/2<1$.
In particular, $\sum_{\ell\ge0}\sqrt{m_2(\ell)}<\infty$.
Using $D\theta^2\le\zeta$ and iterating once more gives
\[
 m_2(\ell)\le m_2(0)\zeta^\ell
 \prod_{j=0}^{\ell-1}\big(1+C\zeta^{-1}\sqrt{m_2(j)}\big)
 \le C'\zeta^\ell,
\]
where the product is bounded by the summability just established.

For an even integer $r\ge4$, expand the polynomial
$\|\sum_aX_a\matP\|_{\spinmarg^{-1}}^r$.
A child index appearing once has expectation zero. Terms using one
child contribute at most $D\theta^r m_r(\ell)$; every other surviving
term is a product of moments of orders between $2$ and $r-2$, with
total order $r$. Young's inequality and the quadratic remainder
therefore give, for every $\varepsilon>0$,
\[
 m_r(\ell+1)\le
 \big((1+\varepsilon)D\theta^r+C_{\varepsilon,r}\sqrt{m_2(\ell)}\big)
       m_r(\ell)+C_{\varepsilon,r}\zeta^{r\ell/2},
\]
assuming the lower even moments already have the desired bound.
Odd intermediate moments follow by interpolation. Since
$D\theta^r\le D^{1-r/2}\zeta^{r/2}<\zeta^{r/2}$, choose $\varepsilon$
small and then $\ell$ large; a geometric summation proves the claim.
Interpolation gives every real $r\ge1$, and equivalence of the two
norms gives~\eqref{eq:tree-moment-bound}.

For a subtree, its observed boundary is a subset of the complete
level. The root posterior is a conditional expectation of the complete
tree posterior, so conditional Jensen proves the uniform extension.
For $d$ children at the root, the same remainder bound and the child
moment estimates change only the constant.
\end{proof}
The estimate also holds conditional on any prescribed root spin,
with an extra factor at most $1/\min_i\spinmarg(i)$. A random tree shape
independent of its broadcast spins may be conditioned on first.

\subsection{Geometry and tameness of planted explorations}\label{sec:graph-geometry}
\subsubsection{Residual half-edges in an exploration}\label{sec:residual-cap}
The completion depends on the residual spin counts. An exploration
contains few residual half-edges when few remain globally.
Recall that $r_v(H_t)=d-\deg_{H_t}(v)$ counts them at $v$ and
$R_t=dn-2t$ is their total; $B_{H_t,L}(\mathcal R)$ is the pruned
resampling set from Section~\ref{sec:block}.
\begin{lemma}\label{lem:residual-cap}
Let $G$ be an $n$-vertex $d$-regular multigraph, let $\ro$ be its
uniform edge order, and let $\rH_t$ contain its first $t$ pairs.
For $C_0$ sufficiently large, except with probability
$n^{-\Omega(\log\log n)}$ over $\ro$, simultaneously for every
integer $0\le t\le m$ and every $\mathcal R\subseteq[n]$ with
$|\mathcal R|\le4$,
\[
 \sum_{v\in B_{\rH_t,L}(\mathcal R)}r_v(\rH_t)
       \le C_0(R_tn^{-1/2+6\rho_0/5}+\log\log n).
\]
\end{lemma}
Its proof is in Appendix~\ref{app:residual-cap}.

\subsubsection{Tame planted explorations}\label{sec:planted-tameness}
Recall
\[
 L=\big\lfloor(1/2+\rho_0)\log_D n\big\rfloor,\quad
 h=\big\lfloor(1/2-\rho_0)\log_D n\big\rfloor,\quad
 \ell_0=\lfloor L/2\rfloor,\quad
 \zeta=D^{-(1-\rho_0)}.
\]
For $B=B_{H,L}(\mathcal R)$, fix a realisation $(\widehat T,\widehat\xi)$
of the augmented forest in Lemma~\ref{lem:forest-comparison}. Vertices
belonging to $H$ and their marks remain distinguished. Write $\widehat T_v$
for the descendant tree of $v$ in $\widehat T$, before pruning.
The marginal $\refmu_{\widehat T_v,v}^{\widehat\xi}$ fixes only its
spins at global depth $L$; earlier leaves are free. Recall from Section~\ref{sec:block}
that a cut fixes an excess-edge endpoint to its spin in $\sigma$
and removes its strict descendants. Cuts from edges in
$\exc_h(B)$ are early; the remaining cuts are deep. Applying
all these cuts gives $\refmu_{H,v}^{B,\sigma}$.

\begin{definition}[$\sigma$-tameness]\label{def:tame-roots}
Call $(\widehat T,\widehat\xi)$ $\sigma$-tame if:
\begin{enumerate}[label=(\roman*)]
\item At each exploration root,
$\|\refmu_{\widehat T_v,v}^{\widehat\xi}-\spinmarg\|_{\TV}\le n^{-1/4-\rho_0/8}$.
\item At each vertex of depth at most $h$,
$\|\refmu_{\widehat T_v,v}^{\widehat\xi}-\spinmarg\|_{\TV}\le n^{-\rho_0/2}$.
\item There are at most $n^{5\rho_0/2}$ excess edges, and each descendant
subtree rooted at depth $\ell_0$ contains at most
$\sqrt{\log\log n}$ excess-edge endpoint incidences.
\item The early excess edges satisfy $|\exc_h(B)|\le\sqrt{\log\log n}$.
\item The resampling set satisfies
$\sum_{v\in B}r_v(H)
       \le C_0(R_Hn^{-1/2+6\rho_0/5}+\log\log n)$.
\end{enumerate}
We say that $B_{H,L}(\mathcal R)$ has tame $\sigma$-marginals if
at least one realisation $(\widehat T,\widehat\xi)$ is $\sigma$-tame. Incidences count repeated endpoints and loops with
multiplicity.
\end{definition}

For distinct candidates $e,e'$ whose union contains at most one
half-edge at each vertex, call the pair $\sigma$-tame if
$B_{H,L}(e\cup e')$ has tame $\sigma$-marginals, using $e\cup e'$
as the selected root half-edges in the construction. Set
\[
 \theta(H,\sigma)=\frac1{|\mathcal U(H)|^2}
 \sum_{\substack{e,e'\in\mathcal U(H),\ e\ne e'\\
                  v|_{e\cup e'}\ \text{injective}}}
 \one\big\{(e,e')\text{ is not }\sigma\text{-tame}\big\}.
\]
Here $v(a)$ is the vertex incident to the half-edge $a$.
A shared half-edge is allowed and gives three roots.
This is a function of the actual prefix and configuration; the
algorithm need not construct an augmentation.

\begin{lemma}\label{lem:planted-tameness}
Assume \REC, \DEC\ and \MAX.
Uniformly over integers $0\le t<\mtilde$,
\[
 \mathsf Q_n\big(\theta(\widehat{\rH}_t,\rsigma)>n^{-2}\big)
       =n^{-\omega(1)}.
\]
\end{lemma}
\begin{proof}
Given $(\widehat{\rH}_t,\rsigma)$, choose $\re,\reprime$
independently and uniformly from $\mathcal U(\widehat{\rH}_t)$, and consider the event that
$\re\ne\reprime$ and their union contains at most one half-edge at
each vertex. Their union then specifies three or four unmatched
half-edges at distinct vertices. We show that the
probability that the resulting augmented forest fails one of the
tameness conditions is
$n^{-\omega(1)}$. The residual-count condition follows from
Lemma~\ref{lem:residual-cap} with failure probability $n^{-\omega(1)}$: under
the planted distribution $\mathsf Q_n$ from~\eqref{eq:planted-law},
the edge order remains uniform conditional on
$(\widehat{\rG},\rsigma)$.

\medskip\noindent\textbf{The number of excess edges.}
Condition on $\sigma$ and counts for which the prefix is
$\spinmarg$-balanced, as permitted by Lemma~\ref{lem:profile}.
The selected root half-edges change these counts by at most four.
Use the exposure from Lemma~\ref{lem:forest-comparison}: a half-edge
is chosen uniformly among the still unclassified labels of the
required spin. These pools have size $\Theta(n)$ throughout the
$O(D^L)=o(n)$ queries. Thus the conditional probability of selecting
any specified compatible half-edge is at most $C/n$, uniformly in $t$.

An excess edge is recorded when the chosen half-edge belongs to an already
discovered vertex. To record an excess edge of depth at most $h$,
we need only consider queries from vertices at depth at most $h$.
There are at most $CD^h$ such queries, and at most $CD^h$ vertices
can have been discovered when they are processed. Thus the sum of
their conditional collision probabilities is at most
$CD^{2h}/n\le Cn^{-2\rho_0}$. The same argument for the full
exploration gives $CD^{2L}/n\le Cn^{2\rho_0}$.

Applying the Bernoulli tail bound\footnote{Let $X=\sum_s I_s$ be
a sum of successive zero-one indicators and let $p_s$ be the
conditional probability that $I_s=1$ given the history before
step $s$. If $\sum_s p_s\le a$ almost surely, then
$\Prb(X\ge k)\le(\emm a/k)^k$ for $k\ge a>0$. This follows by
bounding the conditional exponential moment at each step.}
to the two collision counts gives
\[
 \Prb\big(|\exc_h(B)|>\sqrt{\log\log n}\big)=n^{-\omega(1)},
 \qquad
 \Prb\big(|\exc(B)|>n^{5\rho_0/2}\big)=n^{-\omega(1)}.
\]

We also need the excess endpoints to be spread among the subtrees
rooted at depth $\ell_0$. Fix one possible position $x$ at that
depth in the ordered discovery forest. If it is reached, the subtree
below it contains at most $CD^{L-\ell_0}$ vertices. Queries from this
subtree can collide with any of the at most $CD^L$ discovered
vertices; queries from outside can hit one of its at most
$CD^{L-\ell_0}$ vertices. In either direction the sum of conditional
collision probabilities is bounded by
\[
 a_x\le\frac{CD^{2L-\ell_0}}n
      =O(n^{-1/4+3\rho_0/2}).
\]
A vertex is assigned to this subtree when it is first discovered,
so these estimates condition only on information already exposed.
Each collision contributes at most two endpoint incidences. The
Bernoulli bound at $k=\tfrac12\sqrt{\log\log n}$, followed by a
union bound over the $O(D^{\ell_0})$ possible positions, proves
condition~(iii) of Definition~\ref{def:tame-roots} with probability
$1-n^{-\omega(1)}$.

\medskip\noindent\textbf{The uncut tree marginals.}
Set $p=t/m$ and let $k$ be the number of selected root vertices.
Sample $(\rTree,\rxi)\sim\mathbb T_{p,k,L}$ and apply
Lemma~\ref{lem:tree-moments}, first conditioning on the tree shape.
Write $\rTree_v$ for the descendant tree of $v$.
At a root, the remaining depth is $L$, and hence for every fixed
moment order $r$,
\[
 \E\big[\|\refmu_{\rTree_v,v}^{\rxi}-\spinmarg\|_{\TV}^r\big]
 \le C_r n^{-(1/4+\rho_0/4-\rho_0^2/2)r}.
\]
At a vertex of depth at most $h$, the remaining depth is at least
$L-h$, giving the bound $C_r n^{-(1-\rho_0)\rho_0r}$ instead.
These decay exponents exceed the exponents in the tameness
thresholds by, respectively,
$\rho_0/8-\rho_0^2/2>0$ and $\rho_0/2-\rho_0^2>0$.
Markov's inequality and a union bound over $O(D^L)$ vertices therefore
give a failure probability smaller than any inverse polynomial,
by taking the fixed moment order sufficiently large.

Lemma~\ref{lem:forest-comparison}(i), applied to the indicator of
this failure event, transfers the bound to
$(\widehat{\rTree},\widehat{\rxi})$. Its square-root loss and additional
$\emm^{-\Omega((\log n)^2)}$ term preserve $n^{-\omega(1)}$.
Together with the geometric bounds, this shows that
$(\widehat{\rTree},\widehat{\rxi})$ is $\rsigma$-tame except with
probability $n^{-\omega(1)}$. Recall that a single $\rsigma$-tame realisation of the
augmented forest suffices for the candidate pair
$(\re,\reprime)$ to be $\rsigma$-tame.

Finally, given $(\widehat{\rH}_t,\rsigma)$, the probability
that $(\re,\reprime)$ contributes to the sum defining $\theta$
is exactly $\theta(\widehat{\rH}_t,\rsigma)$, since all
ordered pairs of candidates are equally likely.
Thus $\E_{\mathsf Q_n}[\theta]=n^{-\omega(1)}$, and
\[
 \mathsf Q_n\big(\theta>n^{-2}\big)
 \le n^2\E_{\mathsf Q_n}[\theta]=n^{-\omega(1)}.
\]
This proves the lemma.
\end{proof}

\subsection{From clean trees to the conditional forest}
\label{sec:tame-marginal-proof}
Recall the tame marginals in Definition~\ref{def:tame-roots} and
$\zeta=D^{-(1-\rho_0)}$. Here $L$ is the exploration depth, and $h$
separates early from deep cuts. The depth $\ell_0$ specifies the
descendant subtrees in which we bound the number of cut endpoints,
while $h'<h$ leaves room for the influence of deep cuts to decay.
Set $h'=\lfloor(1/2-6\rho_0/5)\log_D n\rfloor$. For a $\sigma$-tame
realisation of the augmented forest, let
$p_v^{\mathrm d}=\{p_v^{\mathrm d}(i)\}_{i\in[q]}$ be the
marginal at $v$ in its descendant tree after the deep cuts, with
the inherited boundary spins fixed. For a nonroot vertex $v$,
write $\matP_v^{\mathrm d}$ for the transition matrix from its
parent to $v$. Its entries, whenever the denominator is positive,
are
\[
 (\matP_v^{\mathrm d})_{ij}
 = \frac{\matK_{ij}p_v^{\mathrm d}(j)}
        {\sum_k\matK_{ik}p_v^{\mathrm d}(k)}.
\]

\begin{lemma}\label{lem:tame-marginals}\label{lem:cut-marginals}
Assume \REC\ and \DEC. Let $H$ be a partial pairing,
$\sigma\in\Omega(H)$, and $\mathcal R\subseteq[n]$ with
$|\mathcal R|\le4$. If $B=B_{H,L}(\mathcal R)$ has tame
$\sigma$-marginals, then
\begin{equation}\label{eq:tame-root-fourth}
 \sum_{v\in \mathcal{R}}\|\refmu_{H,v}^{B,\sigma}-\spinmarg\|_{\TV}^4
 \le(\log n)^{o(1)}
 \big(n^{-1-\rho_0/2}
       +\sum_{f\in\exc_h(B)}
           \zeta^{4\min\{\operatorname{depth}(f),\ell_0\}}\big).
\end{equation}
Uniformly over $\sigma$-tame realisations,
\[
 \max_{\operatorname{depth}(v)\le h'}
 \|p_v^{\mathrm d}-\spinmarg\|_{\TV}=o(1).
\]
For every nonroot vertex $v$ of depth at most $h'$, all rows of
$\matP_v^{\mathrm d}$ are defined, and
\[
 \operatorname{supp}(\matP_v^{\mathrm d})=\operatorname{supp}(\matP),
 \qquad
 \max_{i,j:\,\matP_{ij}>0}
 \left|\frac{(\matP_v^{\mathrm d})_{ij}}{\matP_{ij}}-1\right|=o(1),
 \qquad
 \eta(\matP_v^{\mathrm d})<\zeta.
\]
\end{lemma}

\begin{proof}
Fix a $\sigma$-tame augmented forest $(\widehat T,\widehat\xi)$.
Write $p_v=\refmu_{\widehat T_v,v}^{\widehat\xi}$ for its descendant
marginal before cuts, and $p_v^{\rm d},p_v^{\rm all}$ for the marginals
after deep cuts and after all cuts. Each cut fixes its endpoint to the incoming spin and
deletes its strict descendants.
There are at most $2n^{5\rho_0/2}$ deep endpoint incidences and at most
$\sqrt{\log\log n}$ in each depth-$\ell_0$ descendant subtree.
Collapse every change below depth $h$ into a changed marginal at
depth $h$. Lemma~\ref{lem:sparse-cuts} gives, for
$\ell_0\le\operatorname{depth}(v)\le h'
=\lfloor(1/2-6\rho_0/5)\log_D n\rfloor$,
\begin{equation}\label{eq:deep-intermediate-bound}
 \|p_v^{\rm d}-p_v\|_{\TV}
       \le n^{o(1)}\zeta^{h-\operatorname{depth}(v)}=o(1).
\end{equation}
The original child-bias sums are $O(n^{-\rho_0/2})$.
Above depth $\ell_0$, the total propagated change is at most
$n^{5\rho_0/2+o(1)}\zeta^{h-\ell_0}=n^{-1/4+17\rho_0/4-3\rho_0^2/2+o(1)}$.
It is therefore small enough for repeated use of the one-child
contraction. At each exploration root this gives
\begin{equation}\label{eq:deep-root-bound}
 \|p_v^{\rm d}-p_v\|_{\TV}
 \le n^{5\rho_0/2+o(1)}\zeta^h
 =n^{-1/2+4\rho_0-\rho_0^2+o(1)}=o(n^{-1/4-\rho_0/8}).
\end{equation}
These are bottom-up estimates: sum the depth-$h$ contributions below
each child before applying Lemma~\ref{lem:one-child}.
They also show that, after the deep cuts, all descendant marginals
through depth $h'$ are $\spinmarg+o(1)$.

For such a child marginal $p_v^{\rm d}$, the conditional transition
given parent spin $i$ is
\[
 \frac{\matK_{ij}p_v^{\rm d}(j)}
      {\sum_k\matK_{ik}p_v^{\rm d}(k)}.
\]
It has the same support as $\matP$, is relatively $1+o(1)$ close on
that support, and its Dobrushin coefficient is below any chosen
constant between $\eta(\matP)$ and $\zeta$, for sufficiently large
$n$. This proves the transition assertion.

There are at most $2\sqrt{\log\log n}$ early cuts. Retain only the
nearest ones on a path, and represent any cut below $\ell_0$ by an
arbitrary change at its depth-$\ell_0$ ancestor.
The resulting antichain has at most this many members.
Apply Lemma~\ref{lem:sparse-cuts} in the tree above
$\ell_0$ after the deep cuts. Its loss is $C^{O(\sqrt{\log\log n})}=(\log n)^{o(1)}$.
Combining with the clean root bound and~\eqref{eq:deep-root-bound},
then using $(\sum_{a=1}^k x_a)^4\le k^3\sum_a x_a^4$, proves
\eqref{eq:tame-root-fourth}. A root fixed by a cut contributes its depth-zero
term and causes no exception.
\end{proof}

\section{Completion weights and score estimates}\label{sec:local-estimates}
We compare residual spin counts under different root pinnings
and use these comparisons to control the completion weights.
This gives the variance estimate for individual updates and the
bound on the terminal score.

\subsection{Sensitivity of residual spin counts}
The same tree contraction controls how changing a root spin affects
the residual counts. We record this separately from the completion
weights. Recall that $r_v(H)=d-\deg_H(v)$ is the number of residual
half-edges at $v$.

\begin{lemma}\label{lem:tree-count-stability}
Assume \REC\ and \DEC. Let $H$ be a partial pairing,
$\sigma\in\Omega(H)$, and $\mathcal R\subseteq[n]$ with
$|\mathcal R|\le4$. Suppose $B=B_{H,L}(\mathcal R)$ has tame
$\sigma$-marginals, and set $M=\sum_{v\in B}r_v(H)$.
There are $1\le s_1\le s_2$ with
\begin{equation}\label{eq:local-score-scales}
 s_1\le n^{o(1)}(1+\min\{n^{2/15},M\}),\qquad
 s_2\le n^{o(1)}(1+\min\{n^{1/3},M\}),
\end{equation}
such that the following hold. A root assignment is feasible if it
has positive probability under $\refmu_H^{B,\sigma}$.
\begin{enumerate}[label=(\roman*),wide=0pt,labelsep=.5em]
\item For every two feasible assignments
$\boldsymbol x,\boldsymbol x'\in[q]^{\mathcal R}$ differing at one root,
there is a coupling $(\rtau^{\boldsymbol x},\rtau^{\boldsymbol x'})$
of the corresponding conditional distributions
$\refmu_H^{B,\sigma}(\,\cdot\mid\tau|_{\mathcal R}=\boldsymbol x)$ and
$\refmu_H^{B,\sigma}(\,\cdot\mid\tau|_{\mathcal R}=\boldsymbol x')$
such that
\[
 \E\big[\|\boldsymbol R_{H,\rtau^{\boldsymbol x}}
       -\boldsymbol R_{H,\rtau^{\boldsymbol x'}}\|_1\big]\le s_1.
\]
The coupled configurations agree on every other tree component.
\item For every feasible $\boldsymbol x$, sample
$\rtau^{\boldsymbol x}\sim\refmu_H^{B,\sigma}
(\,\cdot\mid\tau|_{\mathcal R}=\boldsymbol x)$. For every real $t\ge1$,
\begin{equation}\label{eq:local-score-count-tail}
 \Prb\big[\|\boldsymbol R_{H,\rtau^{\boldsymbol x}}
       -\E[\boldsymbol R_{H,\rtau^{\boldsymbol x}}]\|_1>ts_2\big]
       \le C\emm^{-ct^2},
\end{equation}
where $C,c>0$ are independent of $H,\sigma,\mathcal R,\boldsymbol x$.
\end{enumerate}
\end{lemma}
\begin{proof}
Recall $h'=\lfloor(1/2-6\rho_0/5)\log_D n\rfloor$.
After the deep cuts, Lemma~\ref{lem:tame-marginals} makes the
transition matrices through depth $h'$ relatively $1+o(1)$ close to
$\matP$, with the same support. Choose
$\eta(\matP)<\zeta_0<\zeta$ so their contraction factors are at most
$\zeta_0$. A recursive maximal coupling propagates a root disagreement
with probability at most $\zeta_0^a$ to depth $a\le h'$.
Beyond $h'$ we use the bound one for each further transition.

We first check the cost of the at most
$k=2\sqrt{\log\log n}$ early cuts. On a root-to-vertex path, an
off-path branch containing a cut supplies a nonnegative likelihood
at its attachment vertex. There are at most $k$ such attachments.
Split the path there. On a segment of length $\ell$, let
$\matP_1,\ldots,\matP_\ell$ be the kernels before the early cuts,
let $g_\ell=\{g_\ell(i)\}_{i\in[q]}\in\mathbb R_{\ge0}^q$ be the nonzero terminal likelihood, and set
$g_s=\matP_{s+1}\cdots\matP_\ell g_\ell$.
The conditioned kernel satisfies
\[
 (\matP_{s,g_s})_{ij}
   =\frac{(\matP_s)_{ij}g_s(j)}{(\matP_sg_s)(i)},\qquad
 \eta(\matP_{s,g_s})\le
       \frac{\max g_s}{\min g_s}\,\eta(\matP_s)
       \quad\text{if }g_s>0.
\]
The inequality follows by differentiating normalised averages of
test functions taking values in $[0,1]$.
Since $\eta(\matP)<1$, any two rows of $\matP$ have a common positive
entry; reversibility then makes $\matP^2$ strictly positive.
Products of two consecutive kernels therefore have every entry at
least $c>0$. For $\ell-s\ge2$, this gives
$\min g_s\ge c\sum_i g_\ell(i)$, while contraction gives
$\max g_s-\min g_s\le\zeta_0^{\ell-s}\sum_i g_\ell(i)$.
Thus $\max g_s/\min g_s\le1+C\zeta_0^{\ell-s}$.
The last two edges use the bound one on feasible rows, so the
recursive coupling on the segment has contraction at most
\[
 C\zeta_0^\ell\prod_{t\ge2}(1+C\zeta_0^t)
       \le C'\zeta_0^\ell.
\]
Short segments satisfy the same bound after increasing $C'$.
Splitting at the attachments costs $C^{k+1}$ overall. Cuts below
depth $h'$ enter as terminal likelihoods; a cut on the path stops
the disagreement.

For $\boldsymbol x,\boldsymbol x'$ differing at one root, use this
recursive coupling in that root's tree. Sample identical spins in
every other component, independently of this coupling.
Summing the disagreement probabilities over vertices, with weights
$r_v(H)\le d$, bounds the expected count change by
$C^{k+1}D^L\zeta^{h'}$. The deterministic bound is $2M$.
The exponent of $D^L\zeta^{h'}$ in $n$ is
$27\rho_0/10-6\rho_0^2/5\le2/15$, proving (i) with the stated $s_1$.

For concentration, reveal the spins in breadth-first order with all
cuts and the root assignment imposed. Changing a revealed spin at
depth $a\le h'$ changes the expected remaining count by at most
$C^{k+1}D^{L-h'}(D\zeta)^{h'-a}$; below $h'$ use $CD^{L-a}$.
There are $O(D^a)$ vertices at depth $a$. Since $D\zeta^2<1$, the
sum of the squared martingale bounds is at most
$C^{2k+O(1)}D^{2L-h'}$. Azuma's inequality for each count coordinate
therefore gives a Gaussian tail on scale $n^{o(1)}D^{L-h'/2}$.
Its exponent is $1/4+8\rho_0/5<1/3$.
The distance from the mean is also at most $2M$ deterministically.
Combining these bounds proves (ii) with the stated $s_2$.
\end{proof}

\subsection{The completion factor and the local score bound}
\label{sec:completion-local}
Recall that $\nu_H$ is the completion measure and $\refmu_H$ the
broadcast distribution. Their conditional distributions are related by
\eqref{eq:centred-completion-density}, through the average matching
weight $h_R$. Explicitly, for an even integer $R\ge2$ and
$\boldsymbol k\in\mathbb Z_{\ge0}^q$ with $\sum_i k_i=R$, give
$R$ labelled half-edges spins $\xi_1,\ldots,\xi_R$ with exactly
$k_i$ of spin $i$, and set
\begin{equation}\label{eq:matching-completion-weight}
 h_R(\boldsymbol k)=\frac1{(R-1)!!}
       \sum_{\mathfrak m}\prod_{ab\in\mathfrak m}\matK_{\xi_a,\xi_b},
\end{equation}
where the sum is over all perfect matchings of these half-edges.
This average depends only on $\boldsymbol k$; set $h_0(\boldsymbol0)=1$.
It has the same recurrence as $p_R$ with $\matM$ replaced by $\matK$.
To verify~\eqref{eq:centred-completion-density}, set $a_i=\sum_j\matM_{ij}\cavmarg(j)$.
By~\eqref{eq:cavity-fixed-point}--\eqref{eq:general-tree-data},
$\spinmarg(i)\propto a_i^d$ and
$\matK_{ij}=c\matM_{ij}/(a_i a_j)$ for a common constant $c$.
On every completed $d$-regular pairing these vertex factors cancel.
Averaging the remaining pairs proves~\eqref{eq:centred-completion-density}.

The next estimate says that deleting two half-edges barely changes
the completion factor when the spin counts are close to $R\spinmarg$.

\begin{lemma}\label{lem:completion-smooth}
Assume \DEC. There are constants $C,\varepsilon_0>0$ and an
integer $R_0\ge2$, depending only on $\matP,\spinmarg$, such that
for every even integer $R\ge R_0$, every
$\boldsymbol k\in\mathbb Z_{\ge0}^q$ with
$\sum_i k_i=R$ and $\|\boldsymbol k-R\spinmarg\|_1\le\varepsilon_0R$,
and all $i,j\in[q]$, the weights below are positive and
\[
 \bigg|\frac{h_{R-2}(\boldsymbol k-\unit{i}-\unit{j})}
                 {h_R(\boldsymbol k)}-1\bigg|
 \le \frac{C(\|\boldsymbol k-R\spinmarg\|_1+1)}R.
\]
\end{lemma}
\begin{proof}
Write $\rho=\{\rho_i\}_{i\in[q]}=\boldsymbol k/R$. The factorial enumeration and
Stirling calculation in Appendix~\ref{app:matching-weights} give
\begin{equation}\label{eq:completion-deletion-asymptotic}
 \frac{h_{R-2}(\boldsymbol k-\unit{i}-\unit{j})}
      {h_R(\boldsymbol k)}
 =\frac{z_i(\rho)z_j(\rho)}{\rho_i\rho_j}
       \big(1+O(R^{-1})\big),
\end{equation}
uniformly for $\rho$ near $\spinmarg$. Here $z(\rho)=\{z_i(\rho)\}_{i\in[q]}\in(0,\infty)^q$ is the
smooth solution of $z_i(\matK z)_i=\rho_i$, with
$z(\spinmarg)=\spinmarg$. The same calculation gives positivity
of the weights for sufficiently large $R$.
Since $z(\spinmarg)=\spinmarg$, the leading factor in
\eqref{eq:completion-deletion-asymptotic} differs from one by
$O(\|\rho-\spinmarg\|_1)$. This proves the bound.
\end{proof}

We will also use two consequences for changing half-edge spins.
To compare $\boldsymbol k$ and $\boldsymbol k+\unit{i}-\unit{j}$,
delete a spin-$j$ half-edge from the former and a spin-$i$ half-edge
from the latter, together with the same second half-edge in both.
Dividing the two instances of
\eqref{eq:completion-deletion-asymptotic} gives
\begin{equation}\label{eq:completion-relabel-asymptotic}
 \log\frac{h_R(\boldsymbol k+\unit{i}-\unit{j})}{h_R(\boldsymbol k)}
 =\log\frac{\rho_i z_j(\rho)}{\rho_j z_i(\rho)}+O(R^{-1}).
\end{equation}
Thus this log ratio is $O((\|\boldsymbol k-R\spinmarg\|_1+1)/R)$.
If a second half-edge is relabelled, $\rho$ changes by $O(R^{-1})$,
so smoothness of $z$, together with the uniform remainder, bounds
the change in this log ratio by $C/R$.
Both conclusions hold whenever the count vectors lie in the
neighbourhood above.

Recall $R=R_H\ge\widetilde R$. The vector $\boldsymbol R_{H,\sigma}$
counts the residual half-edges by spin. The $\spinmarg$-balance condition
in Definition~\ref{def:balanced} controls these counts and the exposed
spin-pair counts; tameness also bounds the number of
residual half-edges inside $B$. As before, $\Omega^{\pl}(H)$ is the
support of $\nu_H$, and tame marginals include the actual fixed exterior
spins, including marked vertices.

With the exterior spins fixed, an edge and its helper contribute little to the score variance when the spin distribution at each endpoint is close to $\spinmarg$.
\begin{lemma}
\label{lem:completion-local}\label{lem:local-score-comparison}\label{lem:localreduction}
Assume \REC\ and \DEC. There is $C>0$ such that
the following holds. Let $H$ be a partial pairing with
$R=R_H\ge\widetilde R$ and $\sigma\in\Omega^{\pl}(H)$ such that
$(H,\sigma)$ is $\spinmarg$-balanced. Let
$e,e'\in\mathcal U(H)$ be distinct candidates (possibly sharing one half-edge) whose distinct labels
belong to distinct vertices. Set
$B=B_{H,L}(e\cup e')$ and suppose it has tame $\sigma$-marginals.
Then
\begin{equation}\label{eq:completion-local-ratio}
 \frac{\pos{\nu_H^{B,\sigma}\big[b_{H,e}-b_{H,e'}\big]}^2}
      {\big(\nu_H^{B,\sigma}\big[\pos{b_{H,e}-b_{H,e'}}\big]\big)^2}
 \le C\sum_{v\in e\cup e'}
          \|\refmu_{H,v}^{B,\sigma}-\spinmarg\|_{\TV}^4
       +\frac{n^{-\Omega(1)}}R,
\end{equation}
where $0/0=0$ and the sum is over distinct endpoint vertices.
\end{lemma}

\begin{proof}
Write $\mathcal R$ for the distinct endpoint vertices,
$\refmu=\refmu_H^{B,\sigma}$, and
$Z=\refmu\big[h_R(\boldsymbol R_{H,\tau})\big]$.
The endpoint spins belong to distinct tree components and are
independent under $\refmu$; a fixed endpoint is a one-point
component. Set $p_v=\{p_v(i)\}_{i\in[q]}=\refmu_v$ and
$\beta_v=\|p_v-\spinmarg\|_{\TV}$.
If some $\beta_v$ exceeds a sufficiently small model-dependent
constant, the ratio is at most one and the conclusion follows by
increasing $C$. We may therefore assume every root marginal is
positive and close to $\spinmarg$.

\paragraph{The affine cancellation.}
We first derive the edge-deletion identity that will underlie
the cancellation. Fix $\tau\in\Omega^{\pl}(H)$ and write
$\boldsymbol k=\boldsymbol R_{H,\tau}$. Recall from the discussion
following~\eqref{eq:matching-completion-weight} that
$\matK_{ij}=c\matM_{ij}/(a_i a_j)$, where
$a_i=\sum_j\matM_{ij}\cavmarg(j)$ and $c$ is a common constant.
Thus, for every completed pairing $G$, since each vertex has
degree $d$, we have 
\[
 w_G(\tau)
 =\prod_{xy\in E(G)}\matM_{\tau_x,\tau_y}
 =C(\tau)
   \prod_{xy\in E(G)}\matK_{\tau_x,\tau_y} \quad \mbox{ where } C(\tau):=c^{-m}\prod_{x\in V}a_{\tau_x}^d.
\]
Crucially, $C(\tau)$ is independent of the pairing $G$.
Averaging over the uniform completions of $H$ therefore gives
$\auxw_H(\tau)=C(\tau)
 \bigg(\prod_{xy\in E(H)}\matK_{\tau_x,\tau_y}\bigg)
 h_R(\boldsymbol k)$. 
For $e=uv$, inserting $e$ exposes one additional interaction
and removes two half-edges of spins $\tau_u,\tau_v$ from the
remaining matching. Hence $\auxw_{H+e}(\tau)=C(\tau)
 \bigg(\prod_{xy\in E(H)}\matK_{\tau_x,\tau_y}\bigg)
 \matK_{\tau_u,\tau_v}
 h_{R-2}(\boldsymbol k-\unit{\tau_u}-\unit{\tau_v})$. 
Taking the ratio and recalling the definition of $b_{H,e}$
in~\eqref{eq:insertion-factor}, we obtain the claimed edge-deletion identity
\begin{equation}\label{eq:local-score-edge-deletion}
 h_R(\boldsymbol R_{H,\tau})b_{H,e}(\tau)
 =\matK_{\tau_u,\tau_v}\,
 h_{R-2}(\boldsymbol R_{H,\tau}-\unit{\tau_u}-\unit{\tau_v}).
\end{equation}
For each assignment $\boldsymbol x\in[q]^{\mathcal R}$ of the
root spins, let $\rtau^{\boldsymbol x}$ be a configuration sampled
from $\refmu(\,\cdot\mid\tau|_{\mathcal R}=\boldsymbol x)$.
Suppose for a moment that we sample the root spins
$\boldsymbol X=(X_v)_{v\in\mathcal R}$ independently with common
marginal $\spinmarg$ instead of their actual marginals $p_v$.
If we replace $h_{R-2}$ by an affine function
$f(\boldsymbol k)=a+\boldsymbol t^{\mathsf T}\boldsymbol k$, with $\boldsymbol t=\{t_i\}_{i\in[q]}\in\mathbb R^q$, then
\[
 \E\big[\matK_{X_u,X_v}
 f(\boldsymbol R_{H,\rtau^{\boldsymbol X}}-\unit{X_u}-\unit{X_v})\big]
 =a+\boldsymbol t^{\mathsf T}
       \big(\E[\boldsymbol R_{H,\rtau^{\boldsymbol X}}]-2\spinmarg\big).
\]
Indeed, $\matK\spinmarg=\mathbf1$ makes the factor $\matK_{X_u,X_v}$
leave the expected count in every separate component unchanged,
and $\E[\matK_{X_u,X_v}\unit{X_u}]=\spinmarg$.
The expression is independent of $e$. Thus the difference between
the two candidate pairs comes from the marginal biases and the error
in approximating $h_{R-2}$ by an affine function.

\paragraph{The remainder bound.}
We now return to the actual root marginals $p_v$. To compare
the residual spin counts for different root assignments, we
construct a simultaneous coupling of the configurations
$\rtau^{\boldsymbol x}$ for all $\boldsymbol x\in[q]^{\mathcal R}$.

For each $v\in\mathcal R$, let $T_v$ be the tree rooted at $v$.
For $i\in[q]$, let $\rtau^{v,i}$ be a configuration on $T_v$
sampled from $\refmu$ conditional on the root spin being $i$.
Fix an arbitrary spin $i_0\in[q]$. Using
Lemma~\ref{lem:tree-count-stability}(i), couple each $\rtau^{v,i}$
with $\rtau^{v,i_0}$ by first sampling $\rtau^{v,i_0}$ and then,
conditional on this configuration, sampling the remaining
$\rtau^{v,i}$ independently according to the respective couplings.
Perform this construction independently for different trees.

For each root assignment $\boldsymbol x$, we thus obtain
$\rtau^{\boldsymbol x}$ by taking $\rtau^{v,x_v}$ on each tree
$T_v$ and keeping the exterior spins fixed to $\sigma$.
Independently of these couplings, sample the root spins
$\boldsymbol X$ from the product distribution
$\bigotimes_{v\in\mathcal R}p_v$.

Write $\boldsymbol R_\tau\in\mathbb Z_{\ge0}^q$ for the
total counts when every root is assigned $i_0$, and
$\boldsymbol U_v(i)\in\mathbb Z^q$ for the difference between the
residual spin counts on $T_v$ in $\rtau^{v,i}$ and $\rtau^{v,i_0}$.
Then
$\boldsymbol R_{H,\rtau^{\boldsymbol x}}=\boldsymbol R_\tau+
\sum_v\boldsymbol U_v(x_v)$ and
$\E[\|\boldsymbol U_v(i)\|_1]\le s_1$.
Changes in distinct components are independent. Choose a count vector $\boldsymbol k_*\in\mathbb Z_{\ge0}^q$
of total $R$ such that
$\|\boldsymbol k_*-\E[\boldsymbol R_\tau]\|_1=O(1)$.
Changing the root assignment moves the mean by at most $4s_1$.
Since $s_1\le s_2$, Lemma~\ref{lem:tree-count-stability}(ii) and a
union bound over the at most $q^4$ assignments give
\[
 \Prb\big[\max_{\boldsymbol x}
   \|\boldsymbol R_{H,\rtau^{\boldsymbol x}}-\boldsymbol k_*\|_1>ts_2\big]
 \le C\emm^{-ct^2},\qquad t\ge1,
\]
after increasing $s_2$ by a constant factor.

By $\spinmarg$-balance and the residual-count condition in
Definition~\ref{def:tame-roots}, all counts obtained by resampling $B$
lie in the region of Lemma~\ref{lem:completion-smooth}.
Set $\delta=C\log n(R^{-1/2}+n^{-11/25})$.
By the relabelling estimates following
Lemma~\ref{lem:completion-smooth}, changing the spin of one
half-edge changes the log of the matching weight by at most $C\delta$,
and the effect of this change varies by at most $C/R$ when a second
half-edge is relabelled. Exponentiating gives the estimate for two
count changes displayed below.
Here $M=\sum_{v\in B}r_v(H)\le C(Rn^{-11/25}+\log\log n)$.
The bounds for $s_1,s_2$ in~\eqref{eq:local-score-scales} give
\begin{equation}\label{eq:local-score-small-scales}
 \delta s_2=n^{-\Omega(1)},\qquad
 (\delta+R^{-1/2})s_1 R^{1/4}=n^{-\Omega(1)}.
\end{equation}
For the $R^{-1/2}$ terms, interpolating the two bounds in each
minimum gives exponents $(1/3-11/25)/2<-1/20$ and
$(3(2/15)-11/25)/4=-1/100$. The other terms use
$1/3<11/25$ and $2/15+1/4<11/25$; the additive logarithmic terms
are harmless since $R\ge n^{1/5+o(1)}$.

On the event
$\max_{\boldsymbol x}\|\boldsymbol R_{H,\rtau^{\boldsymbol x}}-\boldsymbol k_*\|_1
\le s_2\log n$, the weights at these counts, and at the intermediate
counts obtained by changing one half-edge spin at a time, are
$(1+o(1))h_R(\boldsymbol k_*)$.
Off this event, their ratios to $h_R(\boldsymbol k_*)$ are at most
$C\emm^{C\delta\max_{\boldsymbol x}
\|\boldsymbol R_{H,\rtau^{\boldsymbol x}}-\boldsymbol k_*\|_1}$.
The Gaussian tail and $\delta s_2=n^{-\Omega(1)}$ make their
contribution $n^{-\omega(1)}h_R(\boldsymbol k_*)$, even after
multiplication by any count-change bounds used below, which are
polynomial in $n$. In particular,
\begin{equation}\label{eq:local-score-root-weights}
 \E[h_R(\boldsymbol R_{H,\rtau^{\boldsymbol x}})]
       =(1+o(1))h_R(\boldsymbol k_*)=(1+o(1))Z
\end{equation}
uniformly in $\boldsymbol x$.

We now quantify the cancellation without expanding within an
individual tree. Start with the count vector
$\boldsymbol R_\tau-2\unit{i_0}$, obtained by deleting two half-edges
of spin $i_0$. To reach
$\boldsymbol R_{H,\rtau^{\boldsymbol X}}-\unit{X_u}-\unit{X_v}$,
add the changes $\boldsymbol U_w(X_w)$, one for each root, and the
two endpoint changes $\unit{i_0}-\unit{X_u}$ and
$\unit{i_0}-\unit{X_v}$.
Adding these count changes one at a time writes the resulting
weight as $h_{R-2}(\boldsymbol R_\tau-2\unit{i_0})$, plus the change
caused by each addition alone, plus an error. To bound the error,
for vectors $\boldsymbol x,\boldsymbol y\in\mathbb Z^q$ of coordinate sum zero, compare the effect of adding $\boldsymbol y$ before and after
adding $\boldsymbol x$. When the intermediate counts lie in the
region just described,
\[
 \big|h_{R-2}(\boldsymbol k+\boldsymbol x+\boldsymbol y)
   -h_{R-2}(\boldsymbol k+\boldsymbol x)
 -h_{R-2}(\boldsymbol k+\boldsymbol y)
   +h_{R-2}(\boldsymbol k)\big|
\le C(\delta^2+R^{-1})Z\|\boldsymbol x\|_1\|\boldsymbol y\|_1.
\]
Apply this successively to the increments above. The separate root
terms depend on only one root spin. Each endpoint term is the same function of its spin,
namely
$h_{R-2}(\boldsymbol R_\tau-\unit{i_0}-\unit{i})
-h_{R-2}(\boldsymbol R_\tau-2\unit{i_0})$.
After expectation and division by $Z$, the remainder is bounded by
\[
 C(\delta^2+R^{-1})(s_1^2+s_1+1)
 \le C(\delta^2+R^{-1})s_1^2.
\]
The three terms account for two root increments, a root increment
and an endpoint deletion, and two endpoint deletions, respectively.
For distinct roots, independence gives
\[
 \E\Big[\|\boldsymbol U_v(X_v)\|_1\,\|\boldsymbol U_w(X_w)\|_1\Big]\le s_1^2;
\]
no second moment of a single root change is needed.
The bound remains valid after multiplication by the bounded factor
$\matK_{X_u,X_v}$.

The coefficient multiplying
$h_{R-2}(\boldsymbol R_\tau-2\unit{i_0})$ is
$\E[\matK_{X_u,X_v}]=p_u^{\mathsf T}\matK p_v$. It satisfies
$p_u^{\mathsf T}\matK p_v-1
=(p_u-\spinmarg)^{\mathsf T}\matK(p_v-\spinmarg)$, so its
contribution to the difference between $e,e'$ is
$O(\sum_v\beta_v^2)$ after normalisation.
For each separate root term, its part without the factor
$\matK-1$ is common to both edges. Averaging the other endpoint in
the remaining part gives a factor bounded by that endpoint's bias;
a term belonging to
neither endpoint instead has coefficient $O(\beta_u\beta_v)$.
Since a separate root term has expected absolute size at most
$C\delta s_1 Z$, these contributions are bounded by
$C\delta s_1\sum_v\beta_v+C\sum_v\beta_v^2$.
Each endpoint-deletion term has expected absolute size at most
$C\delta Z$. At marginals $\spinmarg$ its expectation, including
the factor $\matK$, is the same for every endpoint. There are two
such terms for each edge, so their common parts cancel; changing to
the marginals $p_v$ costs at most $C\delta\sum_v\beta_v$.
Combining these bounds and using Young's inequality gives
\[
 \begin{aligned}
 |\nu_H^{B,\sigma}\big[b_{H,e}-b_{H,e'}\big]|
 &\le C\bigg(\sum_v\beta_v^2+
       \delta s_1\sum_v\beta_v+(\delta^2+R^{-1})s_1^2\bigg)\\
 &\le C\sum_v\beta_v^2+C(\delta^2+R^{-1})s_1^2
 \le C\sum_v\beta_v^2+R^{-1/2}n^{-\Omega(1)},
 \end{aligned}
\]
where the last inequality is~\eqref{eq:local-score-small-scales}.

\paragraph{The positive-part denominator.}
If $\matK$ is identically one, every insertion factor is one and
the ratio vanishes. Otherwise, for independent $\spinmarg$ root
spins, $\matK_{X_u,X_v}-\matK_{X_{u'},X_{v'}}$
has mean zero and is not identically zero, also when one endpoint is
shared. A positive value therefore occurs with probability bounded
below. By~\eqref{eq:local-score-root-weights}, the completion changes
the probability of each root assignment by a factor $1+o(1)$.
The marginals $p_v$ close to $\spinmarg$, together with
$b_H^{ij}=\matK_{ij}+o(1)$ from Lemma~\ref{lem:completion-smooth},
preserve a positive lower bound for the denominator.
Squaring the numerator bound proves~\eqref{eq:completion-local-ratio}.
\end{proof}

\subsection{Proof of the local-state estimate}\label{sec:local-states-proof}
\begin{proof}[Proof of Lemma~\ref{lem:local-states}]
Recall that $\mathcal V(H,\sigma)$ is the variance of an update with
a uniform inserted pair, and $U=|\mathcal U(H)|$ is the number of
candidate pairs.

We first control vertices with more than one residual half-edge.
Fix $t<\mtilde$ and sample $(\widehat{\rH}_t,\rsigma)$ as in
Section~\ref{sec:planting}. Condition on $\rsigma=\sigma$ and on
the values $R_i$ of $R_{\widehat{\rH}_t,\rsigma}(i)$ for $i\in[q]$,
leaving the prefix itself random.
By the conditional matching description in
Section~\ref{sec:forest-comparison}, the residual labels form
independent uniform subsets of sizes $R_i$ in the $dN_i$ labels of
each spin. Lemma~\ref{lem:countlower} gives $N_i\ge cn$ for all
$i$, outside an event of probability
$\emm^{-\Omega((\log n)^2)}$.
For such spin counts, let $Y$ count vertices with at least two
residual labels. For any prescribed set of vertices, take a union
bound over choices of two labels at each. Sampling without replacement
then bounds the probability that all are counted by $Y$ by the
product of the corresponding bounds $\binom d2(R_i/(dN_i))^2$.
Expanding $\emm^Y$ as a product over vertices therefore gives
\[
 \E_{\mathsf Q_n}\big[\emm^Y\mid\sigma,(R_i)_i\big]
 \le\prod_i\Big(1+(\emm-1)\binom d2
                         \big(\tfrac{R_i}{dN_i}\big)^2\Big)^{N_i}
 \le\emm^{CR_t^2/n}.
\]
Markov's inequality and
$\sum_v\binom{r_v(H)}2\le\binom d2Y$ imply that, except with
probability $\emm^{-\Omega((\log n)^2)}$,
\[
 \sum_v\binom{r_v(H)}2
       \le C\big(R_t^2/n+(\log n)^2\big).
\]

Include in $\mathcal B_t$ any state failing this bound, any state
that is not $\spinmarg$-balanced, and any state with
$\theta(H,\sigma)>n^{-2}$.
The preceding estimate and
Lemmas~\ref{lem:profile} and~\ref{lem:planted-tameness} give
$\mathsf Q_n((\widehat{\rH}_t,\rsigma)\in\mathcal B_t)
=n^{-\omega(1)}$ uniformly in $t$.
On its complement, $\spinmarg$-balance and
Lemma~\ref{lem:completion-smooth} give $b_{\max}(H,\sigma)\le C$.

For two independent uniform candidate pairs, there are at most six pairs of
distinct labels in their union. A union bound shows that the fraction
whose union contains two labels at the same vertex is at most
$6\sum_v\binom{r_v(H)}2/\binom{R_t}2$.
Each variance summand in Lemma~\ref{lem:exact} is at most one,
so these pairs contribute at most
$C/n+C(\log n)^2/R_t^2$ to $\mathcal V(H,\sigma)$.
Since $R_t\ge\widetilde R\asymp n^{1/5}$, the second term is
$n^{-\Omega(1)}/R_t$.

For the remaining distinct candidate pairs, their union contains at
most one half-edge at each vertex. If such a pair is $\sigma$-tame,
apply Lemma~\ref{lem:tame-marginals} to its root biases and
Lemma~\ref{lem:completion-local} to the score ratio.
After averaging, these contributions are bounded by
$(\log n)^{o(1)}\Gamma(H)$,
$(\log n)^{o(1)}n^{-1-\rho_0/2}$, and
$n^{-\Omega(1)}/R_t$.
The pairs that are not $\sigma$-tame cost at most
$C\theta(H,\sigma)\le Cn^{-2}$, and identical candidates have
zero difference. Absorbing the smaller terms into $C/n$ proves
the claimed variance bound.
\end{proof}

\subsection{The terminal update in the planted graph}
\label{sec:terminal-probability}
Recall $\widetilde R\asymp n^{1/5}$ and
$\widetilde L=\lfloor\tfrac14\log_D n\rfloor$.
The joint terminal exploration contains at most
$C\widetilde R D^{\widetilde L}=O(n^{9/20})$ vertices.
Here $\widetilde b$ counts residual half-edges at bad roots, and
$p_v$ is the ordinary conditional marginal at a good root $v$,
with the spins outside $\widetilde B$ fixed.
\begin{proof}[Proof of Lemma~\ref{lem:planted-terminal}]
By Lemma~\ref{lem:profile}, we may discard the event that the
terminal prefix is not $\spinmarg$-balanced.
Given the residual count vector and $\sigma$, the unmatched half-edges form
uniform subsets within their spin classes, independently across classes.
This follows by label symmetry. The prefix and residual matchings
then have their respective interaction-weighted matching distributions.

Choosing $\widetilde R$ unmatched half-edges creates a repeated vertex with
total predictable probability $O(\widetilde R^2/n)$.
Exploring their prefix neighbourhoods creates excess edges with total
predictable probability
$O((\widetilde R D^{\widetilde L})^2/n)=O(n^{-1/10})$.
Each collision affects at most two root trees and each root has at
most $d$ labels. Sequential Bernoulli bounds therefore give
\begin{equation}\label{eq:terminal-bad-root-tail}
 \mathsf Q_n(\widetilde b>\log\log n)
       =n^{-\Omega(\log\log n)}.
\end{equation}

For a good root $v$, let $T_v$ be its depth-$\widetilde L$
discovery tree and let $m_v=\{m_v(i)\}_{i\in[q]}=\refmu_{T_v,v}^{\rsigma}$, conditioning
only on its planted spins at depth $\widetilde L$.
For comparison, let $T$ be the complete $D$-ary tree of height
$\widetilde L$, sample its boundary $\rxi$ by broadcasting, and set
$\boldsymbol m=\{\boldsymbol m(i)\}_{i\in[q]}=\refmu_{T,\varrho}^{\rxi}$.
For a residual root $v$ and any set $A$ of boundary
configurations, we show that the probability that the terminal
prefix is $\spinmarg$-balanced, $v$ is good and its planted
boundary lies in $A$ is at most $C\Prb(\rxi\in A)$.
In particular, we do not condition the planted exploration
on $v$ being good.
The $\spinmarg$-balance bounds and
Lemma~\ref{lem:completion-smooth} show that each allowed fresh
spin transition probability is relatively within
$O((\sqrt n\log n+\widetilde R+D^{\widetilde L})/n)$ of $\matP$.
Excluding collisions and other residual roots only decreases the
probability of a prescribed clean spin sequence. Multiplication over
$O(D^{\widetilde L})$ steps costs $1+o(1)$.
Conditioning on the root spin costs at most $1/\min_i\spinmarg(i)$.

Lemma~\ref{lem:tree-moments} gives
$\E[\|\boldsymbol m-\spinmarg\|_{\TV}^r]\le C_r n^{-19r/160}$.
By the comparison just proved and $19/160>11/100$, Markov's inequality
at all fixed orders and a union bound over the residual roots give
$\max_{v\ {\rm good}}\|m_v-\spinmarg\|_{\TV}\le c n^{-11/100}$
outside an event of probability $n^{-\omega(1)}$.

To pass to the ordinary conditional tree distribution, set
$a_i=\sum_j\matM_{ij}\cavmarg(j)>0$. All nonroot interior vertices
have degree $d$, while the root has degree $d-1$.
The two distributions differ only by reweighting the root by $a_i^{-1}$:
\[
 p_v(i)=\frac{m_v(i)/a_i}{\sum_jm_v(j)/a_j},\qquad
 \cavmarg(i)=\frac{\spinmarg(i)/a_i}{\sum_j\spinmarg(j)/a_j}.
\]
This map is Lipschitz, with a model-dependent constant. Choosing $c$
appropriately proves the asserted root-marginal estimate.
Lemma~\ref{lem:terminal-score} now bounds the terminal score by
$\emm^{C(\log\log n+\widetilde R n^{-22/100})}\le(\log n)^{C'}$.
The failure event depends only on the prefix and the exterior
boundary spins, as required.
\end{proof}

\section{The hard-core specialisation}\label{sec:hardcore-specialisation}
We verify the hypotheses of Theorem~\ref{th:general} for the hard-core
model and sharpen the running-time bound by accounting more carefully for the running time $t(n)$ in the assumptions. For the two spins $0,1$, consider the interaction matrix
\[
 \matM=\begin{pmatrix}1&\lambda^{1/d}\\\lambda^{1/d}&0\end{pmatrix}.
\]
On every $d$-regular graph, the weight of $\sigma\in \{0,1\}^V$ is precisely
$\lambda^{|\sigma|}\one\{\sigma\in\Ic(G)\}$. Here $\alpha$ denotes
the scalar occupation density, so the stationary marginal is
$(1-\alpha,\alpha)$, the cavity marginal satisfies
$\cavmarg(1)=\alpha/(\alpha+\lambda^{1/d}(1-2\alpha))$, and
\[
 \matP=\begin{pmatrix}
 (1-2\alpha)/(1-\alpha)&\alpha/(1-\alpha)\\1&0
 \end{pmatrix}.
\]
The Brightwell--Winkler bound $\lambda_{\mathrm{rec}}\leq (\emm+o_d(1))(\log d)^2$ from \cite{BW} and the correspondence in~\eqref{eq:lambda-alpha}, \eqref{eq:alphaasympt}  show that  
\begin{equation}\label{eq:density-from-nr}
 \alpha=O(\log d/d) \quad\mbox{ and }\quad
 \eta(\matP)=\frac{\alpha}{1-\alpha}=O(\log d/d)
\end{equation}
throughout non-reconstruction for large $d$.

Given $\rho>0$, choose
$\varepsilon=\min\{\rho/4,1/40\}$ and
$\rho_0=2\varepsilon=\min\{\rho/2,1/20\}$.
Then \DEC\ follows from~\eqref{eq:density-from-nr}, and the general
proof already uses the required radii
$L=\lfloor(1/2+\rho_0)\log_D n\rfloor$ and
$h=\lfloor(1/2-\rho_0)\log_D n\rfloor$. To verify the first-moment condition \MAX, take
$\rG\sim\mathsf P_n$. The contribution of independent
sets of size $k$ to $\E[Z_{\rG}]$ is
$\binom nk\lambda^k2^{dk}\binom{dn/2}{dk}/\binom{dn}{dk}$. 
Stirling's formula gives the exponent $nf(k/n)+O(\log n)$, with
$f'(\alpha)=0$ and
$f''(x)=-1/[x(1-x)]-d/[(1-x)(1-2x)]<0$.
The strict concavity, and the variational correspondence with $\Phi$ (explained in
Appendix~\ref{app:countlower}), verifies \MAX.

We next address the implementation improvement. Let $k$ now
count occupied residual half-edges and let $R$ be the total
number of residual half-edges. Recall that the completion
weight is $p_R(k)=\lambda^{k/d}2^k\binom{R/2}{k}/\binom Rk$.
For $\sigma\in\Omega(H)$, the exposed weight is
$w_H(\sigma)=\lambda^{|\sigma|-k/d}$, since the occupied
vertices have $d|\sigma|-k$ exposed half-edges.
Multiplying gives
$\auxw_H(\sigma)=\lambda^{|\sigma|}\Prb_H(\sigma\in\Ic(\rG))$.
Factorials and powers can be precomputed in $O(n)$ time, and the
insertion factors have the three original values
\[
 b_H^{11}=0,\qquad b_H^{01}=\frac{R-1}{R-k},\qquad
 b_H^{00}=\frac{(R-1)(R-2k)}{(R-k)(R-k-1)},
\]
which all lie in $[0,2]$. For hard-core, the dynamic programming in
Lemma~\ref{lem:exact} uses a single count.
Implementing its convolutions with fast polynomial multiplication
gives an $O(r^2N\ell^3)$ local-update time for $r$ tree components,
each of size at most $N$ and height at most $\ell$.
The terminal update takes
$O(\widetilde R^2+\widetilde R D^{\widetilde L})$.
Initial sampling takes $O(n)$ time.

The implementation bounds above give $O(n)$ preprocessing time,
$O(n^{1/2+\rho_0}(\log n)^3)$ time per local update, and
$O(n^{9/20})$ time for the terminal update. Including the screen,
each trial therefore takes $O(n^{3/2+\rho_0}(\log n)^3)$ time.
Theorem~\ref{th:general} gives $n^{o(1)}$ expected trials, so the
expected total time is $n^{3/2+\rho_0+o(1)}\le n^{3/2+\rho}$.
For the tail bound, apply the theorem with the implementation bound
$t(n)=O(n^{3/2+\rho_0}(\log n)^3)$ and slack
$(\rho-\rho_0)/2>0$. For sufficiently large $n$,
$t(n)n^{(\rho-\rho_0)/2}\le n^{3/2+\rho}$, giving the same running-time threshold
$n^{3/2+\rho}$ with failure probability $n^{-\Omega(\log n)}$,
and proving the claimed total-variation and running-time guarantees.
This proves Theorem~\ref{th:main} as a specialisation of the general
theorem.

\bibliographystyle{alpha}
\nocite{COP,GSVmulti}
\bibliography{hardcore_references}

\appendix
\section{Partition-function and graph-statistic estimates}
\label{app:graph-estimates}

\subsection{A factorial estimate for matching weights}\label{app:matching-weights}
We prove the estimate used in Lemma~\ref{lem:completion-smooth},
including the prefactor needed for the partition-function calculation.
The matching enumeration and Stirling expansion follow
\cite[Appendix~B]{GSVYnorm}; we include the uniform $O(R^{-1})$
error estimate needed here.

Let $R\ge2$ be even, let $\boldsymbol k\in\mathbb Z_{\ge0}^q$ have
coordinate sum $R$, and write $\rho=(\rho_i)_{i\in[q]}=\boldsymbol k/R$.
If $t_{ij}$ is the number of pairs with endpoint spins $i,j$, then
counting matchings with given pair counts gives
\begin{equation}\label{eq:completion-factorials}
 h_R(\boldsymbol k)=\frac{\prod_i k_i!}{(R-1)!!}
   \sum_{(t_{ij})}
      \prod_{i<j}\frac{\matK_{ij}^{t_{ij}}}{t_{ij}!}
      \prod_i\frac{(\matK_{ii}/2)^{t_{ii}}}{t_{ii}!}.
\end{equation}
The sum is over nonnegative integer counts with
$2t_{ii}+\sum_{j<i}t_{ji}+\sum_{j>i}t_{ij}=k_i$ for every $i$.
When $\matK_{ij}=0$, require $t_{ij}=0$ and omit that factor.
All sums and products over spin pairs below omit these forbidden pairs.

For $\rho$ near $\spinmarg$, choose $z=z(\rho)=(z_i)_{i\in[q]}\in\mathbb R_{>0}^q$ satisfying
$z_i(\matK z)_i=\rho_i$. At $\rho=\spinmarg$ we have
$z=\spinmarg$, and the Jacobian with respect to $\log z$ is
$\operatorname{diag}(\spinmarg)(I+\matP)$.
It is positive definite because $\matP$ is reversible and
$\eta(\matP)<1$. The implicit function theorem therefore gives a
smooth positive solution in a neighbourhood of $\spinmarg$.
Define the array $a=(a_{ij})$, indexed by allowed unordered spin pairs
$1\le i\le j\le q$ with $\matK_{ij}>0$, by
$a_{ij}=z_i\matK_{ij}z_j$ for $i<j$ and
$a_{ii}=z_i^2\matK_{ii}/2$. These numbers have endpoint sums
$\rho_i$ and total $1/2$. After the change of weights, the sum in
\eqref{eq:completion-factorials} becomes
\[
 \frac{R^{-R/2}}{\prod_i z_i^{k_i}}
       \sum_{(t_{ij})}\prod_{i\le j}
                        \frac{(Ra_{ij})^{t_{ij}}}{t_{ij}!},
\]
with the same constraints and omitted zero factors.

Here the largest terms have $t_{ij}$ close to $Ra_{ij}$.
The exponent given by Stirling's formula is strictly concave, with
maximum at these counts and quadratic term
$-\tfrac12\sum_{i\le j}u_{ij}^2/a_{ij}$, where
$u=(u_{ij})$ is indexed by the same allowed unordered spin pairs and
$u_{ij}=(t_{ij}-Ra_{ij})/\sqrt R$.
The relative contribution of $\max_{i,j}|u_{ij}|>\log R$ is
$\emm^{-\Omega((\log R)^2)}$.
In the remaining region, expand the exponent through its cubic
term and the Stirling prefactor through its linear term. The
terms of order $R^{-1/2}$ are odd polynomials in $u$ times the
Gaussian, so their integrals over the linear constraints vanish.
The remaining error is bounded by $C/R$ times an integrable
polynomial times a Gaussian. The midpoint Riemann-sum estimate
on the fixed count lattice has error $O(R^{-1})$ for each of these
Gaussian integrals. Consequently the relative error after
summation is $O(R^{-1})$, uniformly for $\rho$ in a sufficiently
small fixed neighbourhood of $\spinmarg$.

To evaluate the Gaussian factor from the endpoint constraints,
let $\mathcal A$ have one column
$\unit{i}+\unit{j}$ for each allowed pair $i\le j$, and let
$\mathcal V=\operatorname{diag}(a_{ij})$ over these pairs. Then
\[
 \mathcal C(\rho):=\mathcal A\mathcal V\mathcal A^{\mathsf T}
  =\operatorname{diag}(\rho)
      +\operatorname{diag}(z)\matK\operatorname{diag}(z).
\]
The support of $\matP$ is connected and nonbipartite, since
$\eta(\matP)<1$. Hence the integer span of the columns of
$\mathcal A$ consists of all vectors with even coordinate sum.
In particular, rounding $Ra$ and correcting its bounded endpoint
error gives feasible integer counts within $O(1)$ of $Ra$.
All allowed counts are then positive for sufficiently large $R$.
The endpoint lattice has covolume $2$; Gaussian integration on
$\ker\mathcal A$ therefore gives
\[
 \sum_{(t_{ij})}\prod_{i\le j}\frac{(Ra_{ij})^{t_{ij}}}{t_{ij}!}
  =\big(1+O(R^{-1})\big)
       \frac{2\emm^{R/2}}{(2\pi R)^{q/2}\sqrt{\det\mathcal C(\rho)}}.
\]
Substituting in~\eqref{eq:completion-factorials} and applying
Stirling's formula to its factorial prefactor yields
\begin{equation}\label{eq:completion-prefactor}
 h_R(\boldsymbol k)=\big(1+O(R^{-1})\big)
 \sqrt{\frac{2\prod_i\rho_i}{\det\mathcal C(\rho)}}
 \emm^{R\sum_i\rho_i\log\frac{\rho_i}{z_i}}.
\end{equation}
Only $\eta(\matP)<1$ was used.

It remains to compare the weights before and after deleting two
half-edges. Define $f(\rho)=\sum_i\rho_i\log(\rho_i/z_i)$.
Differentiating $z^{\mathsf T}\matK z=1$ gives
$\sum_i\rho_i\,\mathrm d\log z_i=0$, so the derivative along
$\sum_i\rho_i=1$ is
$\mathrm df=\sum_i\log(\rho_i/z_i)\,\mathrm d\rho_i$.
After deleting spins $i,j$, the new frequencies are
$\rho'=(R\rho-\unit{i}-\unit{j})/(R-2)$. Taylor's formula gives
\[
 (R-2)f(\rho')-Rf(\rho)
   =\log\frac{z_i z_j}{\rho_i\rho_j}+O(R^{-1}).
\]
The prefactor in~\eqref{eq:completion-prefactor} is positive and
smooth, so its ratio at $\rho'$ and $\rho$ is $1+O(R^{-1})$.
Taking the quotient proves~\eqref{eq:completion-deletion-asymptotic}.

\subsection{Partition-function and planted-count estimates}\label{app:countlower}
We prove the partition-function bound in Lemma~\ref{lem:graph-bounds}
and the planted-count estimate in Lemma~\ref{lem:countlower} together.
We use the first-moment variational formulation
of~\cite[Section~5.1]{GSVYnorm} and Janson's small-subgraph-conditioning
theorem~\cite{Jan95}. The use of non-reconstruction to control Gibbs
overlaps under the planted distribution follows the argument
of~\cite[Sections~2.2 and~4.3]{CLMS}. The restriction to graphs with typical Gibbs
overlap follows the approach of~\cite[Lemma~4.21]{CWZ}. We give the
argument for our hypotheses: here \REC\ supplies the required
overlap concentration, and no global second-moment maximisation is
assumed.

\begin{lemma}
\label{lem:appendix-partition-counts}
Assume \REC, \DEC\ and \MAX. For $\rG\sim\mathcal G_{n,d}$,
$\Prb\big(\Znorm_{\rG}<1/\log n\big)=o(1)$.

Moreover, let $(\widehat{\rG},\rsigma)\sim\mathsf Q_n$ and,
for each $i\in[q]$, let $N_i=|\{v\in[n]:\rsigma_v=i\}|$. Then
$\mathsf Q_n\big(\max_{i\in[q]}|N_i-n\spinmarg(i)|>\sqrt n\log n\big)
=\emm^{-\Omega((\log n)^2)}$.
\end{lemma}

\begin{proof}
Throughout the proof, $\E$ denotes expectation over
$\rG\sim\mathsf P_n$ and $\E_{\mathsf Q_n}$ denotes expectation
over $(\widehat{\rG},\rsigma)\sim\mathsf Q_n$.
We condition on simplicity only at the end of the proof.
Recall $\matK_{ij}=\matP_{ij}/\spinmarg(j)$ and set
\begin{equation}\label{eq:centred-full-partition}
 \mathcal Z_G=\sum_{\sigma\in[q]^n}
       \prod_v\spinmarg(\sigma_v)\prod_{uv\in E(G)}\matK_{\sigma_u,\sigma_v}
       =\emm^{-n\Phi(\cavmarg)}Z_G.
\end{equation}
Here $\Phi$ is the first-moment functional in~\eqref{eq:freeenergy}.
The last identity follows by cancelling the vertex factors in
\eqref{eq:general-tree-data}; it also holds for loops and parallel
edges. This deterministic change of normalisation leaves both the
Gibbs and planted distributions unchanged. Write
$1,\vartheta_2,\ldots,\vartheta_q$ for the eigenvalues of $\matP$.
They are real by reversibility. Condition \DEC\ implies
$|\vartheta_a|<1$ and $D\vartheta_a^2<1$ for $a\ge2$.

\medskip\noindent\textbf{The first moment and planted spin counts.}
For a vector $p=(p_i)_{i\in[q]}$ of vertex-spin frequencies, the exponential rate of its contribution to
$\E[Z_{\rG}]$ is
\begin{equation}\label{eq:profile-first-moment}
 F(p)=D\sum_i p_i\log p_i+
       \frac d2\max_{\mathcal X}\sum_{i,j}
                  \mathcal X_{ij}\log\frac{\matM_{ij}}{\mathcal X_{ij}}.
\end{equation}
Here $\mathcal X$ ranges over symmetric nonnegative matrices with
row sums $p$, and $\mathcal X_{ij}=0$ whenever $\matM_{ij}=0$.
As usual, a zero summand is interpreted as zero. Multinomial and
matching enumeration, followed by Stirling's formula, gives an exponent
$nF(p)+O(\log n)$, uniformly over feasible spin frequencies.
The critical-point correspondence in~\cite[Lemma~9]{GSVYnorm}
identifies the global maximum with $\Phi(\cavmarg)$, attained uniquely
at $p=\spinmarg$ under \MAX. The corresponding edge-spin frequencies are
$\mathcal X_{ij}=\spinmarg(i)\matP_{ij}$.
The support is connected and nonbipartite because $\eta(\matP)<1$,
so the same correspondence applies when some interactions vanish.

For the local calculation, use the matching estimate
\eqref{eq:completion-prefactor} from Appendix~\ref{app:matching-weights}.
At $\rho=\spinmarg$, its prefactor is
$\prod_{a=2}^q(1+\vartheta_a)^{-1/2}$, since
$\mathcal C(\spinmarg)=\operatorname{diag}(\spinmarg)(I+\matP)$.

Multiplying $h_{dn}(d\boldsymbol N)$ by the multinomial probability
of the vertex spin counts $\boldsymbol N=(N_i)_{i\in[q]}$ under
$\spinmarg^{\otimes n}$ gives their contribution to $\E[\mathcal Z_{\rG}]$. In coordinates orthonormal
for $\sum_i u_i^2/\spinmarg(i)$ on
$\{u=(u_i)_{i\in[q]}\in\mathbb R^q:\sum_i u_i=0\}$, its rate-function
Hessian at $\spinmarg$ has eigenvalues
\begin{equation}\label{eq:profile-hessian}
 -\frac{1-D\vartheta_a}{1+\vartheta_a},\qquad 2\le a\le q.
\end{equation}
To see the sign supplied by \MAX\ directly, take
$f=(f_i)_{i\in[q]}\in\mathbb R^q$ with $\sum_i\spinmarg(i)f_i=0$.
Along $x_i=\cavmarg(i)(1+t f_i)$, the second derivative of $\Phi$ is
$(d/D)\langle f,(D\matP-I)f\rangle_\spinmarg$.
Scale invariance removes the normalisation of $x$, so \MAX\ gives
$1-D\vartheta_a>0$. Differentiating the saddle equation gives
\eqref{eq:profile-hessian}.
Thus the exponent has a quadratic loss near $\spinmarg$ and a uniform
positive loss outside any fixed neighbourhood of $\spinmarg$.
Summing these estimates outside
$\max_i|N_i-n\spinmarg(i)|\le\sqrt n\log n$ proves Lemma~\ref{lem:countlower}.
The polynomial number of count vectors and their Stirling factors are
absorbed by the $\emm^{-\Omega((\log n)^2)}$ bound.
Gaussian summation in the central region gives the more precise limit
\begin{equation}\label{eq:general-first-moment}
 \E[\mathcal Z_{\rG}]\longrightarrow
 c_1:=\prod_{a=2}^q(1-D\vartheta_a)^{-1/2}>0.
\end{equation}
The factors $1+\vartheta_a$ in the coefficient prefactor cancel
those from the Gaussian integral.

\medskip\noindent\textbf{Non-reconstruction and planted overlap.}
The planted-count estimate just proved and the matching-count enumeration
in the proof of Lemma~\ref{lem:profile} imply local convergence under $\mathsf Q_n$:
the radius-$h$ neighbourhood of a uniform vertex, with its planted
spins, converges to the radius-$h$ broadcast tree with root marginal
$\spinmarg$, for every constant $h$. The root has $d$ child slots and
subsequent vertices have $D$. To check this, the edge-spin frequencies
concentrate at $\spinmarg(i)\matP_{ij}$, so each of the finitely many
newly exposed neighbours has conditional spin distribution $\matP_{i,\cdot}+o(1)$;
the probability of a collision is $o(1)$.

Conditional on $\widehat{\rG}=G$, the planted configuration
$\rsigma$ has distribution $\mu_G$.
When the radius-$h$ ball about $v$ is a tree, the Gibbs conditional
distribution at $v$, given all spins outside its radius-$(h-1)$ ball, is
exactly the broadcast-tree conditional distribution given the spins at depth
$h$. This follows from the broadcast weights in
\eqref{eq:centred-full-partition}. Write $\mu_{G,u,v}$ for the joint distribution of the spins
at $u,v$ under $\mu_G$. Local convergence and \REC\ imply
\begin{equation}\label{eq:planted-pair-symmetry}
 \E_{\mathsf Q_n}\Big[
    \frac1{n^2}\sum_{u,v}
       \|\mu_{\widehat{\rG},u,v}-\spinmarg\otimes\spinmarg\|_{\TV}\Big]=o(1).
\end{equation}
For details, the average expected conditional bias at $v$ converges,
for each $h$, to the bias in \REC. Conditioning only on
$\sigma_u$ for $u$ outside that ball can only decrease this expected
bias, by conditional Jensen's inequality. The unconditional bias is
bounded by the same quantity. There are only $O(nD^h)$ pairs with
$u$ inside the ball. First let $n\to\infty$, and then $h\to\infty$.

Conditional on $\widehat{\rG}=G$, sample two configurations
$\sigma,\tau$ independently from $\mu_G$. Define their
overlap matrix by
$\mathcal O_{ij}(\sigma,\tau)=n^{-1}
|\{v:\sigma_v=i,\tau_v=j\}|$. Expanding its first and second moments
and using~\eqref{eq:planted-pair-symmetry} gives
\begin{equation}\label{eq:planted-overlap}
 \E_{\mathsf Q_n}\Big[
 \mu_{\widehat{\rG}}^{\otimes2}\big[
       \|\mathcal O-\spinmarg\otimes\spinmarg\|_2^2\big]\Big]=o(1).
\end{equation}
Here the matrix norm is the Euclidean norm of its entries.
The outer expectation is over the planted graph
$\widehat{\rG}$, whose density relative to $\mathsf P_n$
is $\mathcal Z_G/\E[\mathcal Z_{\rG}]$.

\medskip\noindent\textbf{The restricted second moment.}
Choose a sufficiently small constant $\delta>0$ and set
\[
 \mathcal Z^{(2)}_{G,\delta}
 =\mathcal Z_G^2\,
   \mu_G^{\otimes2}\big[
      \one\{\|\mathcal O-\spinmarg\otimes\spinmarg\|_2<\delta\}\big].
\]
Set this expression to zero when $Z_G=0$.
The same local calculation as
\eqref{eq:completion-prefactor} and \eqref{eq:general-first-moment}
applies to the paired-spin model with marginal $\spinmarg\otimes\spinmarg$ and
channel $\matP\otimes\matP$. Its nontrivial eigenvalues are
$\vartheta_a$, each twice, and $\vartheta_a\vartheta_b$ for
$a,b\ge2$. All the corresponding curvatures in
\eqref{eq:profile-hessian} are negative: use \MAX\ for the former
and $D|\vartheta_a\vartheta_b|<1$ from \DEC\ for the latter.
Restricting to the $\delta$-ball therefore gives
\begin{equation}\label{eq:restricted-second-moment}
 \frac{\E[\mathcal Z^{(2)}_{\rG,\delta}]}{\E[\mathcal Z_{\rG}]^2}
 \longrightarrow
 \prod_{a,b=2}^q(1-D\vartheta_a\vartheta_b)^{-1/2}
 =\emm^{\sum_{\ell\ge1}\lambda_\ell\delta_\ell^2},
 \quad
 \lambda_\ell=\frac{D^\ell}{2\ell},\quad
 \delta_\ell=\operatorname{tr}(\matP^\ell)-1.
\end{equation}
The series is finite by \DEC. Only the local maximum at the product
marginal is used in this calculation.

By~\eqref{eq:planted-overlap}, there are $\gamma_n\downarrow0$ such
that the graph events
\[
 \mathcal T_n=\Big\{G:Z_G>0,\quad
    \mu_G^{\otimes2}\big[
       \one\{\|\mathcal O-\spinmarg\otimes\spinmarg\|_2<\delta\}\big]
            \ge1-\gamma_n\Big\}
\]
satisfy $\mathsf Q_n(\mathcal T_n)=1-o(1)$.
Set $Y_n=\mathcal Z_{\rG}\one\{\rG\in\mathcal T_n\}$.
Then
\begin{equation}\label{eq:general-truncation}
 \frac{\E[Y_n]}{\E[\mathcal Z_{\rG}]}=1-o(1),\qquad
 \E[Y_n^2]\le\frac{\E[\mathcal Z^{(2)}_{\rG,\delta}]}{1-\gamma_n}.
\end{equation}

\medskip\noindent\textbf{Cycle moments and the lower tail.}
Let $C_{\ell,n}(G)$ count cycles of length $\ell$ in $G$,
including loops for $\ell=1$ and pairs of parallel edges for
$\ell=2$. For $\rG\sim\mathsf P_n$, write
$C_{\ell,n}=C_{\ell,n}(\rG)$. For each fixed $s$, the counts
$C_{1,n},\ldots,C_{s,n}$ converge jointly to independent
Poisson variables $C_\ell$ with means $\lambda_\ell$.
For the planted pairing $\widehat{\rG}$ and any nonnegative
integers $r_1,\ldots,r_s$, we have
\begin{equation}\label{eq:general-cycle-moments}
 \E_{\mathsf Q_n}\Big[\prod_{\ell=1}^s
    (C_{\ell,n}(\widehat{\rG}))_{r_\ell}\Big]
 \longrightarrow
 \prod_{\ell=1}^s
       \big(\lambda_\ell(1+\delta_\ell)\big)^{r_\ell}.
\end{equation}
Here $(x)_r=x(x-1)\cdots(x-r+1)$.
Equation~\eqref{eq:general-cycle-moments} follows from the calculation
in~\cite[Proof of Lemma~30]{GSVYnorm}, which counts prescribed cycles
for fixed numbers $N_i$ of vertices of each spin $i$.
The calculation does not require ferromagnetism and applies uniformly
whenever $\max_i|N_i-n\spinmarg(i)|\le\sqrt n\log n$.
We sum over these count vectors; by the planted-count estimate above, all other count vectors
contribute negligibly even after multiplying by any fixed product of
cycle counts.
The same enumeration for higher factorial moments bounds the
second moment of each such product for the planted pairing
$\widehat{\rG}$. The distribution with density $Y_n/\E[Y_n]$
relative to $\mathsf P_n$ is precisely the distribution of
$\widehat{\rG}$ conditional on $\widehat{\rG}\in\mathcal T_n$.
Since $\mathsf Q_n(\widehat{\rG}\notin\mathcal T_n)=o(1)$,
Cauchy--Schwarz gives~\eqref{eq:general-cycle-moments} for this
conditional distribution as well.

Equations~\eqref{eq:restricted-second-moment}--\eqref{eq:general-cycle-moments}
verify the hypotheses of Janson's theorem~\cite[Theorem~1 and
Lemma~1]{Jan95}, in the form stated in~\cite[Theorem~3.6]{CWZ},
which allows $\delta_\ell=-1$.
It gives, jointly with every finite list of cycle counts,
\begin{equation}\label{eq:general-partition-limit}
 \frac{Y_n}{\E[Y_n]}\xrightarrow{\mathrm d}
 W:=\prod_{\ell\ge1}(1+\delta_\ell)^{C_\ell}
                           \emm^{-\lambda_\ell\delta_\ell},
 \qquad C_\ell\sim\operatorname{Poisson}(\lambda_\ell)
 \text{ independently}.
\end{equation}
The convention $0^0=1$ applies. Since
$\E[\mathcal Z_{\rG}-Y_n]/\E[\mathcal Z_{\rG}]=o(1)$,
Markov's inequality gives the same joint convergence for
$\mathcal Z_{\rG}/\E[\mathcal Z_{\rG}]=\Znorm_{\rG}$.

Finally, simplicity is the event $C_{1,n}=C_{2,n}=0$, whose limiting
probability is $\emm^{-\lambda_1-\lambda_2}>0$.
Conditional on this event, the limiting variable in
\eqref{eq:general-partition-limit} is
\[
 W_{\rm simp}=
 \emm^{-\lambda_1\delta_1-\lambda_2\delta_2}
 \prod_{\ell\ge3}(1+\delta_\ell)^{C_\ell}
                           \emm^{-\lambda_\ell\delta_\ell}.
\]
It is positive almost surely. To see that its individual factors are
positive, $\eta(\matP)<1$ means that every two rows have a common
positive entry; reversibility then gives $(\matP^2)_{ij}>0$ for all
$i,j$. Thus $\operatorname{tr}(\matP^\ell)>0$ for every $\ell\ge2$.
The sum $\sum_\ell\lambda_\ell\delta_\ell^2<\infty$ ensures that
the centred linear terms in the logarithm of the product converge
almost surely, and its quadratic remainders are absolutely summable.
Joint convergence with $C_{1,n},C_{2,n}$ therefore gives
$\Znorm_{\rG}\xrightarrow{\mathrm d}W_{\rm simp}$ under the uniform
simple graph distribution. Since $W_{\rm simp}>0$ almost surely,
this implies $\Prb(\Znorm_{\rG}<1/\log n)=o(1)$, proving the
partition-function bound in Lemma~\ref{lem:graph-bounds}.
\end{proof}

\subsection{The screening statistic}\label{app:screen-first-moment}
Recall that $\exc_h(B)$ is the set of recorded excess edges at depth
at most $h$. The statistic $\Gamma(H)$ averages the weighted early
excess-edge count over candidate pairs, and $\Psi(G,o)$ sums
$\Gamma(H_t)$ over $t<\mtilde$.
The parameters are $D=d-1$, $L=\lfloor(1/2+\rho_0)\log_D n\rfloor$,
$h=\lfloor(1/2-\rho_0)\log_D n\rfloor$, $\ell_0=\lfloor L/2\rfloor$
and $\zeta=D^{-(1-\rho_0)}$.
We prove the screening bound in Lemma~\ref{lem:graph-bounds}.

\begin{proof}
Let $0\le t\le m-2$ be an integer and let $\rH_t$ be a uniform
$t$-pair partial pairing. Choose $\re,\reprime$ independently and
uniformly from $\mathcal U(\rH_t)$. For each integer $0\le\ell\le L$,
let $X_\ell$ count excess edges of depth $\ell$ in their joint
depth-$L$ exploration. We first show that
\[
 \E[X_\ell]\le\frac{C(\ell+1)^3D^{2\ell}}n,
\]
where $C>0$ is independent of $t,\ell$.

Condition on the overlap pattern of $\re,\reprime$. Their
$k\in\{2,3,4\}$ distinct half-edge labels form a uniform $k$-subset
of the residual set, and unconditionally a uniform $k$-subset of all
$dn$ half-edges.

Fix these labels. Conditional on their being residual, $\rH_t$ is a
uniform $t$-pair partial pairing of the remaining $N'=dn-k$ labels.
For $r$ prescribed disjoint pairs, using falling factorial notation,
\begin{equation}\label{eq:prescribed-prefix-pairs}
 \Prb(\text{all $r$ pairs occur})
 =\frac{2^r(t)_r}{(N')_{2r}}
 \le\prod_{a=0}^{r-1}\frac1{N'-2a-1}
 \le2(dn)^{-r},
\end{equation}
provided $r=O(\log n)$ and $n$ is sufficiently large. The probability
is zero if $r>t$. For the first inequality, use
$2(t-a)\le N'-2a$; for the second, the logarithmic error is
$O(r^2/n)$.

An excess edge at depth $\ell$ has endpoints at depths $\ell$ and
$\ell$ or $\ell+1$. Its two discovery paths, together with that edge,
form either a path between two distinct exploration roots or a stem
from one root followed by a cycle. A loop and a parallel pair give
cycles of lengths one and two. The resulting witness has
$r\le2\ell+2$ edges, and there are $O((\ell+1)^3)$ possible shapes,
root choices and positions of the distinguished excess edge.

For a stem-and-cycle witness with $r$ edges, there are $r$ vertices,
one of them a specified root. There are at most $n^{r-1}$ choices of
its other vertex labels and at most $d^rD^r$ choices of half-edges.
For a cycle without a stem the latter bound follows from degree two
at every vertex. With a nonempty stem the root has degree one, the
attachment point degree three and the other vertices degree two, so
its half-edge choices are at most
\[
 d\,[d(d-1)(d-2)]\,[d(d-1)]^{r-2}\le d^rD^r.
\]
The expected number of its embeddings is therefore at most $2D^r/n$
by~\eqref{eq:prescribed-prefix-pairs}. A path with $r$ edges between
two fixed distinct roots has at most $n^{r-1}$ choices of internal
vertices and $d^2[d(d-1)]^{r-1}$ half-edge choices. Its expected number
of embeddings is at most $2dD^{r-1}/n$. Prescribing some unmatched
root half-edges can only reduce the available choices. If some chosen
labels share a vertex, use the distinct physical root vertices.
Summing over witnesses proves the bound on $\E[X_\ell]$.

For depths up to $\ell_0$, the expected weighted count is $O(1/n)$,
since $D^2\zeta^4<1$ and
\[
 \sum_{\ell\ge0}(\ell+1)^3(D^2\zeta^4)^\ell<\infty.
\]
The remaining depths up to $h$ contribute at most
\[
 \frac{C(h+1)^3D^{2h}\zeta^{4\ell_0}}n
 =n^{-1-3\rho_0+2\rho_0^2+o(1)}=O(1/n).
\]
Thus, for a uniform $t$-pair partial pairing,
\begin{equation}\label{eq:prefix-screen-mean}
 \E[\Gamma(\rH_t)]\le\frac Cn
       \qquad(0\le t\le m-2).
\end{equation}
Summing over $t<\mtilde$ gives $\E[\Psi(\rG,\ro)]=O(1)$ for
$\rG\sim\mathsf P_n$ and an independent uniform order $\ro$.
Since $\Psi\ge0$ and the probability of simplicity is bounded away
from zero, conditioning on simplicity gives the screening bound in
Lemma~\ref{lem:graph-bounds}.
\end{proof}

\subsection{Residual half-edges in an exploration}\label{app:residual-cap}
Recall that $r_v(H_t)$ is the number of residual half-edges at $v$,
$R_t=dn-2t$ their total, and $L=\lfloor(1/2+\rho_0)\log_D n\rfloor$.
The set $B_{H_t,L}(\mathcal R)$ is obtained from the depth-$L$
exploration by pruning the excess-edge endpoints and their descendants.
We prove the uniform residual-count bound from Lemma~\ref{lem:residual-cap}.

\begin{proof}[Proof of Lemma~\ref{lem:residual-cap}]
A radius-$L$ ball in a graph of maximum degree $d$ contains at most
$CD^L\le Cn^{1/2+\rho_0}$ vertices. Fix one such ball $U$ in the full input
graph. At a prefix with $R$ residual half-edges, let $Y$ count the
unexposed edges incident to $U$. The set of unexposed edges is a
uniform $(R/2)$-subset of the $m$ input edges. Thus $Y$ is
hypergeometric, with mean at most $CRn^{-1/2+\rho_0}$, and
$\sum_{v\in U}r_v\le2Y$.

Set $k=\lceil A(Rn^{-1/2+6\rho_0/5}+\log\log n)\rceil$
for a sufficiently large constant $A$. Then
$\E[Y]\le Cn^{-\rho_0/5}k$, so the standard hypergeometric tail bound gives
\[
 \Prb(Y\ge k)\le\Big(\frac{\emm\E[Y]}k\Big)^k
 \le\emm^{-c\log n\log\log n}
\]
for all sufficiently large $n$, uniformly in $R$, since $k\ge A\log\log n$.
A union bound over all vertices and all $m+1$ prefixes preserves this
probability estimate. A prefix exploration from four roots lies in the
union of their four full-graph balls; summing the bounds gives the
claim.
\end{proof}

\section{A faster sampler for colourings}\label{app:regular-colourings}
For colourings, the broadcast distribution $\refmu_H$ is the uniform
distribution $\mu_H$ on $\Omega(H)$, for every colourable partial
pairing $H$. We can therefore use the helper update from~\cite{GZ}
directly, without the completion tables. We prove the following
theorem from the introduction.

\newtheorem*{thcolourings}{Theorem~\ref{th:regular-colourings}}
\begin{thcolourings}
\statethcolourings
\end{thcolourings}

Throughout this appendix, $q=O(1)$ as in the general setup.
For the given $\rho>0$, choose
$\varepsilon=\min\{\rho/8,1/80\}$.
Set $c=1-1/q$ and use the parameters
$D,\rho_0,L,h,\ell_0,\zeta$ from
\eqref{eq:runtime-slack}, \eqref{eq:exploration-radius} and
\eqref{eq:cut-parameters}, so $\rho_0=2\varepsilon\le\rho/4$.
Here $\spinmarg=\cavmarg=(1/q,\ldots,1/q)$ and
$\matP_{ij}=\one\{i\ne j\}/(q-1)$. In particular,
\[
 \eta(\matP)=\frac1{q-1}
 \le\frac{\log d}{d-\log d}
 \le(d-1)^{-(1-\varepsilon)}
\]
for sufficiently large $d$, verifying \DEC.
For \REC, Sly~\cite[Theorem~1]{SlyColourings} proves
non-reconstruction on the $\Delta$-ary tree whenever
$\Delta\le q(\log q+\log\log q+1-\log2-o_q(1))$.
At $q=d/\log d$, the right-hand side is
$d+(1-\log2+o_d(1))d/\log d>d$.
Thus the bound applies throughout the stated range of $q$;
restriction from the $d$-ary tree to the $d$-regular tree only
removes observations and preserves non-reconstruction.
Condition \MAX\ also holds: on the simplex, the numerator
$1-\sum_i x_i^2$ of the ratio in~\eqref{eq:freeenergy} is uniquely
maximised at the uniform vector, and its denominator
$\|x\|_{d/(d-1)}^2$ is minimised there. Their second derivatives
give a strictly negative Hessian for $\Phi$ on the tangent space.
We may therefore use Lemma~\ref{lem:graph-bounds} and the tree estimates
under \REC\ and \DEC.

\subsection{The direct update and its normalisation}
In this appendix, write $b_e(\sigma)=\one\{\sigma_{v(a)}\ne
\sigma_{v(a')}\}$ for a candidate $e=\{a,a'\}\in\mathcal U(H)$.
Thus $b_e$ is the ordinary colouring indicator, rather than the
completion insertion factor $b_{H,e}$. With $R=R_H$ and
$R_i=R_{H,\sigma}(i)$, its candidate average is
\begin{equation}\label{eq:col-mean}
 b(H,\sigma)=\frac1{|\mathcal U(H)|}\sum_e b_e(\sigma)
 =\frac{R^2-\sum_iR_i^2}{R(R-1)}
 \le \rho_R:=c\frac R{R-1}.
\end{equation}
The inequality is Cauchy--Schwarz.

Here is the helper rule, recalled to specify the scores. For a
prescribed insertion $e$ and an incoming $\sigma\in\Omega(H)$,
if $b=b(H,\sigma)$ is zero or one, keep $\sigma$ and give raw score
$s=b$. Otherwise choose $e'$ uniformly among the candidates with
$b_{e'}(\sigma)=1-b_e(\sigma)$, set $B=B_{H,L}(e\cup e')$, and write
$p_{10}=\mu_H^{B,\sigma}[\one\{b_e=1,b_{e'}=0\}]$ and
$p_{01}=\mu_H^{B,\sigma}[\one\{b_e=0,b_{e'}=1\}]$.
The raw score is
\[
 s_{e,e'}^{B,\sigma}=
 \begin{cases}
 1-(1-b)\min\{p_{01}/p_{10},1\},&b_e(\sigma)=1,\\
 b\min\{p_{10}/p_{01},1\},&b_e(\sigma)=0.
 \end{cases}
\]
In the second case, when the score is positive, sample the output
from $\mu_H^{B,\sigma}(\,\cdot\mid b_e=1,b_{e'}=0)$; otherwise
keep $\sigma$. The denominators are positive because the incoming
configuration witnesses the corresponding event.
The stage score is the raw score divided by $\rho_R$.

The proof of the helper-update identity in~\cite{GZ} applies to
half-edge pairs without change. The additional case $b=1$ causes no
difficulty: a repair cannot end at such a configuration, because
its helper is monochromatic after the repair. Thus, for
$\rsigma\sim\mu_H$ and a uniform independent insertion $\re$,
with output $\rtau$ and raw score $\rs$,
\begin{equation}\label{eq:col-update-identities}
 \E[\rs\one\{\rtau=\tau\}\mid\re=e]=\mu_H(\tau)b_e(\tau),
 \qquad \E[\rs\mid\rsigma=\sigma]=b(H,\sigma).
\end{equation}
Writing $U=|\mathcal U(H)|$, the same proof gives
\begin{equation}\label{eq:col-update-variance}
 \Var(\rs\mid\rsigma=\sigma)
 =\frac1{2U^2}\sum_{\substack{e,e'\in\mathcal U(H)\\b_e(\sigma)\ne b_{e'}(\sigma)}}
       \big(s_{e,e'}^{B,\sigma}-s_{e',e}^{B,\sigma}\big)^2,
 \qquad B=B_{H,L}(e\cup e').
\end{equation}
If $b\in\{0,1\}$, both sides are zero.

Start with independent uniform colours at $H_0=\varnothing$ and
apply this rule to every insertion. Let $\rS_t$ be the product of
the normalised scores through time $t$. For every prescribed ordered
prefix ending at $H$, iteration of~\eqref{eq:col-update-identities}
gives
\begin{equation}\label{eq:col-prefix-identity}
 \E[\rS_t\one\{\rsigma_t=\sigma\}\mid H_0,\ldots,H_t=H]
 =\frac{\one\{\sigma\in\Omega(H)\}}{q^n c^t A_t},
 \qquad A_t=\prod_{s=0}^{t-1}\frac{dn-2s}{dn-2s-1}.
\end{equation}
For $(\rG,\ro)$ sampled as in Section~\ref{sec:error},
$\rS_t$ is a nonnegative supermartingale by~\eqref{eq:col-mean}.
Every normalised stage score is at most $1/c$.
At the last insertion $R=2$, the raw score is the deterministic
bichromatic indicator of the only candidate; its variance is zero.
Zero-score histories are continued formally as after
Algorithm~\ref{alg:sampler}.

\subsection{Balance for the planted prefixes}
The direct sampler requires balance under the distribution
\begin{equation}\label{eq:col-prefix-planting}
 \mathsf Q_t^{\rm col}(H,\sigma)
 =\frac{\Prb(\rH_t=H)\one\{\sigma\in\Omega(H)\}}{\E[Z_{\rH_t}]},
\end{equation}
where $\rH_t$ is a uniform $t$-pair partial pairing. Equivalently,
choose a $t$-pair partial pairing $H$ with probability proportional
to its number $Z_H$ of proper $q$-colourings, then choose $\sigma$
uniformly among them. This replaces the completion-weighted
planting of Section~\ref{sec:planting}.
\begin{lemma}\label{lem:col-prefix-balance}
Let $(H,\sigma)\sim\mathsf Q_t^{\rm col}$. For a sufficiently
large choice of $C_0$ in Definition~\ref{def:balanced},
$(H,\sigma)$ is $\spinmarg$-balanced except with probability
$\emm^{-\Omega((\log n)^2)}$, uniformly over $0\le t\le m$.
\end{lemma}
\begin{proof}[Proof sketch]
For vertex counts $N_i$, residual counts $R_i$ and exposed counts
$\mathcal J_{ij}$, factorial enumeration gives total weight
$\frac{n!}{\prod_iN_i!}\frac{\prod_i(dN_i)!}
{\prod_iR_i!\prod_{i<j}\mathcal J_{ij}!}$.
Set $p=t/m$, $a=(N_i/n)_{i\in[q]}$, $u=(R_i/R)_{i\in[q]}$,
$\mathcal X=\mathcal J/(2t)$ and
$\mathcal X^*_{ij}=\spinmarg(i)\matP_{ij}$.
Stirling's formula gives a contribution
$\emm^{-nI_p+O(\log n)}$ to $\E[Z_{\rH_t}]/(q^nc^t)$, where,
for some $c_0>0$ and with $\mathrm{KL}$ denoting relative entropy,
\begin{equation}\label{eq:col-entropy-decomposition}
 \begin{split}
 I_p&=d(1-p)\mathrm{KL}(u\|\spinmarg)
    +\tfrac{dp}{2}\mathrm{KL}(\mathcal X\|\mathcal X^*)
    -(d-1)\mathrm{KL}(a\|\spinmarg)\\
 &\ge c_0\big(\|a-\spinmarg\|_2^2
       +(1-p)\|u-\spinmarg\|_2^2
       +p\|\mathcal X-\mathcal X^*\|_2^2\big).
 \end{split}
\end{equation}
For the inequality, set $v=(v_i)_{i\in[q]}$, where
$v_i=\sum_j\mathcal X_{ij}$, and use
$a=(1-p)u+pv$. Splitting the entropies and applying Pinsker's inequality leaves
the nonnegative term
$\log(c/(1-\sum_i v_i^2))\ge\|v-\spinmarg\|_2^2/c$,
which arises from conditioning two independent $v$-colours to differ.
Counts within $O_{d,q}(1)$ of uniform give a polynomial lower bound
on the normaliser. The polynomial number of count vectors and
Stirling errors are therefore absorbed by the quadratic loss
outside the prescribed balance bounds. At $t=0,m$, omit the zero-count terms.
\end{proof}

\subsection{The variance bound}
We transfer the tree estimates to the new planting and account
separately for repeated endpoint vertices. For $R_H\ge4$, set
$\Lambda(H)=\sum_v\binom{r_v(H)}2/\binom{R_H}2$, the probability
that two distinct uniform residual labels share a vertex.
For fixed $(H,\sigma)$, let $\mathcal V_{\rm col}(H,\sigma)$
be the variance of the normalised stage score $\rs/\rho_R$,
taken over the uniform choice of $\re$ from $\mathcal U(H)$
and, when $0<b(H,\sigma)<1$, the random choice of the
helper $\reprime$.
\begin{lemma}\label{lem:col-local-states}
For each $0\le t\le m-2$ there is a set $\mathcal B_t^{\rm col}$
with $\mathsf Q_t^{\rm col}(\mathcal B_t^{\rm col})=n^{-\omega(1)}$
such that, outside this set, uniformly in $t$,
\[
 \mathcal V_{\rm col}(H,\sigma)
 \le(\log n)^{o(1)}\Gamma(H)+C\Lambda(H)+n^{-1-\rho_0/3}.
\]
\end{lemma}
\begin{proof}[Proof sketch]
Conditional on balanced counts, the partial-pairing exposure in
Lemma~\ref{lem:forest-comparison} is unchanged. Its comparison also
holds for bounded $R$: the unmatched-category probability ratio
$\frac{R_i/(dN_i)}{R/(dn)}=O(1)$ suffices
in~\eqref{eq:category-chisquare}, without requiring relative error
$o(1)$. The selected root labels are uniform within spin classes
of size $\Theta(n)$, so they belong to distinct vertices with
probability $1-O(1/n)$ even when $R$ is bounded. The sparse-prefix
argument and the excess-edge estimates apply unchanged.
Lemmas~\ref{lem:tree-moments} and~\ref{lem:planted-tameness} then
give conditions (i)--(iv) of Definition~\ref{def:tame-roots} for all
but an $n^{-2}$ fraction of candidate pairs whose union contains
at most one half-edge at each vertex, outside a state event of
probability $n^{-\omega(1)}$. A shared half-edge is allowed.
Condition (v) is unnecessary for~\eqref{eq:tame-root-fourth}.

Under $\mu_H^{B,\sigma}=\refmu_H^{B,\sigma}$, the root spins are
independent, with marginals $\spinmarg+x_v$. The difference between
the two bichromatic probabilities is quadratic in these biases;
for a shared endpoint it is $x_u^{\mathsf T}(x_v-x_w)$.
The opposite-status probabilities are bounded below near uniformity,
so the score formula gives
$\big(s_{e,e'}^{B,\sigma}-s_{e',e}^{B,\sigma}\big)^2
\le C\sum_v\|x_v\|_{\TV}^4$; larger biases satisfy the same bound
trivially. Apply~\eqref{eq:tame-root-fourth} and average using
\eqref{eq:col-update-variance}. Pairs containing distinct labels at
the same vertex have fraction at most $6\Lambda(H)$, and the
remaining exceptional pairs cost $O(n^{-2})$. This proves the bound.
\end{proof}

\subsection{Screening, rejection and running time}
We complete the proof of Theorem~\ref{th:regular-colourings} by adapting the
screen and score argument; the additional rejection cost comes
from the normalisation $A_m$.
\begin{proof}[Proof of Theorem~\ref{th:regular-colourings}]
Use the statistic
$\Psi_{\rm col}(G,o)=\sum_{t=0}^{m-2}(\Gamma(H_t)+\Lambda(H_t))$.
Estimate $\Gamma$ as in Section~\ref{sec:screen} and add the
$\Lambda$ terms exactly, in $O(n)$ total time. For $\rG\sim\mathsf P_n$ with a uniform order $\ro$ of its
edges, two distinct labels chosen uniformly from the residual
set at time $t$ form a uniform pair among all $dn$ labels.
Since exactly $d-1$ other labels share the vertex of the
first label, we have $\E[\Lambda(\rH_t)]=(d-1)/(dn-1)$.
Together with~\eqref{eq:prefix-screen-mean}, this gives
$\E[\Psi_{\rm col}(\rG,\ro)]=O(1)$. This bound remains valid
after conditioning on $\rG$ being simple, which has probability
bounded away from zero.
The sampled-screen bounds remain valid, including
$p_{\rm scr}(G)\ge1/2$ whp. In each trial, screen the order,
sample independent initial colours, perform all $m$ direct updates,
and accept with probability $\min\{\rS_m,T\}/T$, using the same
threshold $T$ as in Section~\ref{sec:score-bound}.
Repeat independent trials until acceptance.

The prefix identity gives
$\E[\rS_tg(\rH_t,\rsigma_t)]
=\E[\rS_t]\E_{\mathsf Q_t^{\rm col}}[g]$ with $\E[\rS_t]\le1$.
Thus the weighted union bound discards exceptional states with
score mass $n^{-\omega(1)}$.
For a normalised stage score $X$, centre Taylor's formula at
$a_t=\E[X\mid\mathcal F_t]\le1$ to obtain
\[
 \E[X^r\mid\mathcal F_t]\le1+C_r\Var(X\mid\mathcal F_t),
 \qquad C_r=\tfrac12r(r-1)c^{2-r},\qquad r\ge2.
\]
On $\Psi_{\rm col}\le(\log n)^{1/4}$ without exceptional states,
Lemma~\ref{lem:col-local-states} bounds accumulated variance by
$(\log n)^{1/4+o(1)}+o(1)$. The stopped growing-moment argument and
the treatment of erroneous screen acceptance in
Lemma~\ref{lem:annealed-loss} therefore give
\begin{equation}\label{eq:col-loss}
 \E\big[(\rS_m-\min\{\rS_m,T\})\one\{\text{screening passes}\}\big]
 =n^{-\omega(1)}.
\end{equation}
For every prescribed graph and order, the untruncated score mass is
\[
 M_G=\frac{Z_G}{q^nc^mA_m},\qquad
 A_m=\frac{(2m)!!}{(2m-1)!!}=\Theta(\sqrt n).
\]
Equation~\eqref{eq:general-first-moment} and
Lemma~\ref{lem:graph-bounds} give $M_G\ge n^{-1/2-o(1)}$ whp
on simple inputs. Markov's inequality applied to~\eqref{eq:col-loss},
followed by the normalisation argument of Section~\ref{sec:mainproof},
gives $n^{-\omega(1)}$ total-variation error and at most
$n^{1/2+o(1)}$ trials in expectation.
Ordinary tree dynamic programming and indexed residual colour
classes implement each trial in $n^{3/2+\rho_0+o(1)}$ time.
Hence $\E[\rTime_G]\le n^{2+\rho_0+o(1)}\le n^{2+\rho}$;
the geometric tail at time $n^{2+\rho}$ is at most
$\emm^{-n^{\rho-\rho_0-o(1)}}\le n^{-\Omega(\log n)}$.
\end{proof}

\end{document}